\documentclass[twocolumn, twocolappendix]{aastex631}
\usepackage{enumitem}
\usepackage{xspace}
\usepackage{amsmath}
\usepackage{float}
\usepackage{booktabs}

\usepackage{xcolor}

\shorttitle{A cross-sample consistency test of baryonic feedback with FRBs and kSZ effect}
\shortauthors{Sharma et al.}

\begin{document}

\title{A Cross-Sample Consistency Test of Baryonic Feedback with Fast Radio Burst Dispersion Measures and the Kinematic Sunyaev-Zel'dovich Effect}

\correspondingauthor{Kritti Sharma}
\email{kritti@caltech.edu}

\author[0000-0002-4477-3625]{Kritti Sharma}
\affiliation{Cahill Center for Astronomy and Astrophysics, MC 249-17 California Institute of Technology, Pasadena CA 91125, USA.}

\author[0000-0001-8356-2014]{Elisabeth Krause}
\affiliation{Department of Astronomy/Steward Observatory, University of Arizona, 933 North Cherry Avenue, Tucson, AZ 85721, USA}
\affiliation{Department of Physics, University of Arizona, 1118 E Fourth Street, Tucson, AZ 85721,
USA}

\author[0000-0003-4992-7854]{Simone Ferraro}
\affiliation{Lawrence Berkeley National Laboratory, One Cyclotron Road, Berkeley, CA 94720, USA}
\affiliation{Berkeley Center for Cosmological Physics, Department of Physics,
University of California, Berkeley, CA 94720, USA}

\author[0000-0002-2312-3121]{Boryana Hadzhiyska} 
\affiliation{Institute of Astronomy, Madingley Road, Cambridge, CB3 0HA, UK}
\affiliation{Kavli Institute for Cosmology Cambridge, Madingley Road, Cambridge, CB3 0HA, UK}

\author[0000-0003-3312-909X]{Dhayaa Anbajagane}
\affiliation{Department of Astronomy and Astrophysics, University of Chicago, Chicago, IL 60637, USA}
\affiliation{Kavli Institute for Cosmological Physics, University of Chicago, Chicago, IL 60637, USA}

\author[0000-0003-3714-2574]{Pranjal R. S.}
\affiliation{Department of Astronomy/Steward Observatory, University of Arizona, 933 North Cherry Avenue, Tucson, AZ 85721, USA}

\author[0000-0002-6766-5942]{Daisuke Nagai}
\affiliation{Department of Physics, Yale University, New Haven, CT 06520, USA}

\author[0000-0001-7805-1068]{Frank J. Qu}
\affiliation{Kavli Institute for Particle Astrophysics and Cosmology, Stanford University, 452 Lomita Mall, Stanford, CA, 94305, USA}
\affiliation{Department of Physics, Stanford University, 382 Via Pueblo Mall, Stanford, CA, 94305, USA}

\author[0000-0002-0418-6258]{Bernardita~Ried~Guachalla}
\affiliation{Institute of Astronomy, Madingley Road, Cambridge CB3 0HA, UK}
\affiliation{Kavli Institute for Cosmology Cambridge, Madingley Road, Cambridge CB3 0HA, UK}

\author[0000-0002-4619-8927]{Emmanuel~Schaan}
\affiliation{Kavli Institute for Particle Astrophysics and Cosmology, Stanford University, 452 Lomita Mall, Stanford, CA, 94305, USA}
\affiliation{SLAC National Accelerator Laboratory, 2575 Sand Hill Road, Menlo Park, California 94025, USA}

\author[0000-0001-7055-8104]{Aurel Schneider}
\affiliation{Department of Astrophysics, University of Zurich, Winterthurerstrasse 190, 8057 Zurich, Switzerland}

\author[0000-0002-7252-5485]{Vikram Ravi}
\affiliation{Cahill Center for Astronomy and Astrophysics, MC 249-17 California Institute of Technology, Pasadena CA 91125, USA.}
\affiliation{Owens Valley Radio Observatory, California Institute of Technology, Big Pine CA 93513, USA.}

\author[0009-0008-5043-6220]{Samuel McCarty}
\affiliation{Center for Astrophysics $|$ Harvard \& Smithsonian, 60 Garden Street, Cambridge MA 02138, USA} 

\author[0000-0002-7587-6352]{Liam Connor} 
\affiliation{Center for Astrophysics $|$ Harvard \& Smithsonian, 60 Garden Street, Cambridge MA 02138, USA}

\begin{abstract}

Astrophysical feedback suppresses matter clustering, making it a major systematic in weak-lensing cosmology. Independent baryon tracers \rule[0.5ex]{0.6em}{0.7pt} including X-rays, the Sunyaev-Zel’dovich (SZ) effects, and fast radio burst (FRB) dispersion measures (DMs) \rule[0.5ex]{0.6em}{0.7pt} probe complementary halo masses and redshifts, offering a route to empirically constrain feedback across a broad range of environments. However, combining probes without first establishing that they can be described by a shared set of parameters (cross-sample consistency) risks biasing joint constraints. Therefore, we build a statistical framework for assessing cross-sample consistency and apply it to FRB DMs and kinematic SZ (kSZ) measurements, with X-ray gas mass fractions as independent held-out tests. We find that the kSZ measurement of luminous red galaxies (LRGs) shows mild tension with the rest of the probes: despite being adequately described by analytic baryonification models on their own, their kSZ amplitude is $\sim 2.3\sigma$ lower than predicted by the other probes, favoring somewhat stronger feedback. Excluding LRGs from the joint inference and combining the mutually consistent datasets, we infer a 4--12\% reduction in the matter-power-spectrum at $k=1\,h\,\mathrm{Mpc}^{-1}$ relative to a dark-matter only universe and gas mass fraction of $f_\mathrm{gas,500c} = 3.7 \pm 1.5$\% in $M_\mathrm{500c} =10^{13.5}\,M_\odot\,h^{-1}$ halos. This work establishes cross-sample consistency testing as a critical prerequisite for robust multi-probe inference and our framework provides a principled way to identify which datasets can be combined reliably. The mild difference in apparent feedback strength between probes identified by this framework, which may reflect a dependence of halo gas content on the selected galaxy population, motivates further tests of the measurement pipelines and of the flexibility of baryonification and halo occupation models.

\end{abstract}

\section{Introduction} \label{sec:introduction}

\begin{figure*}[ht!]
\centering
\includegraphics[width=\textwidth]{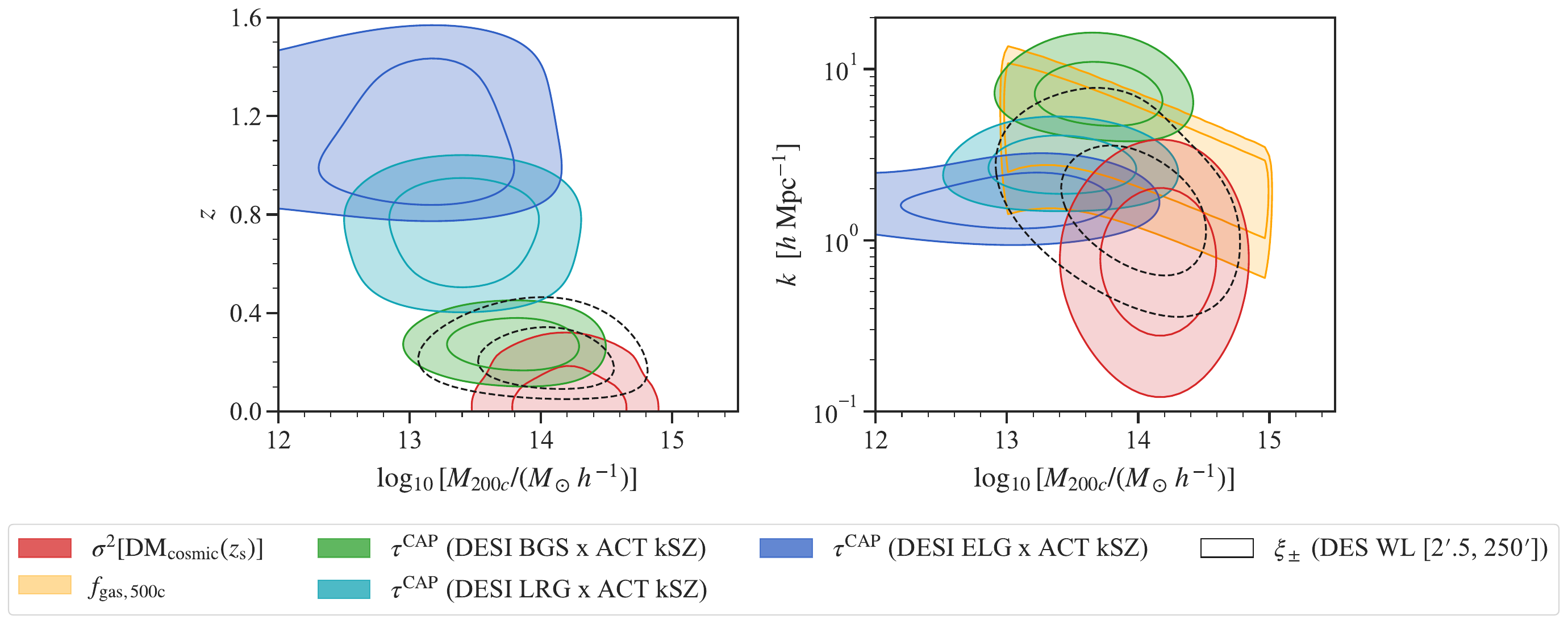}
\caption{The complementary sensitivity to baryonic feedback of the probes used in this work, computed using only the one-halo term. We show the regions of redshift $z$ versus halo mass $M_\mathrm{200c}$ (left panel) and wavenumber $k$ versus $M_\mathrm{200c}$ (right panel) to which each probe is sensitive (Equations~\ref{eqn:sensitivity_ksz}, \ref{eqn:sensitivity_DMz}, \ref{eqn:fgas_sensitivity}, Appendix~\ref{app:sensitivity_calculation}): the observed variance in cosmic contribution to the DM for a source population at redshift $z_\mathrm{s}$, $\sigma^2[\mathrm{DM}_\mathrm{cosmic}(z_\mathrm{s})]$~\citep[Equation~\ref{eqn:DM_variance};][]{2026NatAs.tmp..196S}, the ACT kSZ CAP-filtered optical depth profiles, $\tau^\mathrm{CAP}(\theta_\mathrm{d})$ (Equation~\ref{eqn:tau_CAP}), measured by stacking on DESI BGS, LRG, and ELG galaxy samples~\citep{2026arXiv260419745H, 2026arXiv260419744Q}, and the halo gas mass fraction, $f_\mathrm{gas,500c}$ (Equation~\ref{eqn:fgas_sensitivity}). The sensitivity of each probe is normalized to its peak value, and the outer and inner contours enclose the regions where it exceeds 1/3 and 2/3 of that peak. The dashed contours indicate the region of phase space in which Dark Energy Survey~\citep[DES;][]{2022PhRvD.105b3514A, 2022PhRvD.105b3515S} weak-lensing measurements of the cosmic shear two-point correlation functions ($\xi_\pm$) could benefit from external constraints on baryonic feedback~\citep{2026NatAs.tmp..196S}. The partial overlap in sensitivity provides complementary coverage of the parameter space of interest, making the combined constraints vulnerable to sample-specific systematics.}
\label{fig:sensitivity_analysis}
\end{figure*}

Galaxy surveys, such as the Vera Rubin Observatory~\citep[][]{2019ApJ...873..111I}, the Nancy Grace Roman Space Telescope~\citep[][]{2013arXiv1305.5425S, 2018arXiv181200514F}, and Euclid~\citep{2011arXiv1110.3193L} aim to map the matter distribution of the Universe with unprecedented precision, leveraging techniques such as weak gravitational lensing~\citep{2023PhRvD.108l3519D, 2025A&A...703A.158W, 2026arXiv260210065D}. The signatures of massive neutrino particles and dark-sector physics that these experiments seek to uncover are embedded in the matter power spectrum, which quantifies the degree of matter clustering at various physical scales~\citep{2018arXiv180901669T, 2021MNRAS.507.1746E}. However, astrophysical feedback from accreting supermassive black holes and supernova explosions redistributes gas within and around dark matter halos~\citep{2017ARA&A..55...59N}, suppressing matter clustering at small scales relative to gravity-only predictions, mimicking the effects of neutrinos, dark matter, and dark energy on structure formation~\citep{2011MNRAS.415.3649V, 2019OJAp....2E...4C, 2020MNRAS.491.2424V, 2025PhRvL.134h0001C}. This feedback-driven suppression is now a limiting systematic for precision weak-lensing cosmology: cosmic shear measurements are sensitive to precisely the non-linear scales most affected by feedback.

Both discarding the trove of information at small-scales~\citep{2026arXiv260210065D}, and marginalizing over feedback-driven uncertainties~\citep{2015MNRAS.454.2451E}, substantially degrade cosmological constraints. Effective mitigation of these feedback-driven uncertainties requires an independent, empirical handle on feedback strength, enabled by baryon probes. For example, joint analyses of cosmic shear with X-ray observations~\citep[][]{2022MNRAS.514.3802S, 2024PhRvL.133e1001F, 2024MNRAS.528.4379G, 2025JCAP...11..046K, 2026MNRAS.549ag993S}, kinematic~\citep[kSZ;][]{2022MNRAS.514.3802S, 2024MNRAS.534..655B, 2025PhRvD.112l3507H, 2025arXiv250319870R, 2026MNRAS.549ag993S} and thermal~\citep[tSZ;][]{2022A&A...660A..27T, 2023MNRAS.525.1779P, 2025arXiv250607432P} Sunyaev-Zel’dovich effects, and Fast Radio Burst (FRB) dispersion measures~\citep[DMs;][]{2024ApJ...967...32M, 2025NatAs...9.1226C, 2025ApJ...983...46M, 2025arXiv250717742R, 2026NatAs.tmp..196S, 2026arXiv260811296M} can help break the feedback\rule[0.5ex]{0.6em}{0.7pt}cosmology degeneracy. 

We illustrate the complementary nature of these probes through their halo mass\rule[0.5ex]{0.6em}{0.7pt}redshift and halo mass\rule[0.5ex]{0.6em}{0.7pt}scale sensitivity in Figure~\ref{fig:sensitivity_analysis}. These sensitivity contours have been computed using their analysis likelihoods and respective covariance matrices~\citep{2026NatAs.tmp..196S}. No single probe fully constrains the phase space relevant for weak-lensing measurements. Moreover, feedback is not expected to act uniformly across this phase space: supermassive black holes and supernova-driven outflows couple differently to the potential wells of groups versus clusters, and feedback's efficiency is expected to evolve with cosmic time as star-formation and black-hole accretion histories change. Consequently, a model calibrated primarily against, for example, massive, low-redshift clusters observed in X-rays cannot be assumed to describe the group-scale, higher-redshift halos that dominate cosmic shear signal targeted by upcoming weak-lensing surveys. Robust joint constraints on feedback and cosmology therefore require combining probes that collectively span the halo-mass and redshift regimes most relevant to the cosmological observable being corrected. Inferring a shared feedback model across these probes can thus yield more comprehensive constraints than any individual probe alone.

However, this potential can only be realized by first establishing the consistency of individual probes before combining them. Over the past several years, independent studies of feedback, employing different probes and analysis methodologies, have reached markedly divergent conclusions, ranging from extremely strong feedback~\citep{2024MNRAS.534..655B, 2025arXiv250116983B, 2025arXiv250607432P, 2025arXiv250704476D, 2026MNRAS.549ag993S} to moderate feedback~\citep{2025arXiv251025596X, 2026NatAs.tmp..196S, 2026arXiv260922466L}, and even to no detectable feedback~\citep{2025A&A...703A.158W, 2026A&A...709L...4E}. This is a concerning state of affairs because it undercuts the central premise of multi-probe feedback inference: combining probes can yield tighter constraints on a common physical model only if that model provides a consistent description of all observables. Yet, the systematic cross-sample assessment has not been brought to bear on baryonic-feedback inference: it is needed to determine whether discrepancies between analyses arise from genuine astrophysical differences between the halo populations probed, observational systematics, or incompatible feedback parameterizations that are difficult to compare directly.

The measurements of the gas distribution are rapidly approaching a precision comparable to that of the large-scale structure observations that originally established the $\Lambda$CDM cosmological model. Stacked measurements from Atacama Cosmology Telescope (ACT), for example, now detect the kSZ signal around individual Dark Energy Spectroscopic Instrument (DESI) galaxy samples at signal-to-noise of up to $\sim 20$~\citep{2026arXiv260419745H, 2026arXiv260419744Q}, enabling stringent tests of feedback models across multiple datasets. Fully exploiting this precision requires moving beyond pairwise comparisons to a unified statistical framework that jointly analyzes multiple probes under a common feedback model, while explicitly quantifying their mutual consistency. Such a framework would allow tensions to be localized to specific datasets and investigated, rather than obscured by joint constraints.

In this work, we take the first step toward this goal by constructing a novel framework for cross-sample consistency testing in baryonic-feedback inference, built from established statistical diagnostics, and applying it to a joint analysis of two independent, recently published baryon tracers, opening a new avenue for inferring baryonic feedback. We combine a compilation of localized FRBs with DM--redshift measurements~\citep{2026NatAs.tmp..196S} and ACT kSZ effect stacks on three DESI galaxy samples~\citep{2026arXiv260419745H, 2026arXiv260419744Q}, interpreted through two analytical models of differing physical complexity (\citet[][S19]{2019JCAP...03..020S} and \citet[][S25]{2025JCAP...12..043S}), and use X-ray gas mass fractions as independent held-out tests~\citep{2022PASJ...74..175A, 2026ApJ..1003..151S, 2026arXiv260909144B, 2026A&A...714A.194K}. This work extends the recent FRB DM--kSZ line of inquiry~\citep{2026arXiv260811296M} to feedback inference with formal cross-sample consistency tests. Section~\ref{sec:data_description} describes the datasets used in this work. Section~\ref{sec:metrics} presents the statistical framework \rule[0.5ex]{0.6em}{0.7pt} single-sample goodness-of-fit, posterior-predictive, matter-power-spectrum shift, and X-ray predictive diagnostics \rule[0.5ex]{0.6em}{0.7pt} used to test their mutual consistency. Section~\ref{sec:results} applies this framework to our data in detail, and Section~\ref{sec:discussion} discusses the physical implications of our results and the outlook for extending this approach to additional probes. We conclude in Section~\ref{sec:conclusion}. Throughout this work, we use the \citet{2020A&A...641A...6P} cosmology, and define $M_\mathrm{200c}$ ($M_\mathrm{500c}$) as the total mass enclosed within a sphere of radius $R_\mathrm{200c}$ ($R_\mathrm{500c}$) whose mean interior density is 200 (500) times the critical density of the Universe. Unless otherwise stated, errors represent $1\sigma$ uncertainties (68\% confidence intervals).

\section{Data Description} \label{sec:data_description}

\setlength{\tabcolsep}{2pt}
\begin{deluxetable}{lcccccc}
\label{table:datasets}
\tablewidth{0pt}
\tablecaption{The datasets used in this work.}
\tablehead{
\colhead{Data} &
\colhead{$n_s$} &
\colhead{dof$_{\mathrm{S19}(\mathrm{S25})}$} & 
\colhead{S/N$_\mathrm{raw}$} &
\colhead{S/N} & 
\colhead{KL$_{\mathrm{S19}(\mathrm{S25})}$\tablenotemark{a}} &
\colhead{Ref.\tablenotemark{b}}}
\startdata
DMz & 114 & 112.6 (111.3) & \nodata & \nodata & 1.05 (0.91) & KS+26 \\
BGS & 13 & 12.2 (10.7) & 8.7 & 3.4 & 0.44 (0.83) & BH+26 \\
LRG & 9 & 7.4 (6.0) & 18.2 & 13.0 & 1.17 (1.78) & FQ+26 \\
ELG & 13 & 12.1 (10.7) & 7.1 & 6.2\tablenotemark{c} & 0.48 (0.65) & BH+26 \\
\enddata
\tablenotetext{a}{The information gain (in bits) from the dataset, quantified using the Kullback-Leibler (KL) divergence between the posterior (denoted as $P$) and prior (denoted as $\Pi$) distributions, KL $ = D(p_P || p_\Pi)$, evaluated at $k = 1~h$\,Mpc$^{-1}$.}
\tablenotetext{b}{Sample references: KS+26~\citep{2026NatAs.tmp..196S}, BH+26~\citep{2026arXiv260419745H}, and FQ+26~\citep{2026arXiv260419744Q}.}
\tablenotetext{c}{The S/N calculation of ELG does not include uncertainties from their HOD model.}
\tablecomments{$n_s$ is the number of FRBs for DMz and the number of aperture radii $\theta_\mathrm{d}$ in the $\tau^{\rm CAP}$ profile (Equation~\ref{eqn:tau_CAP}) for BGS, LRG and ELG. The degrees of freedom (dof) of the single-sample fits for the S19 (S25) models are dof $= n_s-N_{\rm eff}$, where $N_{\rm eff}$ is the effective number of constrained parameters (see Section~\ref{subsec:single_sample_stat}, Table~\ref{table:consistency} and Figure~\ref{fig:single_sample_fits}). The signal-to-noise ratio S/N$_\mathrm{raw}$ is computed from the measurement covariance only, while S/N also includes the HOD covariance (available for BGS and LRG, see Appendix~\ref{app:HOD}) and the $r$-parameter covariance.}
\vspace{-1cm}
\end{deluxetable}

\vspace{-0.4cm}

We explore two baryon tracers, with complementary sensitivity to halo mass, redshift, and physical scales: the DMs of localized FRBs (Section~\ref{subsec:FRB_data}), and ACT kSZ stacks on three DESI galaxy samples (Section~\ref{subsec:kSZ_data}). Table~\ref{table:datasets} summarizes the samples used in this work. We additionally use X-ray measurements of the halo gas mass fractions as external, held-out tests (Section~\ref{subsec:xray_data}).

\subsection{FRB DM\rule[0.5ex]{0.6em}{0.7pt}$z$ Sample} \label{subsec:FRB_data}

We use the \citet{2026NatAs.tmp..196S} compilation of localized FRBs with secure host galaxy associations and spectroscopic redshifts. The sample combines sub-arcsecond to arcsecond-scale localizations from Australian Square Kilometre Array Pathfinder~\citep[ASKAP;][]{2010PASA...27..272M, 2016PASA...33...42M, 2023ApJ...954...80G, 2025PASA...42...36S}, Canadian Hydrogen Intensity Mapping Experiment~\citep[CHIME;][]{2018ApJ...863...48C}, Deep Synoptic Array~\citep[DSA-110;][]{2025AJ....169..330R,2024ApJ...967...29L, 2024Natur.635...61S, 2025NatAs...9.1226C}, Five-hundred-meter Aperture Spherical Radio Telescope~\citep[FAST;][]{2016RaSc...51.1060L}, More Karoo Array Telescope~\citep[MeerKAT;][]{2022MNRAS.514.1961R, 2025MNRAS.tmp.2025P}, Parkes~\citep{2019MNRAS.486.3636P}, and Very Large Array~\citep[VLA-RealFast;][]{2023ascl.soft06019L, 2025ApJ...993..221A}, with sub-arcminute to arcminute-scale CHIME localizations in the local universe~\citep{2021ApJ...919L..24B, 2024ApJ...961...99I, 2024ApJ...971L..51B, 2025ApJS..280....6C}. We identify secure host galaxy associations using PATH~\citep[Probabilistic Association of Transients to their Hosts;][]{2021ApJ...911...95A} probability threshold of $P_\mathrm{host} \geq 0.90$, yielding a sample of size $n_\mathrm{FRB}=114$. The forward model for the mean and variance of the cosmic DM, the host-DM marginalization, and the sample likelihood is presented in Appendix~\ref{app:FRB_observable}.

\subsection{kSZ Optical Depth Profiles}\label{subsec:kSZ_data}

We use kSZ effect stacks on three DESI DR2 spectroscopic galaxy samples, cross-correlated with ACT DR6 cosmic microwave background (CMB) temperature maps: bright galaxy survey galaxies~\citep[BGS;][]{2026arXiv260419745H}, luminous red galaxies~\citep[LRG;][]{2026arXiv260419744Q}, and emission line galaxies~\citep[ELG;][]{2026arXiv260419745H}. In each case, galaxy line-of-sight velocities are reconstructed from the DESI redshift-space galaxy density field, and used to weight the stack of the ACT temperature map at galaxy positions, isolating the kSZ signal from the dominant primary CMB fluctuations. The resulting momentum-weighted temperature profile is measured in $n_\mathrm{BGS}=13$, $n_\mathrm{LRG}=9$, and $n_\mathrm{ELG}=13$ compensated aperture photometry (CAP) bins of aperture radius $\theta_\mathrm{d}$ (Equation~\ref{eqn:tau_CAP}), with mean sample redshifts $\bar{z} = 0.26, 0.74$, and $1.17$, respectively. The apertures span $\theta_\mathrm{d}=1^\prime$--$6^\prime$ for LRG and $1^\prime$--$10.75^\prime$ for BGS and ELG. We refer the reader to \citet{2024PhRvD.109j3533R} and \citet{2024PhRvD.109j3534H} for a detailed description of the measurement pipeline, including velocity reconstruction and covariance estimation. Because the stacks are measured on a pixelized map, we model them with the pixel-exact discrete CAP filter (Appendix~\ref{app:kSZ_observable}). The halo occupation distribution (HOD) of BGS and LRG samples has been independently constrained by the measurement of their CMB lensing convergence profile~\citep{2026arXiv260419745H} and clustering signal~\citep{2024MNRAS.530..947Y}, respectively. For the ELG sample, we adopt the High-Mass-Quenched (HMQ) HOD model from \citet{2025JCAP...01..132G}.

The measurement signal-to-noise ratios (S/N, Equation~41 of \citet{2026ApJ..1010...47S}), computed from the measurement covariance alone are S/N$_\mathrm{raw} = 8.7$, $18.2$, and $7.1$ for BGS, LRG, and ELG, respectively. Accounting for additional uncertainty from the HOD (described in Appendix~\ref{app:HOD}, Equation~\ref{eqn:HOD_covariance}) and the velocity-reconstruction $r$-correlation coefficient (Appendix~\ref{app:kSZ_observable}, Equation~\ref{eqn:r_covariance}) in the total covariance (Equation~\ref{eqn:total_covariance}) yields more conservative S/N $= 3.4$, $13.0$, and $6.2$ for the three galaxy samples, respectively.

\subsection{X-ray Gas Mass Fractions}\label{subsec:xray_data}

We use X-ray measurements of the halo gas mass fraction, $f_\mathrm{gas,500c}=M_\mathrm{gas,500c}/M_\mathrm{500c}$, as external tests of models constrained by DMz and kSZ. These data are never included in the fits. We consider the following X-ray samples, each as a separate external test: 
\begin{itemize}[leftmargin=*, itemsep=0pt, parsep=0pt, topsep=0pt]

\item \textit{eROSITA}: Four stacked gas-fraction measurements from the extended ROentgen Survey with an Imaging Telescope Array (eROSITA) of \citet{2026ApJ..1003..151S} at $z=0.075$--$0.125$ and $\log_{10}M_\mathrm{500c}/M_\odot=13.7$--$14.2$. These measurements use galaxy--galaxy-lensing-calibrated masses. 

\item \textit{eFEDS and CHEX-MATE}: Eight bins from the eROSITA Final Equatorial Depth Survey (eFEDS) and four bins from the Cluster HEritage project with XMM-Newton: Mass Assembly and Thermodynamics at the Endpoint of structure formation (CHEX-MATE) of \citet{2026arXiv260909144B}, spanning $\log_{10}M_\mathrm{500c}/M_\odot=13.5$--$15.1$. The eFEDS and CHEX-MATE measurements use weak-lensing-calibrated and Planck SZ-proxy masses, respectively. 

\item \textit{HSC-XXL temperature-binned stacks}: Six temperature-binned Hyper Suprime-Cam (HSC)-XXL stacks with weak-lensing masses \citep{2022PASJ...74..175A}.

\item \textit{2MRS+eROSITA groups}: Twenty-five low-redshift eROSITA groups identified using the Two Micron All Sky Survey (2MASS) Redshift Survey (2MRS)~\citep{2026A&A...714A.194K}. 

\end{itemize}
We evaluate each sample independently, without pooling measurements across surveys. Appendix~\ref{app:xray_observable} describes their respective likelihoods, and Figure~\ref{fig:xray_data_overview} shows these measurements.

\section{Statistical Framework for Consistency Tests and Model Comparisons}
\label{sec:metrics}

The joint fit of FRB and kSZ samples minimizes
\begin{equation}
\label{eqn:chi2_joint}
\begin{aligned}
    \chi^2_\mathrm{joint}(\boldsymbol{\Gamma}, \boldsymbol{\theta}_\mathrm{host}) & \equiv -2\ln\mathcal{L}_\mathrm{joint}\\
    & = \chi^2_\mathrm{kSZ}(\boldsymbol{\Gamma}) + D_\mathrm{FRB}(\boldsymbol{\Gamma}, \boldsymbol{\theta}_\mathrm{host}),
\end{aligned}
\end{equation}
where $\boldsymbol{\Gamma}$ is the vector of gas-density-profile (baryonification) parameters shared across all datasets, $\boldsymbol{\theta}_\mathrm{host}$ is the FRB host-galaxy DM nuisance parameter vector (Appendix~\ref{app:FRB_observable}), $\chi^2_\mathrm{kSZ}(\boldsymbol{\Gamma})$ is the kSZ chi-square (Equation~\ref{eqn:kSZ_chisq}), and $D_\mathrm{FRB}(\boldsymbol{\Gamma},\boldsymbol{\theta}_\mathrm{host})$ is the FRB deviance (Equation~\ref{eqn:D_FRB}). We assess the quality of fits to individual samples using the minimum $\chi^2$ of the best-fit point, or the minimum $T_\mathrm{PIT}$ for DMz (Section~\ref{subsec:single_sample_stat}).

However, combining four datasets (DMz, BGS, LRG, and ELG) assumes that they share a common parameter vector $\boldsymbol{\Gamma}$. We quantify the ability of the data to be described by a joint fit using posterior predictive checks of the overall goodness of fit and of the ability of the other datasets to predict a held-out dataset (PPD, Section~\ref{subsec:PPD}), a shift test of the inferred matter power spectrum suppression (Section~\ref{subsec:Sshift}), and the ability of models conditioned on DMz and kSZ to predict independent X-ray gas mass fractions (Section~\ref{subsec:xray_ppd}). We then compare competing feedback models using a leave-one-sample-out predictive test (ELPD, Section~\ref{subsec:ELPD}). Each metric targets a distinct question: whether the datasets prefer the same parameter vector $\boldsymbol{\Gamma}$, whether the other datasets can predict the held-out dataset, and which model has greater predictive performance. Equation~\ref{eqn:chi2_joint} is the exact quantity extremized by the sampler, and is the common currency in terms of which these diagnostics are defined.

\subsection{Single-Sample Goodness of Fit}
\label{subsec:single_sample_stat}

For each sample $s$ fit on its own, we assess the goodness of fit with the minimum $\chi^2_\mathrm{min}$ of the best fit for the kSZ samples, or the minimum $T_\mathrm{PIT}$ (Equation~\ref{eqn:T_PIT}) for DMz, compared to a $\chi^2$ distribution with $\mathrm{dof}=n_s-N_\mathrm{eff}$ degrees of freedom. Here $n_s$ is the number of data points and $N_\mathrm{eff}$ is the effective number of parameters constrained relative to the prior by the fit, estimated from the posterior ($\mathbf{C}_P$) and prior ($\mathbf{C}_\Pi$) covariance in a Gaussian approximation,
\begin{equation}
\label{eqn:N_eff}
N_\mathrm{eff} = N - \mathrm{Tr}\left(\mathbf{C}_\Pi^{-1} \mathbf{C}_P\right),
\end{equation}
where $N$ is the number of free parameters. The single-sample $p$-value is read off the survival function $S$ of $\chi^2_\mathrm{dof}$ distribution,
\begin{equation}
\label{eqn:single_sample_gof_p_value}
p=S_{\chi^2_\mathrm{dof}}(\chi^2_\mathrm{min})\equiv\mathrm{Pr}(\chi^2_\mathrm{dof}>\chi^2_\mathrm{min})
\end{equation} 
Because individual samples constrain only $N_\mathrm{eff}\approx1$--$3$ parameters, the dof is only mildly smaller than $n_s$. These $p$-values are nevertheless approximate: they rely on the Gaussian estimate of $N_\mathrm{eff}$ and on $\chi^2_\mathrm{min}$ being evaluated at a single (MAP) point. We therefore also test the DMz goodness of fit with a calibrated bootstrap (Appendix~\ref{app:dmz_gof}), and we give more weight to the posterior-averaged diagnostics below.

\subsection{Posterior Predictive Distribution}
\label{subsec:PPD}

To test whether the best-fit model is itself an adequate description of the data, as opposed to merely being internally consistent across samples, we use the posterior predictive $p$-value of \citet{2021MNRAS.503.3796D}, constructed from the exact sampling distribution of the fit statistic. 

For the kSZ samples, we use the predictive $\chi^2$, which compares the data $\mathbf{d}_s$ of each sample $s$ with the posterior-mean model prediction $\bar{\mathbf{m}}_s$ and accounts for the spread of the prediction over the posterior through the model covariance $\boldsymbol{\Sigma}_{m,s}$, the sample covariance of the emulated prediction over $J$ posterior draws (normalized by $J-1$),
\begin{equation}
\label{eqn:chi2_pred}
\chi^2_{\mathrm{pred},s}=(\mathbf{d}_s-\bar{\mathbf{m}}_s)^T\left(\mathbf{C}_s+\boldsymbol{\Sigma}_{m,s}\right)^{-1}(\mathbf{d}_s-\bar{\mathbf{m}}_s),
\end{equation}
where $\mathbf{C}_s$ is the sample's total covariance. Under the model, $\chi^2_{\mathrm{pred},s}$ follows a $\chi^2$ distribution with $n_s$ degrees of freedom, so that the sum $\chi^2_\mathrm{pred}=\sum_s\chi^2_{\mathrm{pred},s}$ over the kSZ samples follows one with $n_\mathrm{d}=\sum_s n_s$ degrees of freedom, the number of data points in the combined kSZ dataset. Unlike the $\chi^2$ evaluated at each posterior draw, this construction does not ignore the posterior uncertainty of the prediction, and it needs no calibration with null simulations. 

For DMz, whose likelihood (Equation~\ref{eqn:single_FRB_likelihood}) is not Gaussian, we instead use the probability integral transform (PIT) statistic,
\begin{equation}
\label{eqn:T_PIT}
T_\mathrm{PIT}(\boldsymbol{\Gamma}) = \sum_i \chi_i^2 = \sum_i [\Phi^{-1}(u_i)]^2,
\end{equation}
where $u_i$ is the PIT of $\mathrm{DM}_{\mathrm{exgal},i}$ (the $i$-th FRB's observed extragalactic DM, Equation~\ref{eqn:DM_exgal}) under its predictive distribution at $\boldsymbol{\Gamma}$, and $\Phi^{-1}$ is the inverse standard normal cumulative distribution function. If the model is correct, $u_i$ is uniform on $(0,1)$ regardless of the shape of its predictive density, so $\chi_i\sim\mathcal{N}(0,1)$, and $T_\mathrm{PIT}$ follows a $\chi^2$ distribution with $n_\mathrm{FRB}$ degrees of freedom at any fixed $\boldsymbol{\Gamma}$, by construction of the PIT. We emphasize that $T_\mathrm{PIT}$ is a calibration statistic, distinct from the deviance $D_\mathrm{FRB}$ of Equation~\ref{eqn:D_FRB}; the two are related by a $\boldsymbol{\Gamma}$-dependent Jacobian and are not interchangeable. For DMz, we average the statistic over the posterior, $\bar{T}_\mathrm{PIT}=\mathbb{E}_{\boldsymbol{\Gamma}\sim\mathrm{posterior}}[T_\mathrm{PIT}(\boldsymbol{\Gamma})]$, instead of adding a spread term analogous to $\boldsymbol{\Sigma}_{m,s}$. This is adequate because the predicted extragalactic DM distribution of each FRB varies little across the posterior compared to its own width. We quantify this with $\delta=\sqrt{\langle[(\mu_{ij}-\bar{\mu}_i)/w_{ij}]^2\rangle}$, the root-mean-square shift of the predicted mean $\mu_{ij}$ of the $i$th FRB at the $j$th posterior draw from its posterior average $\bar{\mu}_i$, in units of the predictive width $w_{ij}$. We find $\delta=0.02$ ($0.05$) for S19 (S25) when DMz is predicted from the kSZ samples, which is negligible. 

The combined statistic $T=\chi^2_\mathrm{pred}+\bar{T}_\mathrm{PIT}$ is then compared with a $\chi^2_{n_\mathrm{d}+n_\mathrm{FRB}}$ distribution, and we report the posterior predictive $p$-value,
\begin{equation}
\label{eqn:p_PPD}
p_\mathrm{PPD} = S_{\chi^2_{n_\mathrm{d}+n_\mathrm{FRB}}}\left(\chi^2_\mathrm{pred}+\bar{T}_\mathrm{PIT}\right),
\end{equation}
where $S_{\chi^2_k}$ is the survival function of the $\chi^2$ distribution with $k$ degrees of freedom. A small $p_\mathrm{PPD}$ indicates that the observed data are an atypically poor realization of the fitted model. We additionally use a held-out, consistency-mode variant of this statistic, $\tilde{p}$, in which the sample under test is excluded from the fit, its predictive band is obtained from the posterior conditioned on the remaining data, 
\begin{equation}
\label{eqn:p_tilde}
\tilde{p}_s=\begin{cases}S_{\chi^2_{n_s}}\left(\chi^2_{\mathrm{pred},s}\right) & \text{for the kSZ samples},\\[4pt] S_{\chi^2_{n_\mathrm{FRB}}}\left(\bar{T}_\mathrm{PIT}\right) & \text{for DMz}.\end{cases}
\end{equation}

\newpage

\subsection{Shift Test of the Power Spectrum Suppression}
\label{subsec:Sshift}

As a complement that does not rely on the Gaussian approximations above, we test whether adding a sample $X$ to the remaining data $R$ shifts the inferred matter power spectrum suppression, $S\equiv S(k=1\,h\,\mathrm{Mpc}^{-1},z=0)$, by more than expected. The observed shift is the difference of posterior means with and without $X$,
\begin{equation}
\label{eqn:S_shift_obs}
\Delta_\mathrm{obs}=\langle S\rangle_{R+X}-\langle S\rangle_{R}.
\end{equation}
We obtain its null distribution with $M$ mock realizations of $X$. For the $m$th mock, we draw the true parameters $\boldsymbol{\Gamma}^\ast_m$ from the posterior of $R$, generate a mock dataset $\mathbf{d}^\ast_{X,m}$ from the model at $\boldsymbol{\Gamma}^\ast_m$ with noise from the sample's total covariance (for DMz, mock FRB DMs at the observed redshifts), and compute the posterior mean of $S$ after reweighting the $J$ posterior draws $\boldsymbol{\Gamma}_j$ of $R$ by the likelihood of the mock dataset (nested importance reweighting, $w_{jm}=\mathcal{L}_X\!\left(\mathbf{d}^\ast_{X,m}\,\middle|\,\boldsymbol{\Gamma}_j\right)$),
\begin{equation}
\label{eqn:S_shift_mock}
\Delta^\ast_m=\frac{\sum_{j=1}^{J}w_{jm}\,S(\boldsymbol{\Gamma}_j)}{\sum_{j=1}^{J}w_{jm}}-\frac{1}{J}\sum_{j=1}^{J}S(\boldsymbol{\Gamma}_j),
\end{equation}
where $\mathcal{L}_X$ is the likelihood of sample $X$. The $p$-value is the fraction of mocks whose shift is at least as large as the observed one,
\begin{equation}
\label{eqn:p_S}
p_S=\frac{1}{M}\sum_{m=1}^{M}\Theta\!\left(|\Delta^\ast_m|-|\Delta_\mathrm{obs}|\right),
\end{equation}
where $\Theta(x)=1$ for $x\ge0$ and $0$ otherwise. A low $p_S$ indicates that the sample shifts $S$ by more than its own measurement noise would typically produce under the shared-$\boldsymbol{\Gamma}$ model, not necessarily that the sample disagrees with the rest of the data: it can also arise when the sample is simply informative, constraining a part of parameter space the other data leave comparatively unconstrained.

\subsection{Predicting X-ray Gas Mass Fractions}
\label{subsec:xray_ppd}

We test whether models conditioned on DMz and kSZ predict the X-ray gas mass fractions of Section~\ref{subsec:xray_data}, which are never fit. For each X-ray dataset $x$ with $n_x$ data points, we compute the predictive $\chi^2$ of Equation~\ref{eqn:chi2_pred} for that dataset, and its $p$-value,
\begin{equation}
\label{eqn:p_xray}
\begin{aligned}
\chi^2_{\mathrm{pred},x} & =(\mathbf{d}_x-\bar{\mathbf{m}}_x)^T\left(\mathbf{C}_x+\boldsymbol{\Sigma}_{m,x}\right)^{-1}(\mathbf{d}_x-\bar{\mathbf{m}}_x), \\
p_x & = S_{\chi^2_{n_x}}\!\left(\chi^2_{\mathrm{pred},x}\right),
\end{aligned}
\end{equation}
where $\mathbf{d}_x$ are the measured gas mass fractions, $\bar{\mathbf{m}}_x$ and $\boldsymbol{\Sigma}_{m,x}$ are the mean and model covariance of their prediction over posterior draws, and $\mathbf{C}_x$ is the measurement covariance of the dataset, including the propagated mass uncertainty where applicable. A small $p_x$ indicates that the dataset is not predicted by the conditioning data. We do so for the posterior conditioned on all four samples, and on all but one of DMz, BGS, LRG, or ELG, to identify which sample drives any tension.

\subsection{Expected Log Predictive Density under Leave-One-Sample-Out Cross-Validation}
\label{subsec:ELPD}

To compare the predictive performance of the S19 and S25 models directly, we use the expected log predictive density (ELPD) under leave-one-sample-out cross-validation, rather than $T_\mathrm{PIT}$ or $\chi^2$. Unlike $\chi^2$-type statistics, the log score underlying ELPD is a strictly proper scoring rule~\citep{gneiting2007strictly}: its expectation under the true data-generating distribution is uniquely optimized when the forecast equals that true distribution. In-sample $\ln\mathcal{L}$, by contrast, improves with every added parameter regardless of whether that parameter is genuinely constrained, making it unsuitable for model ranking on its own.

For each sample $s$, we refit the model to a conditioning set $R$ of the remaining samples and evaluate the resulting out-of-sample predictive density at $s$'s own data, averaged over $J$ posterior draws $\boldsymbol{\Gamma}^j$ of that fit,
\begin{equation}
\label{eqn:ELPD}
\mathrm{ELPD}_s = \log\left[\frac{1}{J}\sum_{j=1}^{J} p\!\left(\mathbf{d}_s \,\middle|\, \boldsymbol{\Gamma}^{j}\right)\right], \quad \boldsymbol{\Gamma}^j\sim p(\boldsymbol{\Gamma}\,|\,R),
\end{equation}
using the posterior from an independent refit for each held-out sample and conditioning set. Here $p(\mathbf{d}_s|\boldsymbol{\Gamma})$ is the joint likelihood of the entire data of sample $s$: the Gaussian likelihood with the sample's total covariance for the kSZ samples (whose normalization constant cancels in model comparison), and the FRB likelihood (Equation~\ref{eqn:single_FRB_likelihood}) for DMz, with host parameters drawn from the DMz-only posterior because the conditioning data do not constrain them. The conditioning sets $R$ are all other data, and all other data except each one of the remaining samples. 

We compare the two models through $\Delta\mathrm{ELPD}_s = \mathrm{ELPD}_s^\mathrm{S25} - \mathrm{ELPD}_s^\mathrm{S19}$, evaluated at a common baseline configuration for each model and with the same $R$ for both, with positive (negative) values favoring S25 (S19). We quote $\Delta\mathrm{ELPD}_s$ with an uncertainty that combines, in quadrature, the Monte-Carlo error from the finite number of posterior draws (bootstrap over draws) and the data error (the standard deviation of $\Delta\mathrm{ELPD}_s$ over mock datasets generated from posterior draws, taking the larger value of the two models).

\newpage

\section{Results}\label{sec:results}

\begin{figure*}[ht!]
\centering
\includegraphics[width=\textwidth]{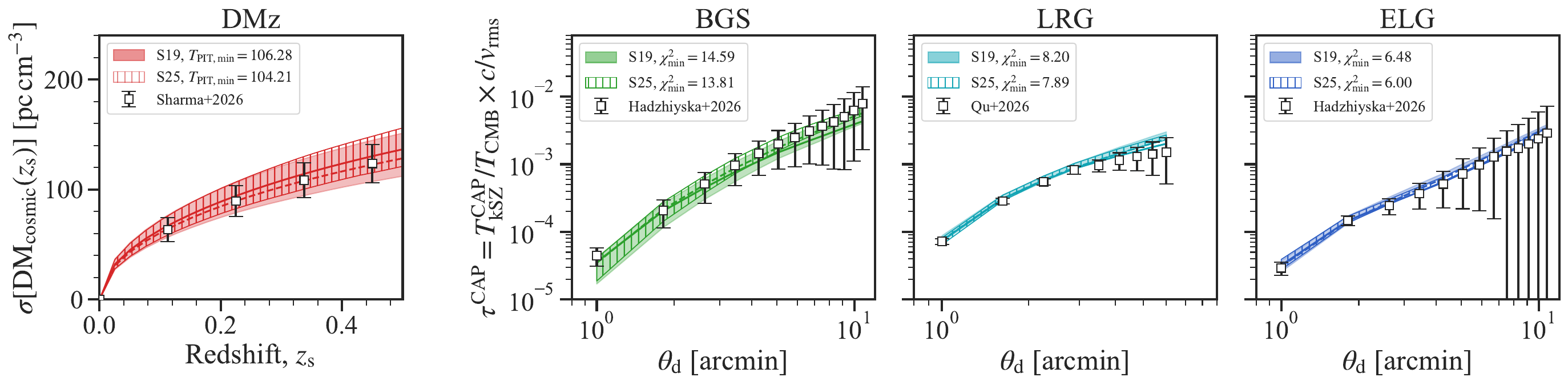}
\includegraphics[width=\textwidth]{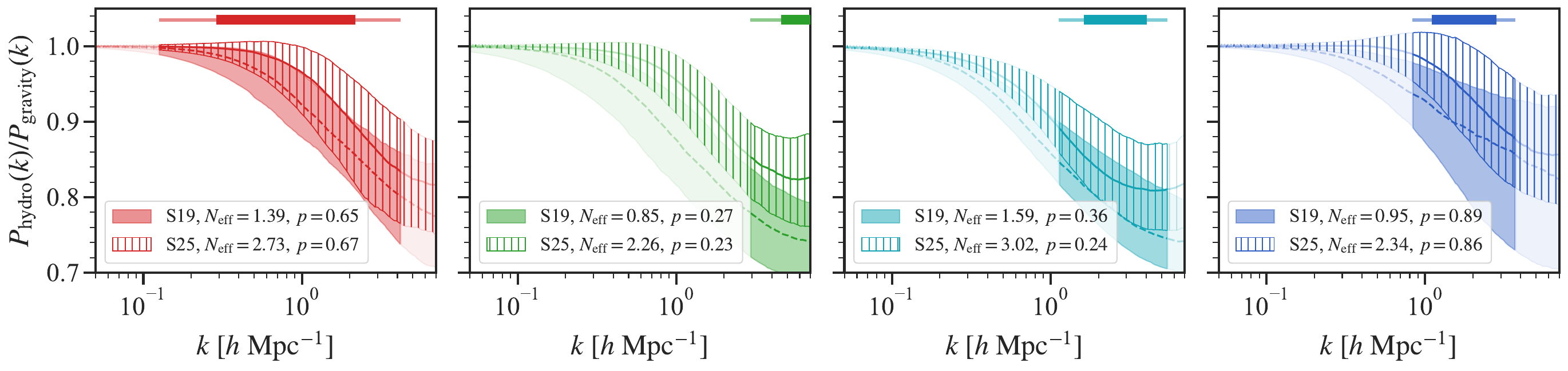}
\includegraphics[width=\textwidth]{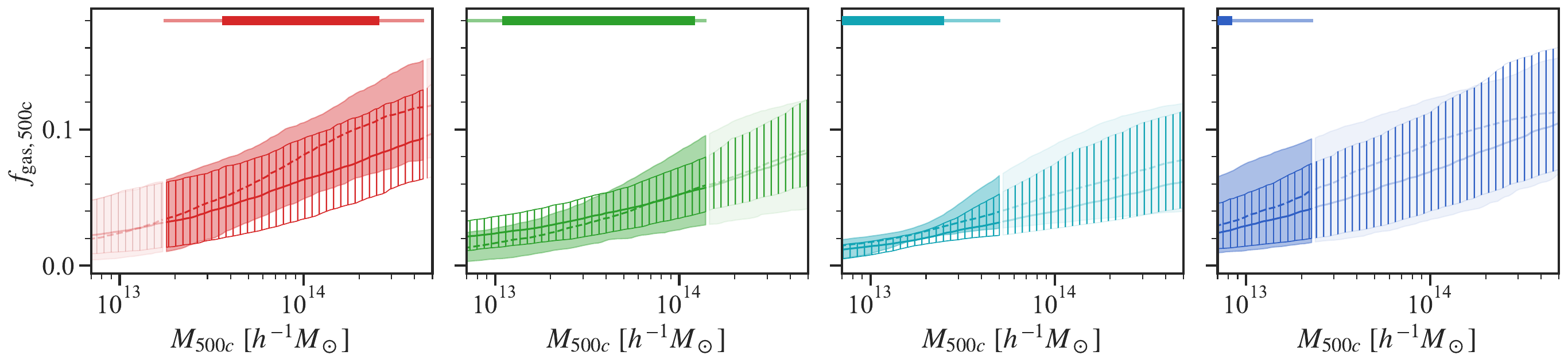}
\caption{Individual sample fits with the S19 and S25 baryonification models. \textit{Upper panels:} We show the data and results for the scatter of the cosmic FRB dispersion measure, $\sigma[\mathrm{DM}_\mathrm{cosmic}(z_\mathrm{s})]$ (Equation~\ref{eqn:DM_variance}), versus source redshift~\citep{2026NatAs.tmp..196S}, and the kSZ CAP-filtered optical depth profile, $\tau^\mathrm{CAP}(\theta_\mathrm{d})$ (Equation~\ref{eqn:tau_CAP}), versus aperture radius for BGS, LRG, and ELG galaxy samples~\citep{2026arXiv260419745H, 2026arXiv260419744Q}. The kSZ error bars are computed using the total covariance, which includes the HOD (Appendix~\ref{app:HOD}) and $r$-parameter covariance. The bands show the 68\% credible regions of the model prediction from the posterior, and the lines show the Maximum-a-Posteriori (MAP) model. The DMz data points are a binned display of the measured scatter from \citet{2026NatAs.tmp..196S}; the fit itself uses the DMs and redshifts of the individual FRBs. The legends report the minimum $\chi^2_\mathrm{min}$ (Equation~\ref{eqn:kSZ_chisq}) for the kSZ samples, and the minimum $T_\mathrm{PIT}$ (Equation~\ref{eqn:T_PIT}) for DMz sample. \textit{Middle panels}: We show the inferred matter power spectrum suppression at $z=0$, $S(k) = P_\mathrm{hydro}(k)/P_\mathrm{gravity}(k)$. The horizontal bar in each panel shows each sample's sensitivity to $k$ (thick: top 2/3, thin: top 1/3 of peak sensitivity; Appendix~\ref{app:sensitivity_calculation}), and the $S(k)$ posterior median and 68\% credible interval is shown at reduced opacity outside this range, where the constraint is model/prior- rather than data-dominated. The legends report the effective number of constrained parameters $N_\mathrm{eff}$ (see Section~\ref{subsec:single_sample_stat}), and the goodness-of-fit $p$-value. All four samples are adequately described by both models ($p=0.23$--$0.89$). \textit{Bottom panels}: We show the inferred halo gas mass fraction, $f_\mathrm{gas,500c}=M_\mathrm{gas,500c}/M_\mathrm{500c}$, versus $M_\mathrm{500c}$ at $z=0$. The horizontal bar in each panel shows the range of halo mass to which each sample is most sensitive, and the posterior is shown at reduced opacity outside this range.}
\label{fig:single_sample_fits}
\end{figure*}

\setlength{\tabcolsep}{18pt}
\begin{deluxetable*}{lccccc}
\label{table:consistency}
\tabletypesize{\footnotesize}
\tablewidth{0pt}
\tablecaption{Per-sample consistency summary for the baseline S19 (7-parameter) and S25 (9-parameter) models. Each row is one sample. The first column group tests whether the sample is fit well on its own (single-sample fit, Section~\ref{subsec:single_sample_stat}). The remaining column groups test whether the sample agrees with the other data: the held-out posterior predictive $p$-value $\tilde{p}$ (Section~\ref{subsec:PPD}), and the $p$-value of the shift of the matter power spectrum suppression when the sample is added to the other data (Section~\ref{subsec:Sshift}). Shift-test values below $0.05$ are in bold.}
\tablehead{
\colhead{Sample} &
\multicolumn{2}{c}{Single-sample fit} &
\multicolumn{2}{c}{PPD $\tilde{p}$ (sample held out)\tablenotemark{c}} &
\colhead{$S(k=1)$ shift} \\
\cline{2-3} \cline{4-5}
\colhead{} &
\colhead{$\chi^2_{\rm min}$ (dof)\tablenotemark{a}} &
\colhead{$p$} &
\colhead{All other data} &
\colhead{LRG-free\tablenotemark{d}} &
\colhead{$p_S$\tablenotemark{e}}
}
\startdata
\cutinhead{S19 (7 parameters)}
DMz & 106.28 (112.6)\tablenotemark{b} & 0.650 & 0.211 & 0.379 & $\mathbf{0.044}$ \\
BGS & 14.59 (12.2) & 0.275 & 0.300 & 0.296 & 0.472 \\
LRG & 8.20 (7.4) & 0.356 & 0.134 & \nodata & $\mathbf{0.042}$ \\
ELG & 6.48 (12.1) & 0.892 & 0.560 & 0.894 & $\mathbf{0.012}$ \\
\cutinhead{S25 (9 parameters)}
DMz & 104.21 (111.3)\tablenotemark{b} & 0.670 & 0.529 & 0.724 & 0.452 \\
BGS & 13.81 (10.7) & 0.227 & 0.231 & 0.257 & 0.682 \\
LRG & 7.89 (6.0) & 0.245 & 0.097 & \nodata & $\mathbf{0.013}$ \\
ELG & 6.00 (10.7) & 0.856 & 0.805 & 0.917 & 0.209 \\
\enddata
\tablenotetext{a}{Number of data points for each sample are $n_{\rm BGS}=13$, $n_{\rm LRG}=9$, and $n_{\rm ELG}=13$. Degrees of freedom are defined as dof $= n - N_{\rm eff}$. Measurement S/N for the kSZ measurements of the three galaxy samples are 3.4, 13.0, and 6.2 for BGS, LRG, and ELG, respectively.}
\tablenotetext{b}{For DMz, the statistic is $T_{\rm PIT,min}$ (Equation~\ref{eqn:T_PIT}) and the dof is $n_{\rm FRB}-N_{\rm eff}$, with $n_{\rm FRB}=114$.}
\tablenotetext{c}{The held-out, consistency-mode variant of the posterior predictive $p$-value (Equations~\ref{eqn:p_tilde} and \ref{eqn:chi2_pred}), conditioned on all other data.}
\tablenotetext{d}{LRG-free conditioning set: all other data except LRG. For LRG, this coincides with all other data (DMz+BGS+ELG).}
\tablenotetext{e}{Fraction of mocks with a larger shift of $S(k=1\,h\,\mathrm{Mpc}^{-1},z=0)$ than observed when the sample is added to all other data (Section~\ref{subsec:Sshift}).}
\vspace{-0.8cm}
\end{deluxetable*}

\vspace{-0.8cm}

We organize our results around the diagnostics introduced in Section~\ref{sec:metrics}, applied in order of increasing scope. In Section~\ref{subsec:single_sample_gof}, we first ask whether each dataset, taken on its own, is adequately described by the \citet[S19;][]{2019JCAP...03..020S} and \citet[S25;][]{2025JCAP...12..043S} models (Appendix~\ref{app:analytical_gas_density_profile_models}). Section~\ref{subsec:cross_sample_consistency} then asks whether the four datasets are mutually consistent when combined, using the held-out and joint posterior predictive $p$-values, a shift test of the matter power spectrum suppression, and the ability of the models to predict independent X-ray gas mass fractions. Across these tests, LRG shows the weakest agreement with the other data at the $\lesssim2.5\sigma$ level. As a precaution, Section~\ref{subsec:model_comparison} restricts the baseline S19-versus-S25 model comparison to the three LRG-free combinations. Section~\ref{subsec:constraints_from_DMz_BGS_ELG} presents the resulting joint constraints on the matter power spectrum suppression and the halo gas mass fractions, together with the LRG-inclusive results, and Section~\ref{subsec:robustness_of_constraints} tests the robustness of the joint constraints.

\subsection{Single-Sample Goodness of Fit}
\label{subsec:single_sample_gof}

We first fit each dataset independently and assess whether the dataset is a plausible realization of the resulting best-fit of that model. We quantify this using the single-sample $\chi^2_\mathrm{min}$ (Equation~\ref{eqn:kSZ_chisq}, for the kSZ samples) or $T_\mathrm{PIT,min}$ (Equation~\ref{eqn:T_PIT}, for DMz), evaluated at the MAP sample, and its associated $p$-value read off the $\chi^2$ survival function with effective number of degrees of freedom $\mathrm{dof} = n_s - N_\mathrm{eff}$, where $n_s$ is the length of the data vector, and $N_\mathrm{eff}$ is the effective number of parameters constrained by the data (Equation~\ref{eqn:N_eff}). 

The effective number of parameters constrained by each sample in S19 (S25) models are $N_\mathrm{eff}^\mathrm{DMz} = 1.39 (2.73)$, $N_\mathrm{eff}^\mathrm{BGS} = 0.85 (2.26)$, $N_\mathrm{eff}^\mathrm{LRG} = 1.59 (3.02)$, and $N_\mathrm{eff}^\mathrm{ELG} = 0.95 (2.34)$. The consistently larger $N_\mathrm{eff}$ in S25 reflects two features specific to that model. First, the normalization of the stellar-to-halo-mass (SHM) relation ($A$, Equation~\ref{eqn:S19_f_star}) is free only in S25, and constrained by the external SHM prior discussed in Appendix~\ref{app:analytical_gas_density_profile_models}, thus registering the combination of $A$ and $\eta$ (high-mass slope of the SHM relation) as a constrained degree of freedom in every sample. Second, the inner cold gas normalization introduced in S25 model ($c_\mathrm{iga}$, Equation~\ref{eqn:S25_f_iga}), with no S19 analog, constrains another degree of freedom with current data.

We illustrate our results in Figure~\ref{fig:single_sample_fits} and summarize them in Table~\ref{table:consistency} (left-hand columns). The FRB DM\rule[0.5ex]{0.6em}{0.7pt}$z$ observations are well-described by both models ($T_\mathrm{PIT,min}/\mathrm{dof}=106.28/112.6$ and $104.21/111.3$ for S19 and S25, yielding $p=0.65$ and $0.67$, respectively), a conclusion reinforced by the independent, bootstrap-calibrated quantile-quantile test illustrated in Figure~\ref{fig:S19_S25_goodness_of_fit} (Appendix~\ref{app:dmz_gof}), which gives calibrated two-sided $p$-values of $0.75$ (S19) and $0.93$ (S25). The BGS ($14.59/12.2$ and $13.81/10.7$, $p=0.27$ and $0.23$), LRG ($8.20/7.4$ and $7.89/6.0$, $p=0.36$ and $0.24$), and ELG ($\chi^2_\mathrm{min}/\mathrm{dof}=6.48/12.1$ and $6.00/10.7$, $p=0.89$ and $0.86$) measurements are likewise well fit. All four samples are therefore adequately described by both models when fit on their own, so the tests below probe the consistency of the samples with one another rather than the quality of the individual fits.

We next inspect the single-sample inferred constraints on the matter power spectrum suppression, $S(k)=P_\mathrm{hydro}(k)/P_\mathrm{gravity}(k)$, illustrated in Figure~\ref{fig:single_sample_fits}. The 68\% credible region of $S(k)$ is obtained by propagating the posterior of the gas profile parameters $\boldsymbol{\Gamma}$ through the halo model. For every sample, the credible regions pinch to $S(k) \rightarrow 1$ at $k \lesssim 0.1~h\,\mathrm{Mpc}^{-1}$, where both models revert to the gravity-only prediction, and widen towards small scales, where the suppression is set by the gas density profile parameters (as well as back-reaction parameter in S25). The scales at which each probe is actually sensitive to feedback are shown at higher opacity; outside these ranges, the credible regions reflect the effects of model parameterization and extrapolation, rather than a data-driven constraint. For an individual probe, the $S(k)$ inferred with S19 and S25 marginally differ in shape. Injection-recovery tests (Appendix~\ref{app:emulator_only_test}) show that these differences arise from the low S/N of current single-sample measurements, rather than from a genuine disagreement between the two models. These differences may also partly reflect the different treatments of back-reaction in the S19 and S25 parameterizations (Appendix~\ref{app:analytical_gas_density_profile_models}), although their impact on $S(k)$ is expected to be confined primarily to scales smaller than those probed in our analysis.

Finally, we inspect the single-sample constraints on the halo gas mass fraction, $f_\mathrm{gas,500c}=M_\mathrm{gas,500c}/M_\mathrm{500c}$ at $z=0$ (Figure~\ref{fig:single_sample_fits}, bottom panels). In both models, $f_\mathrm{gas,500c}$ rises with halo mass. As for $S(k)$, each sample constrains $f_\mathrm{gas,500c}$ only within the range of halo mass to which it is sensitive: DMz and BGS probe high-mass groups and clusters ($M_\mathrm{500c}\approx10^{13.5}$--$10^{15}\,h^{-1}M_\odot$), whereas LRG and ELG are sensitive to lower-mass groups ($M_\mathrm{500c}\lesssim5\times10^{13}\,h^{-1}M_\odot$), and outside these ranges the posterior reflects the model parameterization rather than the data. Within these ranges, the 68\% credible regions of S19 and S25 overlap.

These single-sample results hold irrespective of which other data are included in a joint fit in the coming sections: each sample is individually adequate, and we next ask whether the samples are mutually consistent under a shared $\boldsymbol{\Gamma}$ (Section~\ref{subsec:cross_sample_consistency}).

\begin{figure*}[ht!]
\centering
\includegraphics[width=\textwidth]{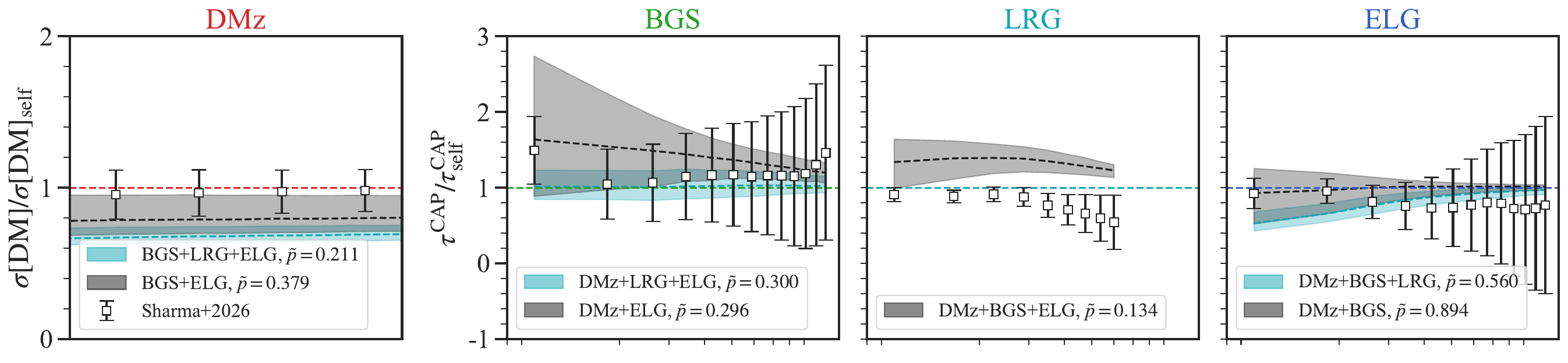}
\includegraphics[width=\textwidth]{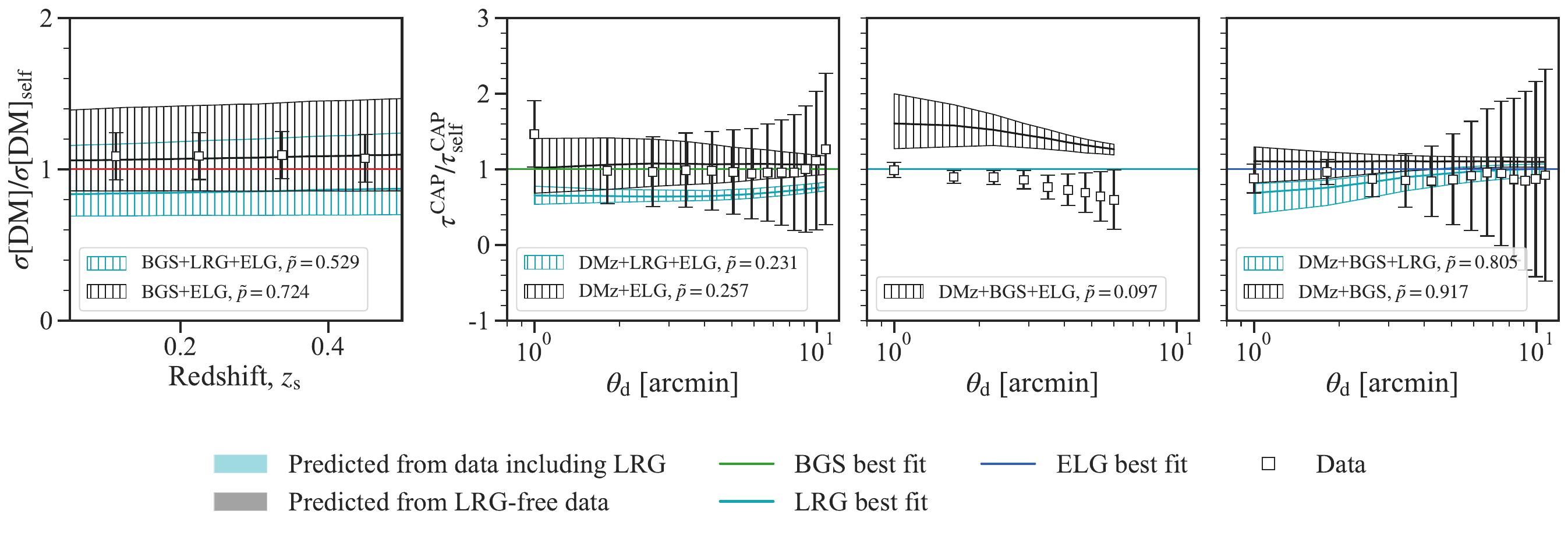}
\caption{Cross-sample consistency, tested by predicting DMz and each kSZ sample from the other datasets (see Section~\ref{subsec:PPD}). We show the posterior predictive distribution for S19 (upper panels) and S25 (lower panels). In each panel, either DMz or one kSZ sample (BGS, LRG, or ELG) is held-out, while the model is conditioned on the remaining data. The resulting posterior is then used to predict the held-out DM variance, $\sigma[\mathrm{DM}]$, or optical-depth profile, $\tau^{\rm CAP}(\theta_\mathrm{d})$, providing a consistency test of the joint model. All profiles are divided by $\sigma[\mathrm{DM}]_\mathrm{self}$ or $\tau^{\rm CAP}_\mathrm{self}(\theta_\mathrm{d})$, the median profile from fitting that sample alone, so the horizontal line at unity is the sample's own fit. The bands show the 68\% credible region of the prediction, and the lines show its median. Teal (gray) bands are predicted from conditioning data that include (exclude) LRG, with the conditioning set and the posterior predictive $p$-value, $\tilde{p}$, reported in each legend. The squares with error bars are the data, with the uncertainty from the total covariance (including the HOD and $r$-parameter covariance) propagated to the ratio. The predictions agree with the data for DMz, BGS, and ELG from both conditioning sets ($\tilde{p}=0.21$--$0.89$ for S19 and $0.23$--$0.92$ for S25). The LRG prediction conditioned on DMz+BGS+ELG lies above the measured profile at the smallest apertures, with $\tilde{p}=0.13$ (S19) and $0.10$ (S25).}
\label{fig:held_out_prediction}
\end{figure*}

\subsection{Cross-Sample Consistency}
\label{subsec:cross_sample_consistency}

We assess whether the four datasets are mutually consistent under a shared $\boldsymbol{\Gamma}$ assumption using three complementary tests: held-out posterior-predictive $p$-values ($\tilde{p}$, Equation~\ref{eqn:p_tilde}), which evaluate whether each sample is predicted well by the others; joint posterior-predictive $p$-values ($p_\mathrm{PPD}$, Equation~\ref{eqn:p_PPD}), which quantify the goodness of fit of different dataset combinations; and shift tests ($p_S$, Equation~\ref{eqn:p_S}), which measure how much adding a sample changes the inferred matter power spectrum suppression. We then use independent X-ray gas mass fractions to test the predictive power of the inferred gas profiles ($p_x$, Equation~\ref{eqn:p_xray}).

\setlength{\tabcolsep}{5pt}
\begin{deluxetable}{lcc}
\label{table:jointppd}
\tablewidth{0pt}
\tablecaption{Joint PPD $p$-values, $p_\mathrm{PPD}$ of Equation~\ref{eqn:p_PPD} (see Section~\ref{subsec:PPD}), as samples are added to the DMz+BGS baseline. The joint $p$-value decreases only slightly when the LRG sample is added to the conditioning set (S19: $0.527\to0.471$; S25: $0.592\to0.538$), and no combination shows a significant deficit.}
\tablehead{
\colhead{Data combination} &
\colhead{S19 (7 params)} &
\colhead{S25 (9 params)}
}
\startdata
DMz+BGS & 0.527 & 0.592 \\
DMz+BGS+LRG & 0.471 & 0.538 \\
DMz+BGS+ELG & 0.636 & 0.743 \\
DMz+BGS+LRG+ELG (full) & 0.449 & 0.605 \\
\enddata
\end{deluxetable}

\vspace{-0.8cm}

\setlength{\tabcolsep}{15pt}
\begin{deluxetable*}{lcccccc}
\label{table:xray_ppd}
\tablewidth{0pt}
\tablecaption{Posterior predictive $p$-values of the X-ray gas mass fraction datasets, which are never fit, for models conditioned on the indicated data (Section~\ref{subsec:xray_ppd}). Columns give the conditioning set: all four samples (DMz+BGS+LRG+ELG), and all but DMz, BGS, LRG, or ELG. $n_x$ is the number of data points. For S19, all datasets are well predicted from every conditioning set. For S25, the prediction from all four samples has low $p$-values ($0.010$--$0.097$), which are restored to $0.49$--$0.90$ when either LRG or ELG is removed, but not when DMz or BGS is removed. The eROSITA masses are galaxy--galaxy-lensing calibrated, whereas the CHEX-MATE masses are Planck SZ proxies and are not corrected for SZ mass bias. Given this calibration uncertainty, the predictive $p$-values should be regarded as indicative.}
\tablehead{\colhead{Dataset} & \colhead{$n_x$} & \colhead{All} & \colhead{All but DMz} & \colhead{All but BGS} & \colhead{All but LRG} & \colhead{All but ELG}}
\startdata
\cutinhead{S19 (7 parameters)}
eROSITA & 4 & 0.703 & 0.427 & 0.702 & 0.802 & 0.519 \\
CHEX-MATE & 4 & 0.814 & 0.331 & 0.933 & 0.964 & 0.713 \\
eFEDS & 8 & 0.596 & 0.490 & 0.626 & 0.538 & 0.446 \\
HSC-XXL & 6 & 0.520 & 0.343 & 0.516 & 0.545 & 0.261 \\
2MRS+eROSITA & 25 & 0.792 & 0.223 & 0.928 & 0.890 & 0.987 \\
\cutinhead{S25 (9 parameters)}
eROSITA & 4 & 0.022 & 0.031 & 0.0041 & 0.734 & 0.583 \\
CHEX-MATE & 4 & 0.010 & 0.063 & 0.012 & 0.896 & 0.755 \\
eFEDS & 8 & 0.060 & 0.078 & 0.018 & 0.502 & 0.689 \\
HSC-XXL & 6 & 0.097 & 0.102 & 0.069 & 0.508 & 0.490 \\
2MRS+eROSITA & 25 & 0.020 & 0.027 & 0.013 & 0.574 & 0.495 \\
\enddata
\end{deluxetable*}

\vspace{-0.5cm}

We first consider the held-out posterior-predictive $p$-value, $\tilde{p}$ (Equation~\ref{eqn:p_tilde}; Table~\ref{table:consistency}, central columns) to test whether a sample's observed measurement is a plausible realization of the model conditioned on the remaining datasets. DMz, BGS and ELG are consistently predicted by the other samples, with $\tilde{p}=0.21$--$0.56$ in S19 and $0.23$--$0.80$ in S25. LRG has the lowest predictive $p$-values in both models, $\tilde{p}=0.13$ (S19) and $0.10$ (S25), corresponding to $\approx1.5\sigma$ and $1.7\sigma$, respectively. As illustrated in Figure~\ref{fig:held_out_prediction}, the held-out DMz, BGS and ELG profiles agree with their measured counterparts, whereas the predicted LRG profile overestimates the observed kSZ amplitude in both the models. Quantifying this discrepancy through an amplitude rescaling of the DMz+BGS+ELG prediction (Appendix~\ref{app:mass_calibration}) gives $A_\mathrm{LRG}=0.66_{-0.08}^{+0.14}$, corresponding to a $2.3\sigma$ deficit after accounting for predictive uncertainty. Thus, the held-out predictions identify LRG as the sample with the largest departure from the shared-$\boldsymbol{\Gamma}$ prediction, although the discrepancy remains modest.

We next assess whether this departure significantly degrades the overall fit using the joint posterior-predictive $p$-values (Equation~\ref{eqn:p_PPD}, Table~\ref{table:jointppd}). The DMz+BGS baseline provides a good fit, with $p_{\mathrm{PPD}}=0.527$ ($0.592$) in S19 (S25). Adding ELG preserves this agreement ($p_{\mathrm{PPD}}=0.636$ ($0.743$)), while adding LRG instead lowers the value modestly ($p_{\mathrm{PPD}}=0.471$ ($0.538$)). The full four-dataset combination yields $p_{\mathrm{PPD}}=0.449$ ($0.605$). Thus, although LRG is less well-predicted by the other samples, including it does not produce a significant deterioration in the joint goodness of fit in either model.

The shift test of Section~\ref{subsec:Sshift} (Table~\ref{table:consistency}, last column) provides a complementary diagnostic by testing whether adding a sample shifts the inferred matter power spectrum suppression, $S(k=1\,h\,\mathrm{Mpc}^{-1})$, more than expected from that sample's measurement noise under the shared-$\boldsymbol{\Gamma}$ model (Equation~\ref{eqn:p_S}). A low shift-test $p$-value does not, by itself, establish disagreement with the other datasets: it can also arise when a sample contributes substantial new constraining information in a region of parameter space that the existing data leave weakly constrained. In S19, adding DMz, LRG, or ELG gives $p_S=0.044$, $0.042$, and $0.012$, respectively, whereas in S25 only LRG is flagged ($p_S=0.013$). Part of this difference reflects the models' different effective parameter flexibility: S19 constrains only $N_\mathrm{eff}\approx1$ parameter per sample on average, compared to $N_\mathrm{eff}\approx2$--$3$ in S25 (Section~\ref{subsec:single_sample_gof}). Consequently, adding an informative sample can produce a larger posterior shift in S19, where fewer effective parameters are available to accommodate the additional information, without necessarily indicating inconsistency with the existing measurements.

The DMz flag in S19 illustrates this distinction. DMz is sensitive to the gas content of high-mass groups and clusters ($M_\mathrm{500c}\approx10^{13.5}$--$10^{15}\,h^{-1}M_\odot$; Section~\ref{subsec:single_sample_gof}), a mass regime nominally covered by BGS. However, BGS has substantially lower measurement S/N than LRG and ELG ($3.4$, compared to $13.0$ and $6.2$, respectively; Table~\ref{table:consistency}), while LRG and ELG primarily probe lower-mass groups. DMz therefore adds constraining power at the cluster-mass end that is only weakly captured by the kSZ measurements. Crucially, DMz also passes its held-out prediction test in S19 ($\tilde{p} = 0.21$), so its shift-test flag is not accompanied by a failure of the other datasets to predict it. Moreover, removing DMz from the S19 conditioning set degrades the predictions for independent X-ray gas mass fractions, lowering the predicted-to-measured ratios shown in Figure~\ref{fig:xray_fgas_prediction_ratio} (Appendix~\ref{app:xray_predictive_check}). Together, these results support interpreting the DMz shift as additional cluster-scale information not captured by the kSZ samples alone, rather than as evidence that DMz disagrees with them.

To test the inferred gas profiles against an independent observable, we evaluate their posterior predictions for the X-ray gas mass fractions (Table~\ref{table:xray_ppd}, Figure~\ref{fig:xray_fgas_prediction_ratio}). The two models exhibit markedly different behavior. In S19, all five X-ray datasets are well predicted by every conditioning set ($p_x=0.22$--$0.99$), although removing DMz degrades the agreement, indicating that FRB measurements contribute importantly to reproducing the independent cluster gas measurements. In S25, the full conditioning set yields substantially poorer agreement ($p_x=0.010$--$0.097$), with three of the five datasets having $p_x<0.05$. Removing either LRG or ELG from the conditioning set restores good agreement ($p_x=0.49$--$0.90$), whereas removing DMz or BGS does not ($p_x=0.004$--$0.10$). The comparable improvement upon removing ELG indicates that this behavior is not uniquely attributable to LRG, but rather reflects the influence of the group-scale kSZ measurements on the inferred cluster gas profiles in S25.

These differences may arise from the distinct prescriptions for gas extent and associated parameter degeneracies in the two models. In S19, the truncation radius, $\theta_\mathrm{ej}$, is a single free parameter with no halo-mass dependence, so the cluster-mass sensitivity of DMz provides a direct constraint on this parameter. However, posterior comparisons across conditioning sets (Figure~\ref{fig:param_posteriors}) show that including LRG shifts the all-sample posterior on $\theta_\mathrm{ej}$ toward the LRG-only preference, indicating that DMz does not dominate the joint constraint on gas extent. In S25, by contrast, the truncation radius, $\epsilon(\nu)\,r_{200}$, is tied to halo peak height and has no independently adjustable amplitude, making cluster-scale predictions dependent on constraints from the other shared profile parameters. Including LRG shifts the S25 profile-shape parameters $\log M_c$, $\theta_c$, and $\mu_\beta$ toward the LRG-only constraints relative to DMz+BGS+ELG. In this parameterization, increasing $M_c$ toward cluster masses suppresses the predicted cluster gas fractions, consistent with the lower S25 predictions in Figure~\ref{fig:xray_fgas_prediction_ratio}. Thus, although LRG influences the inferred gas profiles in both models, its impact on cluster-scale predictions differs: S19 retains good X-ray predictive agreement across conditioning sets, whereas S25 exhibits substantially poorer agreement when both LRG and ELG are included. This contrast likely reflects the interplay between the gas-extent prescriptions, parameter degeneracies, and the halo-mass and redshift ranges probed by the samples; the present tests do not isolate a unique mechanism.

\begin{figure}[h]
\centering
\includegraphics[width=\columnwidth]{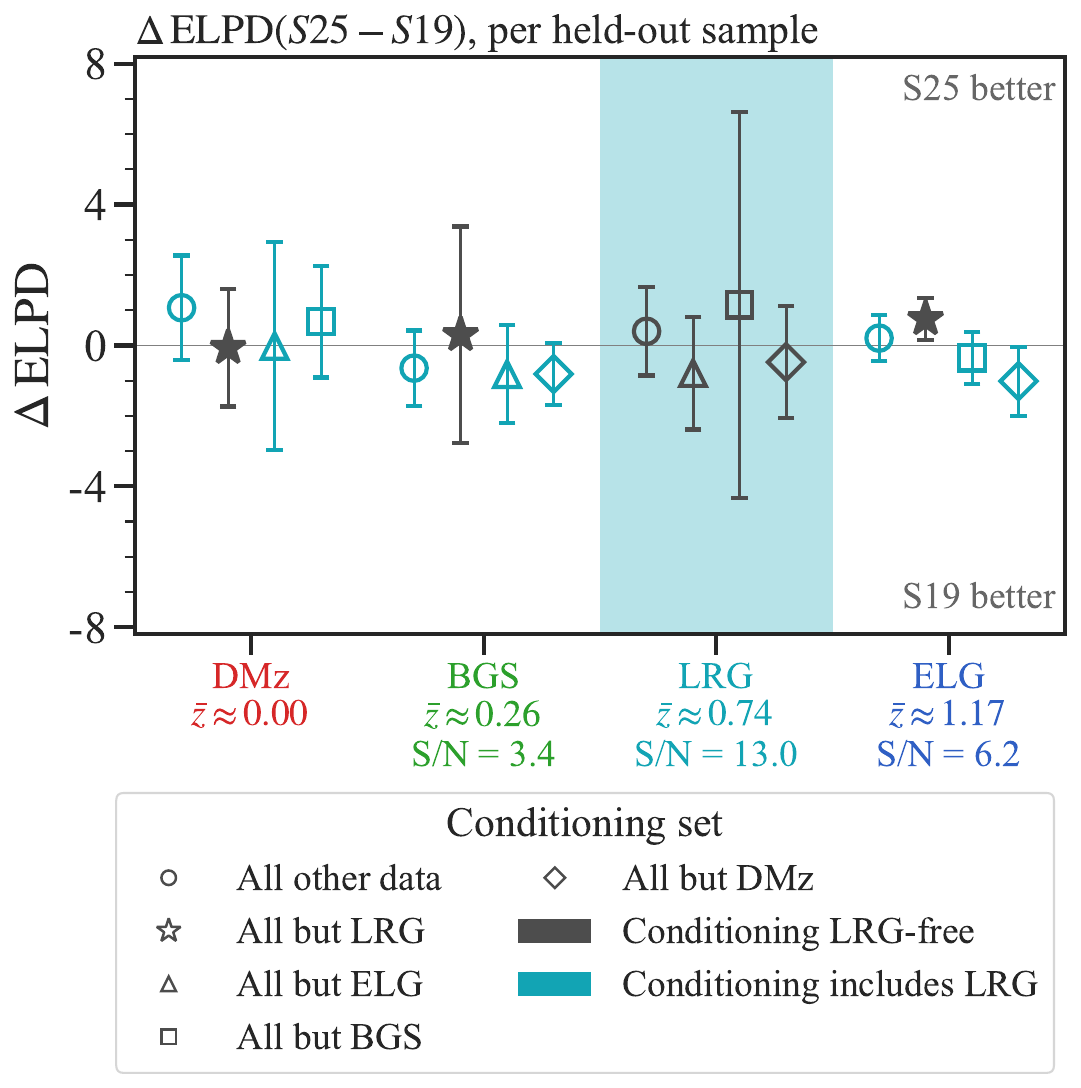}
\caption{The predictive performance of the S25 model relative to the S19 model for held-out samples (see Section~\ref{subsec:ELPD}). We show the difference in expected log predictive density, $\Delta \mathrm{ELPD}_s = \mathrm{ELPD}^\mathrm{S25}_s - \mathrm{ELPD}^\mathrm{S19}_s$ (Equation~\ref{eqn:ELPD}), for each held-out sample $s$ (DMz, BGS, LRG, ELG); positive values favor S25. Error bars combine the Monte-Carlo and data errors in quadrature. Marker shapes show the sample dropped from the conditioning set. Teal (gray) markers have conditioning sets that include (exclude) LRGs. The shaded column represents the LRG held-out sample calculations. The redshift at peak sensitivity $\bar{z}$ and the kSZ measurement S/N are listed under each sample. Because LRG shows mild tension with the other samples (Figure~\ref{fig:held_out_prediction}), only the filled stars (DMz, BGS, and ELG held-out, with LRG absent from both the conditioning set, and the held-out sample) are used to assess model preference, and all three show no significant difference ($|\Delta \mathrm{ELPD}_s| \sim 0$ within the uncertainties).}
\label{fig:ELPD_S19_vs_S25}
\end{figure}

\begin{figure*}[ht!]
\centering
\includegraphics[width=\textwidth]{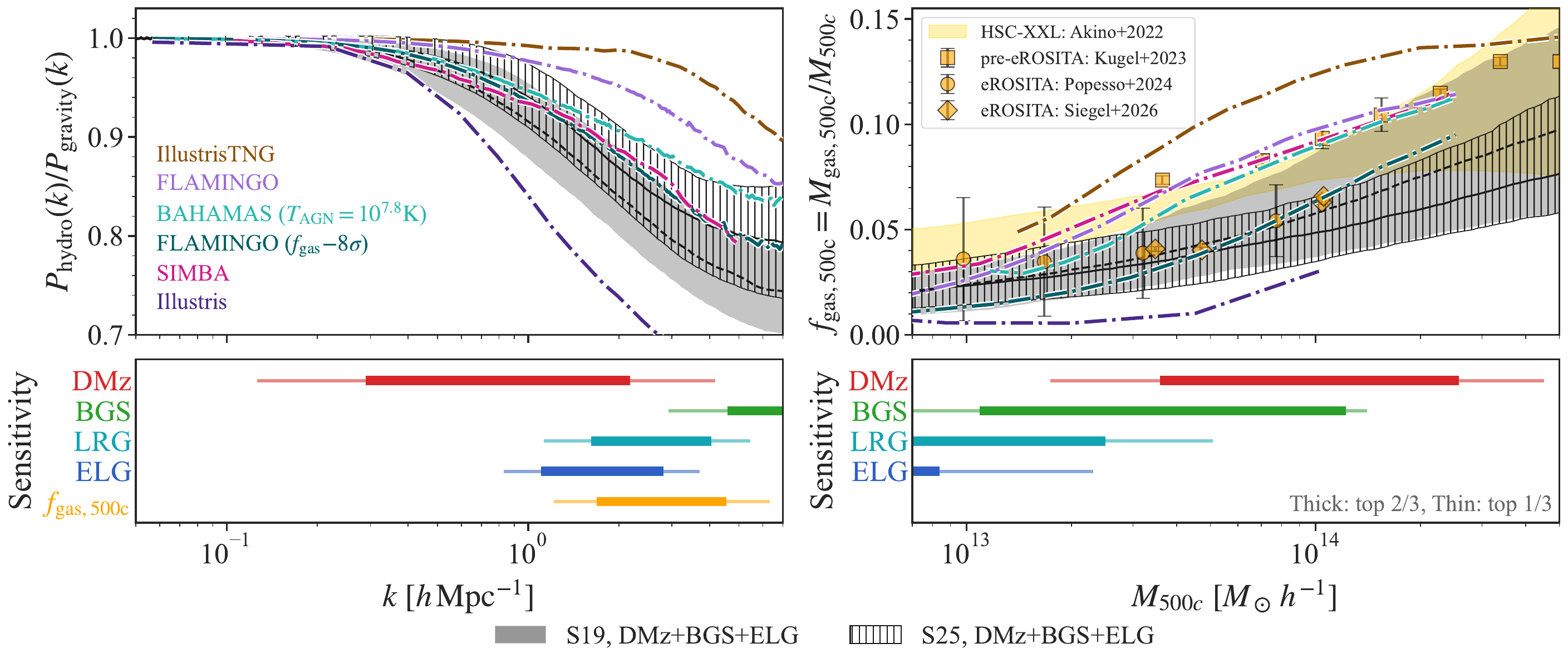}
\caption{The matter power spectrum suppression and gas mass fractions inferred from DMz+BGS+ELG, compared to hydrodynamical simulations and X-ray observations. We show posterior medians and 68\% credible regions for S19 and S25 models. \textit{Upper left}: The power spectrum suppression, $S(k) = P_\mathrm{hydro}(k)/P_\mathrm{gravity}(k)$, at redshift $z=0$, compared to hydrodynamical simulations: IllustrisTNG~\citep{2019ComAC...6....2N}, FLAMINGO~\citep{2023MNRAS.526.4978S}, BAHAMAS~\citep[fiducial run with $T_\mathrm{AGN} = 10^{7.8}\mathrm{K}$;][]{2017MNRAS.465.2936M}, SIMBA~\citep{2019MNRAS.486.2827D}, Illustris~\citep{2015A&C....13...12N}, and the FLAMINGO variant with the halo gas mass fraction lowered by $8\sigma$~\citep{2023MNRAS.526.4978S}. \textit{Upper right}: The halo gas mass fraction, $M_\mathrm{gas, 500c}/M_\mathrm{500c}$, versus halo mass, $M_\mathrm{500c}$, at redshift $z=0$, compared to measurements from HSC-XXL~\citep{2022PASJ...74..175A}, pre-eROSITA~\citep[hydrostatic masses corrected for a hydrostatic bias of $b_\mathrm{HSE}=0.743$;][]{2023MNRAS.526.6103K}, and eROSITA~\citep{2024arXiv241116555P, 2026ApJ..1003..151S}. \textit{Bottom panels}: The ranges of scales (left) and halo mass (right) to which each probe is most sensitive (Equation~\ref{eqn:kSZ_DMz_1D_sensitivity}), computed using only the one-halo term. The bottom-left panel additionally includes the halo-mass-function-averaged $f_\mathrm{gas, 500c}$ sensitivity (Equation~\ref{eqn:fgas_1D_sensitivity}). Thick (thin) bars show where the sensitivity exceeds 2/3 (1/3) of its peak.}
\label{fig:SPk_fgas_S19_S25}
\end{figure*}

Taken together, the evidence points to LRG as the sample most consistently at the edge of agreement with the shared-$\boldsymbol{\Gamma}$ assumption, with a $2.3\sigma$ amplitude deficit, the lowest held-out predictive $p$-values, and a modest reduction in the joint $p_\mathrm{PPD}$ upon its inclusion. However, the discrepancies remain at the $\lesssim2.5\sigma$ level. The additional shift-test and X-ray predictive diagnostics are model-dependent: in S19, DMz, LRG, and ELG are flagged by the shift test despite all conditioning sets predicting the X-ray data well, whereas in S25 only LRG is flagged and the X-ray predictions deteriorate when either LRG or ELG is included. These results illustrate why a shift-test flag alone is insufficient to establish tension and why the poorer X-ray predictions cannot be attributed uniquely to LRG. Thus, while the amplitude offset consistently indicates a mild LRG tension, the model-dependent diagnostics neither establish incompatibility nor distinguish between a discrepancy in the LRG measurement and limitations of the shared gas-fraction model. We therefore adopt DMz+BGS+ELG as our fiducial conditioning set and report the LRG-inclusive results alongside it. Possible physical origins of the mild LRG tension are discussed in Section~\ref{subsec:lrg_tension}

\subsection{Baryonification Model Comparison}
\label{subsec:model_comparison}

Having established which combinations of data are mutually consistent, we next ask whether the additional physical complexity of the S25 model, with its explicit dark-matter back-reaction term (Equation~\ref{eqn:S25_backreaction}), cold-gas component (Equation~\ref{eqn:S25_iga}), and stellar-to-halo mass relation normalization (Equation~\ref{eqn:S19_f_star}), translates into genuinely better predictive performance than the simpler S19 model, or whether the two remain observationally indistinguishable at current precision.

Given the mild tension of LRG with the other data identified above, ELPD (Equation~\ref{eqn:ELPD}) comparisons that either hold out LRG or condition on it may partly reflect that tension, rather than a difference in predictive performance between S19 and S25 (open-markers in Figure~\ref{fig:ELPD_S19_vs_S25}). We therefore restrict the baseline model comparison to the three LRG-free combinations: holding out DMz while conditioning on BGS+ELG gives $\Delta\mathrm{ELPD}_\mathrm{DMz}=-0.06\pm1.67$, holding out BGS while conditioning on DMz+ELG gives $\Delta\mathrm{ELPD}_\mathrm{BGS}=+0.30\pm3.08$, and holding out ELG while conditioning on DMz+BGS gives $\Delta\mathrm{ELPD}_\mathrm{ELG}=+0.75\pm0.60$ (filled markers in Figure~\ref{fig:ELPD_S19_vs_S25}). Therefore, at the current level of statistical precision, the S25 model's additional complexity provides no significant improvement in predictive performance over the simpler S19 model for DMz, BGS, and ELG data. The LRG-inclusive points are also consistent with zero, so including LRG does not change this conclusion, and allowing the feedback parameters to evolve with redshift does not improve the predictive performance either (Appendix~\ref{app:redshift_evolution_model_variants}).

\subsection{Inferred Constraints on Physical Quantities}\label{subsec:constraints_from_DMz_BGS_ELG}

As a precaution, we exclude LRG from the fiducial analysis and combine the remaining three datasets. Figure~\ref{fig:SPk_fgas_S19_S25} shows the resulting constraints on the matter power spectrum suppression and the halo gas mass fractions. At $k \sim 1~h$\,Mpc$^{-1}$, we infer $S(k=1~h\,\mathrm{Mpc}^{-1}) = 0.92^{+0.04}_{-0.04}$ and $0.94_{-0.03}^{+0.03}$ from S19 and S25 models, which are statistically consistent. Compared to the hydrodynamical simulations shown in the same panel, our measurement is consistent with BAHAMAS, FLAMINGO variant, and SIMBA, and rules out scenarios like IllustrisTNG with weak Mpc-scale feedback, and Illustris with strong Mpc-scale feedback, at more than 90\% confidence. The inferred gas mass fractions in $M_\mathrm{500c} = 10^{13.5}M_\odot h^{-1}$ halos, which are probed by DMz, BGS and ELG (Figure~\ref{fig:SPk_fgas_S19_S25} bottom-right panel), are $f_\mathrm{gas, 500c} = 0.037_{-0.014}^{+0.015}$ and $0.034_{-0.012}^{+0.015}$, from S19 and S25 models, respectively. These measurements are consistent at $<1\sigma$-level. For comparison, adding LRG to the joint fit gives $S(k=1~h\,\mathrm{Mpc}^{-1}) = 0.87^{+0.04}_{-0.03}$ and $0.87^{+0.02}_{-0.02}$, and $f_\mathrm{gas,500c} = 0.033^{+0.009}_{-0.007}$ and $0.023^{+0.005}_{-0.004}$, from S19 and S25, respectively. The suppression is therefore stronger than in the LRG-free fits by $0.05$ (S19) and $0.07$ (S25), which corresponds to the shift-test $p$-values of $0.042$ and $0.013$ (Section~\ref{subsec:Sshift}, Table~\ref{table:consistency}), i.e.\ a mild shift of at most $\approx2.5\sigma$. We contextualize our measurement within existing literature in Section~\ref{subsec:lit_comparison}.

\subsection{Robustness of the Joint Constraints}\label{subsec:robustness_of_constraints}

As noted in Appendix~\ref{app:HOD}, unlike the BGS and LRG analyses, the ELG analysis does not propagate covariance in the HOD's mean halo mass or satellite fraction. We therefore test the robustness of our constraints to uncertainties in the small-scale kSZ profile, such as the one-halo profile shape, by excluding the smallest angular scales. Figure~\ref{fig:SPk_S19_S25_DMz+BGS+ELG_scalecut} (Appendix~\ref{app:scale_cut}) shows that our results remain stable under this scale cut. However, this test does not address uncertainty in the ELG HOD's mean halo mass or satellite fraction, which affects the overall kSZ amplitude across all apertures. Propagating an approximate ELG HOD covariance, estimated from the alternative HOD fits of \citet{2025JCAP...01..132G}, would address this limitation and is left to future work.

A separate limitation concerns theoretical uncertainty in the baryonification framework. Neither model's posterior accounts for theoretical uncertainty in the baryonification framework itself. We discuss this limitation further in Section~\ref{subsec:limitations}.

\section{Discussion}\label{sec:discussion}

The consistency tests reveal a mild tension between the LRG kSZ measurement and the other probes, with implications for how multi-probe feedback constraints should be interpreted. We examine possible origins of this tension (Section~\ref{subsec:lrg_tension}), place our results in the context of independent constraints on feedback (Section~\ref{subsec:lit_comparison}), and discuss the limitations of the parametric inference (Section~\ref{subsec:limitations}). This distinction between the statistical consistency of the measurements and the physical interpretation of their inferred gas properties is central to assessing the reliability of joint constraints.

\subsection{Possible origins of the LRG tension} \label{subsec:lrg_tension}

LRG shows mild tension with the other probes, although it is adequately fit on its own (Section~\ref{subsec:single_sample_gof}): its kSZ amplitude is $\sim2.3\sigma$ lower than the prediction from the other probes, and it has the lowest held-out $\tilde{p}$ and the only common shift-test flag in S19 and S25 (Section~\ref{subsec:cross_sample_consistency}). There are several potential, non-mutually-exclusive explanations for this tension:

\begin{enumerate}[label=(\arabic*), leftmargin=*, itemsep=0pt, parsep=0pt, topsep=0pt]

\item \textit{Unexplained measurement systematics.} Some of the differences may originate from the measurements or their covariances, either for LRG, or the datasets against which it is compared. \citet{2026arXiv260922466L} and \citet{2026arXiv260419744Q} identified an internal inconsistency in the second LRG redshift bin: the NGC subsample agrees with the other three bins, while the SGC subsample shows a discrepant signal amplitude. Since the public LRG HOD constraints used here combine all four redshift bins, we cannot test whether excluding the second bin removes the tension. As a related check, Appendix~\ref{app:NGC_SGC} (Figure~\ref{fig:NGC_SGC}) splits the LRG kSZ measurement by the same NGC/SGC footprint and qualitatively compares them with the held-out prediction. Neither half accounts for the amplitude deficit, suggesting a footprint-dependent systematic is, qualitatively, an unlikely explanation.

The whitened residuals of the single-sample fits of all three kSZ samples are consistent with zero, although the LRG residuals alternate in sign from bin to bin at $\theta_\mathrm{d}\gtrsim3^\prime$ (Appendix~\ref{app:whitened_residuals}, Figure~\ref{fig:held_out_prediction_whitened_residuals}). No smooth variation of the feedback parameters, nor a miscalibration of the fixed HOD parameters, can produce such a pattern, which we therefore interpret as a feature of the measurement (or covariance). It does not, however, drive the tension. 

A further possibility is a sample-specific systematic in the optical-depth $r$-normalization, which could bias the LRG kSZ amplitude in either direction and potentially explain its lower amplitude compared to prediction from other probes. In future, joint analyses of FRB DMs and kSZ signals measured from the same galaxies could help determine whether miscalibration of $r$ contributes to the observed tension.

\item \textit{Inaccurate halo-mass calibration.} We fixed the LRG HOD using an external prior from DESI One-Percent Survey clustering measurements, rather than jointly inferring the galaxy–halo connection and gas distribution, and any halo-mass miscalibration would directly bias the expected kSZ amplitude. However, the HOD shifts required to remove the amplitude deficit would under-predict the CMB lensing profile of the photometric DR9 Main-LRG sample by about $30\%$ and would not reproduce the amplitude of the kSZ profile (Appendix~\ref{app:mass_calibration}, Figure~\ref{fig:kappa_CMB_mass_calibration}), so halo-mass miscalibration is unlikely to be the dominant driver of the tension. Nevertheless, fiber collisions may cause the DR2 sample to undersample overdense regions relative to the One-Percent Survey, potentially biasing both the satellite fraction and mean halo mass.

\begin{figure*}[ht!]
\centering
\includegraphics[width=\textwidth]{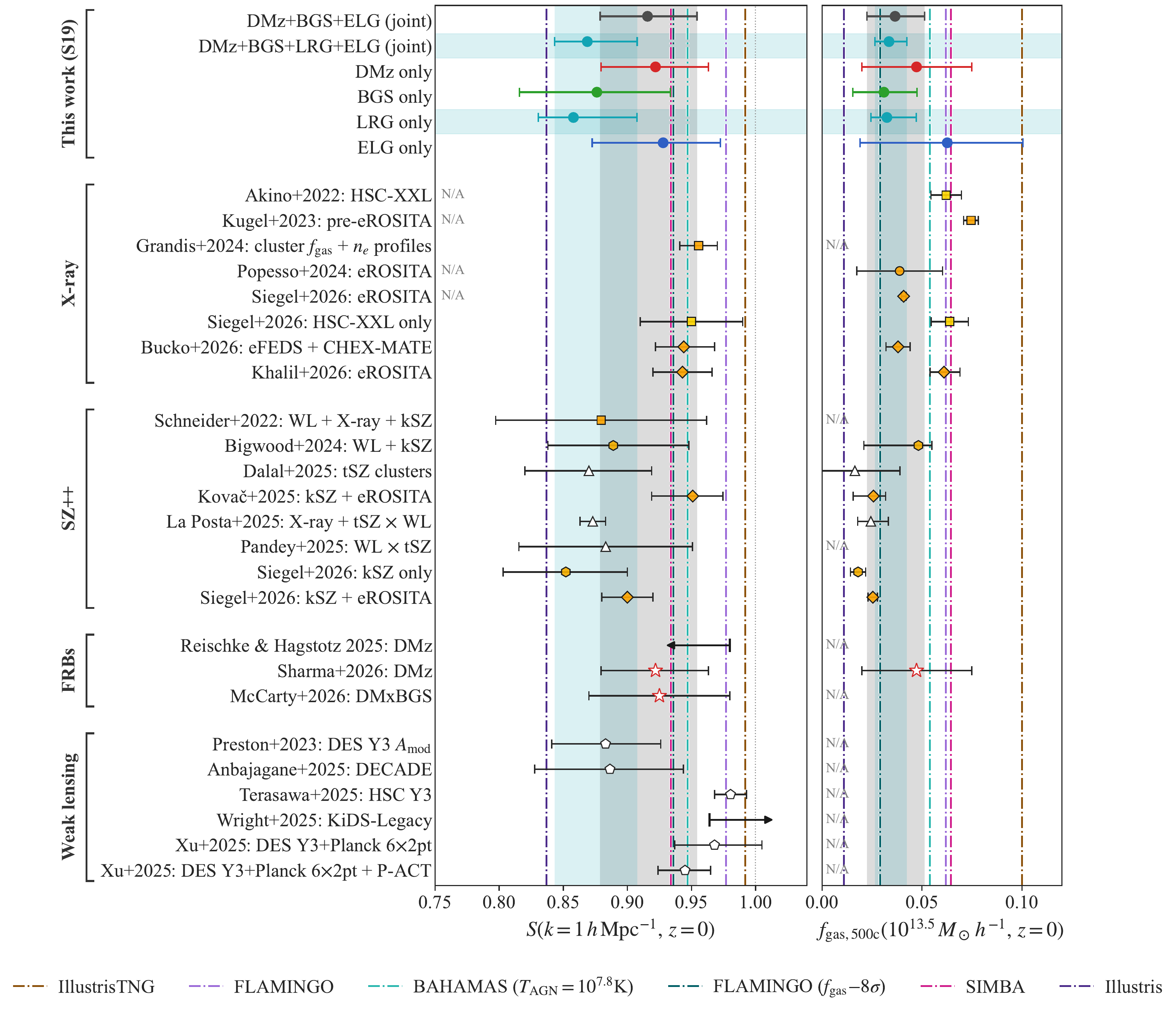}
\caption{Constraints from our work compared with the literature and hydrodynamical simulations. \textit{Left}: Matter power spectrum suppression at $k=1\,h\,\mathrm{Mpc}^{-1}$ and $z=0$. \textit{Right}: Gas mass fraction in $M_\mathrm{500c}=10^{13.5}\,M_\odot\,h^{-1}$ halos at $z=0$. The X-ray rows show constraints on the gas mass fraction and $S(k)$ from HSC-XXL~\citep{2022PASJ...74..175A}, pre-eROSITA~\citep{2023MNRAS.526.6103K}, eROSITA~\citep{2024arXiv241116555P, 2026A&A...714A.194K, 2026MNRAS.549ag993S, 2026ApJ..1003..151S}, and eFEDS+CHEX-MATE~\citep{2026arXiv260909144B}, alongside the constraints from \citet{2024MNRAS.528.4379G}, derived from weak-lensing-calibrated cluster gas mass fractions and X-ray gas density profiles. Other measurements from the literature are shown as 68\% intervals, from SZ and joint gas probes~\citep{2022MNRAS.514.3802S, 2024MNRAS.534..655B, 2025arXiv250704476D, 2025JCAP...11..046K, 2024arXiv241212081L, 2025arXiv250607432P, 2026MNRAS.549ag993S}, FRBs~\citep{2026NatAs.tmp..196S, 2026arXiv260811296M}, and weak lensing~\citep{2023MNRAS.525.5554P, 2025arXiv250903582A, 2025PhRvD.111f3509T, 2025arXiv251025596X}. KiDS-Legacy~\citep{2025A&A...703A.158W} and \citet{2025arXiv250717742R} only provide 68\% lower and 95\% upper limit, respectively. The analyses differ in their gas profile models, priors, and halo-mass calibration, so this comparison is indicative only. The source of each value and the conversions applied are listed in Appendix~\ref{app:literature_values}.}
\label{fig:Sk1_whisker}
\end{figure*}

\item \textit{LRG sample selection.} LRGs are red, potentially feedback-quenched systems that may not be representative of the broader population of galaxy groups at the same halo mass. In that case, a single feedback model calibrated with LRG measurements to resemble the overall population could potentially bias feedback inference. More generally, the gas fraction of LRG hosts may follow a different dependence on halo mass than the shared $f_\mathrm{gas}(M)$ relation assumed here. As the highest-S/N sample, LRG is the most sensitive to such modeling inadequacy.

\end{enumerate}

Distinguishing between these explanations is beyond the scope of this work, but each has distinct implications for how future multi-probe analyses should handle red-sequence-selected samples.

\subsection{Comparison with the literature} \label{subsec:lit_comparison}

We compare our results with recent constraints on feedback-induced matter power spectrum suppression at $k=1\,h\,\mathrm{Mpc}^{-1}$ and halo gas mass fractions in $M_\mathrm{500c}=10^{13.5}\,M_\odot\,h^{-1}$ halos at $z=0$ in Figure~\ref{fig:Sk1_whisker}. The complete provenance and conversion procedure for every point in Figure~\ref{fig:Sk1_whisker}, including the cosmology and pivot-mass rescalings, is documented in Appendix~\ref{app:literature_values}.

\textit{kSZ and X-ray gas probes.} Our LRG-free constraints, $S=0.92^{+0.04}_{-0.04}$ (S19) and $0.94^{+0.03}_{-0.03}$ (S25), are consistent with the $10\pm2\%$ suppression inferred by \citet{2026MNRAS.549ag993S} using the combination of kSZ profiles (restricted to $\theta_\mathrm{d}<3^\prime$) and eROSITA gas mass fractions, as well as their weaker $5\pm4\%$ suppression inferred from the HSC-XXL gas mass fractions. 

\textit{FRB DMs.} Our DMz-only constraint uses the same FRB sample as \citet{2026NatAs.tmp..196S} and is consistent with their result (Figure~\ref{fig:Sk1_whisker}). They found their FRB constraint to be consistent with cosmic-shear and X-ray constraints and more moderate than tSZ- and kSZ-based constraints, as we find here. The independent measurements of \citet{2026arXiv260811296M} and \citet{2025arXiv250717742R} likewise agree with our LRG-free constraint.

\textit{Weak lensing.} The DES~Y3 and \textit{Planck} PR4 6$\times$2pt analysis of \citet{2025arXiv251025596X} found weak feedback: combined with P-ACT (Planck PR3+ACT DR6 TTTEEE power spectra) primary CMB data, the authors found $S=0.94\pm0.02$, i.e., $\approx5.5\%$ suppression. Small-scale HSC~Y3 cosmic shear allows at most $3\%$ ($10\%$) suppression at $k=1\,h\,\mathrm{Mpc}^{-1}$ at 68\% (95\%) confidence~\citep{2025PhRvD.111f3509T}. KiDS-Legacy cosmic shear~\citep{2025A&A...703A.158W} places only a lower limit, $S\geq0.96$ at 68\% confidence, as its feedback posterior peaks at the lower prior bound. All these results favor more moderate feedback than our LRG-free constraint (Figure~\ref{fig:Sk1_whisker}). Other cosmic-shear analyses report a preference for strong suppression, in particular when the cosmology is fixed to the Planck $\Lambda$CDM model~\citep{2022MNRAS.516.5355A, 2023MNRAS.525.5554P} or when the measurement is reported at smaller scales ($k\gtrsim 3\,h\,\mathrm{Mpc}^{-1}$), where KiDS-Legacy finds $30\pm10\%$ suppression while remaining consistent with little suppression at $k\approx 1\,h\,\mathrm{Mpc}^{-1}$~\citep{2025arXiv250908365B}. 
The DES~Y3 value of \citet{2023MNRAS.525.5554P}, converted to $S$ (Appendix~\ref{app:literature_values}), lies relatively below our LRG-free constraint.

\subsection{Limitations of parametric inference} \label{subsec:limitations}

Our work illustrates challenges in translating any single-probe (Figure~\ref{fig:single_sample_fits}) or multi-probe (Figure~\ref{fig:SPk_fgas_S19_S25}) measurement into inferred physical quantities. Model mis-specification is a central concern: both S19 and S25 are physically-motivated, but ultimately phenomenological parameterizations of a gas density profile, and neither carries a budget for the theoretical uncertainty inherent in that choice of functional form. Parameter degeneracies compound this, as both $S(k)$ and $f_\mathrm{gas,500c}$ are derived from the same posterior on $\boldsymbol{\Gamma}$, but probe different combinations of the underlying parameters, so apparent agreement in one derived quantity does not guarantee agreement in the other~\citep{2025arXiv250713317P}.

A particularly consequential difference between the models is how they prescribe the mass dependence of the gas extent. S19 allows a single, mass-independent truncation parameter, $\theta_\mathrm{ej}$, whereas S25 ties the truncation radius to halo peak height through $\epsilon(\nu)r_{200}$, without an independent amplitude. The X-ray predictions show that this choice matters: the two prescriptions respond differently when group-scale kSZ constraints are combined with the cluster-scale information from FRB DMs. A possible path forward is therefore to develop gas-profile models with flexible mass dependence in the gas extent, constrained at both the group and cluster ends. Such models could incorporate X-ray gas fractions directly in the joint inference, alongside FRB DM and kSZ measurements, so that X-rays help constrain the profile rather than serving only as a held-out check.

\section{Conclusion}\label{sec:conclusion}

In this work, we developed a statistical framework to test whether FRB DM--$z$ measurements and kSZ stacks on three DESI galaxy samples can be jointly described by a unified model of gas distribution. The central question is not simply whether a joint fit to all available data succeeds, but which dataset drives any tension and whether the remaining measurements can still be combined reliably. To answer this, we assembled a hierarchy of complementary diagnostics. Single-sample goodness-of-fit tests ($\chi^2_{\min}$ or $T_{\mathrm{PIT},{\min}}$; Section~\ref{subsec:single_sample_stat} and \ref{subsec:single_sample_gof}) assess whether each dataset is adequately described in isolation. Held-out and joint posterior predictive $p$-values ($\tilde{p}$ and $p_{\rm PPD}$; Section~\ref{subsec:PPD} and \ref{subsec:cross_sample_consistency}) test whether a dataset is plausible under a model conditioned on the others, and whether the combined fit remains self-consistent as datasets are added. A shift test of the matter power spectrum suppression (Section~\ref{subsec:Sshift} and \ref{subsec:cross_sample_consistency}) asks whether adding a dataset moves the inferred $S(k=1\,h\,\mathrm{Mpc}^{-1})$ by more than expected, and X-ray gas mass fractions provide independent held-out checks (Section~\ref{subsec:xray_ppd} and \ref{subsec:cross_sample_consistency}). Finally, ELPD under leave-one-sample-out cross-validation (Section~\ref{subsec:ELPD} and \ref{subsec:model_comparison}) compares model predictive performance using consistent data combinations.

Applied together, these diagnostics identify the LRG kSZ measurements as the dataset that sits closest to tension with the shared model and the other probes, but the tension is mild. LRG is adequately described by both S19 and S25 on its own ($p=0.36$ and $0.24$, Figure~\ref{fig:single_sample_fits}), yet its kSZ amplitude is $A_\mathrm{LRG}=0.66_{-0.08}^{+0.14}$ times the prediction from the other probes, a $2.3\sigma$ deficit (Figure~\ref{fig:held_out_prediction}). Its held-out posterior predictive $p$-value is the lowest of the four samples ($\tilde{p}=0.13$ and $0.10$ for S19 and S25), it is the only sample flagged by the shift test in both models, and adding it lowers the joint $p_\mathrm{PPD}$ modestly. These discrepancies are at the $\lesssim2.5\sigma$ level. Importantly, the shift-test flags do not all indicate disagreement: DMz and ELG are also flagged in S19, while DMz passes its held-out prediction test and its inclusion improves the predictions of independent X-ray gas mass fractions. The S25 X-ray predictions are restored by removing either LRG or ELG. These tests therefore indicate mild tension, not incompatibility.

We considered several possible, non-exclusive physical origins for this tension in Section~\ref{subsec:lrg_tension}. An independent test using CMB lensing convergence profiles of the photometric DR9 Main-LRG sample (Appendix~\ref{app:mass_calibration}, Figure~\ref{fig:kappa_CMB_mass_calibration}) does not indicate an inaccurate halo-mass calibration as its dominant cause. The origin of the tension therefore remains unresolved and motivates further investigation of the measurement pipelines, halo-occupation modeling, and the flexibility of the gas-profile prescriptions. More broadly, this result motivates testing the key assumption underlying joint analyses that all probes can be consistently described by a shared set of gas-profile parameters. Combining datasets that are in tension under this assumption could bias inferred feedback constraints.

As a precaution, we adopt as our baseline the FRB DM--$z$, BGS, and ELG datasets, which show no tension, and report the LRG-inclusive results alongside. The baseline measurements jointly constrain the feedback-induced suppression of the matter power spectrum, $S(k=1\,h\,\mathrm{Mpc}^{-1})=0.92^{+0.04}_{-0.04}$ ($0.94^{+0.03}_{-0.03}$), and the gas mass fraction within halos, $f_\mathrm{gas,500c}=0.037^{+0.015}_{-0.014}$ ($0.034^{+0.015}_{-0.012}$) at $M_\mathrm{500c}=10^{13.5}\,M_\odot h^{-1}$, for S19 (S25). Including LRG gives $S=0.87^{+0.04}_{-0.03}$ ($0.87^{+0.02}_{-0.02}$). As discussed in Section~\ref{subsec:lit_comparison}, our inferred constraints fall within the range of results reported by independent FRB, weak-lensing, and other baryon-probe analyses. Notably, differences in inferred feedback strength across the literature often follow the same red-sequence-selected versus broader galaxy-population divide highlighted by our analysis, with stronger feedback often, though not exclusively, inferred from kSZ stacks on red or massive galaxies. This connection suggests that sample selection may contribute to the differences between measurements, while cautioning against a simple dichotomy between red-sequence systems and the broader population.

Within the data combinations that pass our consistency tests, we find no significant preference between the two baryonification models considered. In the ELPD comparison, holding out DMz, BGS and ELG yields $\Delta\mathrm{ELPD}=-0.06\pm1.67$, $\Delta\mathrm{ELPD}=+0.30\pm3.08$ and $+0.75\pm0.60$, respectively, all consistent with zero. We likewise find no consistent improvement in predictive performance from any of the redshift-evolution variants considered for either model (Appendix~\ref{app:redshift_evolution_model_variants}). Nor can redshift evolution of the feedback parameters account for the LRG amplitude offset. In the LRG-inclusive fits, the evolution exponents of both models are consistent with zero, and the implied change in $S(k=1\,h\,\mathrm{Mpc}^{-1})$ across the sample redshifts is smaller than its 68\% uncertainty (Table~\ref{table:z_evolution_constraints}; Appendix~\ref{app:redshift_evolution_model_variants}). These null results do not imply that gas physics is invariant with redshift. Rather, the current combination of FRB DM--$z$ and kSZ measurements, while sufficient to detect feedback and to identify the mild LRG tension, does not yet have the statistical power to distinguish between the alternative parameterizations considered, either in their functional form or in their redshift dependence. Both S19 and S25 remain phenomenological descriptions of gas profiles, without an explicit budget for the theoretical uncertainty associated with their functional forms.

The consistency-testing framework built here provides a principled path forward as multi-probe analyses expand to incorporate X-ray and thermal SZ measurements alongside FRB DM and kSZ measurements. Rather than assuming that all available probes can be combined under a single model, our approach identifies which datasets are mutually consistent, which drive the joint constraints, and which require further systematic investigation before they can be combined reliably. Figure~\ref{fig:sensitivity_analysis} illustrates why this matters in practice: the probes considered here, and those soon to come from X-ray, FRB and SZ surveys, cover only partially overlapping regions of the halo mass\rule[0.5ex]{0.6em}{0.7pt}redshift\rule[0.5ex]{0.6em}{0.7pt}scale phase space relevant to cosmic shear, so a credible joint feedback-cosmology constraint requires not just more probes, but probes whose combined coverage spans that phase space, each cross-validated against the others as new data arrive, rather than assembled and combined by default. As increasingly constraining measurements become available from the Rubin Observatory, Simons Observatory~\citep{2024ApJS..274...33G}, eROSITA, and the Deep Synoptic Array~\citep{2019BAAS...51g.255H}, such statistically grounded consistency tests will be essential for robustly constraining baryonic feedback and the cosmological parameters with which it is degenerate, while guarding against biases driven by individual discrepant datasets.

\appendix
\renewcommand{\theHsection}{A\arabic{section}}
\renewcommand{\theHequation}{A\arabic{equation}}
\renewcommand{\theHfigure}{A\arabic{figure}}
\renewcommand{\theHtable}{A\arabic{table}}

\section{Theoretical Modeling}
\label{app:theoretical_modeling}

This appendix describes the forward model connecting baryonic feedback to the FRB DMz and kSZ observables. We first formulate the DMz (Appendix~\ref{app:FRB_observable}) and the kSZ (Appendix~\ref{app:kSZ_observable}) observables, then specify the halo-occupation (Appendix~\ref{app:HOD}) and baryonification (Appendix~\ref{app:analytical_gas_density_profile_models}) models used to predict these measurements. We also define the goodness-of-fit statistics used to assess individual datasets, and describe the X-ray gas-mass-fraction observables (Appendix~\ref{app:xray_observable}).

\subsection{The FRB DM\rule[0.5ex]{0.6em}{0.7pt}$z$ Observable}
\label{app:FRB_observable}

The extragalactic dispersion measure, DM$_\mathrm{exgal}$, of an FRB source at redshift $z_\mathrm{s}$, obtained by removing the Milky Way galaxy's halo contribution, DM$_\mathrm{halo} = 50$~pc\,cm$^{-3}$~\citep{2019MNRAS.485..648P, 2023arXiv230101000R}, and the interstellar medium contribution along the specific sightline~\citep{2002astro.ph..7156C, 2003astro.ph..1598C} from the observed DM, decomposes as
\begin{equation}
    \mathrm{DM}_\mathrm{exgal}(z_\mathrm{s}) = \mathrm{DM}_\mathrm{cosmic}(z_\mathrm{s}) + \frac{\mathrm{DM}_\mathrm{host}}{1+z_\mathrm{s}},
    \label{eqn:DM_exgal}
\end{equation}
where the $\mathrm{DM}_\mathrm{cosmic}$ is sourced by free electrons in the intergalactic medium and circumgalactic medium of intervening halos along the line of sight, $\mathrm{DM}_\mathrm{host}$ is the rest-frame contribution from circumburst medium, interstellar medium, and halo of the FRB source's host galaxy, and the $(1+z_\mathrm{s})^{-1}$ factor converts the host contribution from host rest frame to the observer frame. The mean $\mathrm{DM}_\mathrm{cosmic}$ of an FRB source population at redshift $z_\mathrm{s}$ (accrued by an average FRB sightline) follows the Macquart relation~\citep{2020Natur.581..391M},
\begin{equation}
    \langle \mathrm{DM}_\mathrm{cosmic} (z_\mathrm{s}, \boldsymbol{\Gamma}) \rangle = \int\limits_0^{z_\mathrm{s}} \frac{3c \chi_\mathrm{e} \Omega_\mathrm{b} H_0}{8 \pi G m_\mathrm{p}} \frac{f_\mathrm{d}(z|\boldsymbol{\Gamma}) (1+z)~\mathrm{d}z}{\sqrt{\Omega_\mathrm{m}(1+z)^3 + \Omega_{\Lambda}}},
\label{eqn:DM_mean}
\end{equation}
where $\chi_\mathrm{e}=1-Y_\mathrm{p}/2=0.877$ is the free-electron fraction per proton mass for fully ionized hydrogen and helium~\citep[helium mass fraction $Y_\mathrm{p}=0.2453$,][]{2020A&A...641A...6P}, and $f_\mathrm{d}(z,\boldsymbol{\Gamma})$ is the fraction of cosmic baryons not locked in stars, molecular, or atomic hydrogen~\citep{2025A&A...695A.163B, 2020ARA&A..58..363P}. We compute it as $f_\mathrm{d}=1-[\bar\rho_\star(z|\boldsymbol{\Gamma})+\bar\rho_{\mathrm{H}_2}(z)+\bar\rho_{\mathrm{HI}}(z)]/\bar\rho_\mathrm{b}(z)$, where $\bar\rho_\mathrm{b}$ is the comoving mean baryon density, $\bar\rho_\star$ is the cosmic stellar mass density obtained by integrating the model central-galaxy plus satellite stellar profiles over the \citet{2008ApJ...688..709T} halo mass function, $\bar\rho_{\mathrm{H}_2}(z)$ follows an analytic fit to the evolution of the molecular gas density~\citep{2025A&A...695A.163B}, and $\bar\rho_{\mathrm{HI}}$ is obtained from $\bar\rho_{\mathrm{H}_2}$ using the \citet{2025A&A...695A.163B} molecular-to-atomic ratio. The sightline-to-sightline variance in $\mathrm{DM}_\mathrm{cosmic}$ (scatter about the mean in Equation~\ref{eqn:DM_mean}) is sourced by electron density fluctuations due to intervening halos along the line of sight, whose distribution is characterized by the electron power spectrum $P_\mathrm{ee}(k,z)$. Mathematically, this variance can be written under flat-sky and Limber approximation as 
\begin{equation}
    \sigma^2 [\mathrm{DM}_\mathrm{cosmic}(z_\mathrm{s}, \boldsymbol{\Gamma})] = \int\limits_0^{\chi_\mathrm{s}} \mathrm{d}\chi W_\mathrm{DM}^2(\chi) \int\limits_0^\infty \frac{k \mathrm{d}k}{2\pi} P_\mathrm{ee} (k, z|\boldsymbol{\Gamma}),
\label{eqn:DM_variance}
\end{equation}
where $W_\mathrm{DM}(\chi)$ is the integrand of an equivalent integral of Equation~\ref{eqn:DM_mean} using comoving distance $\chi$. Since baryonic feedback governs how much gas is retained within versus ejected from collapsed halos, both $f_\mathrm{d}(z|\boldsymbol{\Gamma})$ and $P_\mathrm{ee} (k, z|\boldsymbol{\Gamma})$ in Equations~\ref{eqn:DM_mean} and \ref{eqn:DM_variance}, and hence the mean and the scatter in FRB DM$_\mathrm{exgal}$\rule[0.5ex]{0.6em}{0.7pt}$z_\mathrm{s}$ relation depend on feedback parameters $\boldsymbol{\Gamma}$ described in Appendix~\ref{app:analytical_gas_density_profile_models}. 

We model $p\left(\mathrm{DM}_\mathrm{cosmic} | z_\mathrm{s}, \boldsymbol{\Gamma}\right)$ as log-normal, with its two shape parameters computed using the first two moments defined in Equations~\ref{eqn:DM_mean} and \ref{eqn:DM_variance} above,
\begin{equation}
\label{eqn:FRB_mu_l}
\begin{aligned}
&\mu_l(z_\mathrm{s},\boldsymbol{\Gamma}) \\
&= \log\left(\frac{\langle \mathrm{DM}_\mathrm{cosmic}(z_\mathrm{s},\boldsymbol{\Gamma})\rangle^2}{\sqrt{\langle \mathrm{DM}_\mathrm{cosmic}(z_\mathrm{s},\boldsymbol{\Gamma})\rangle^2+\sigma^2[\mathrm{DM}_\mathrm{cosmic}(z_\mathrm{s},\boldsymbol{\Gamma})]}}\right),
\end{aligned}
\end{equation}
\begin{equation}
\label{eqn:FRB_sigma_l}
    \sigma_l^2(z_\mathrm{s},\boldsymbol{\Gamma}) =\log\left(1+\frac{\sigma^2[\mathrm{DM}_\mathrm{cosmic}(z_\mathrm{s},\boldsymbol{\Gamma})]}{\langle \mathrm{DM}_\mathrm{cosmic}(z_\mathrm{s},\boldsymbol{\Gamma})\rangle^2}\right),
\end{equation}
so that $p\left(\mathrm{DM}_\mathrm{cosmic}|z_\mathrm{s}, \boldsymbol{\Gamma}\right) = \mathrm{Lognormal}\left[\mu_l(z_\mathrm{s}), \sigma_l(z_\mathrm{s})\right]$. Likewise, the rest-frame host contribution is modeled as log-normal, $p\left(\mathrm{DM}_\mathrm{host}|\mu_\mathrm{host}, \sigma_\mathrm{host}\right) = \mathrm{Lognormal}[\mu_\mathrm{host}, \sigma_\mathrm{host}]$, with population-level parameters $\boldsymbol{\theta}_\mathrm{host} = \{\mu_\mathrm{host}, \sigma_\mathrm{host}\}$ varied jointly with $\boldsymbol{\Gamma}$. The full likelihood for FRB$_i$ marginalizes over the unknown host contribution,
\begin{equation}
\label{eqn:single_FRB_likelihood}
\begin{aligned}
    p(& \mathrm{DM}_{\mathrm{exgal},i}  | z_{\mathrm{s},i}, \boldsymbol{\Gamma}, \boldsymbol{\theta}_\mathrm{host}) = \int\limits_0^{\mathrm{DM}_{\mathrm{exgal},i}} p(\mathrm{DM}_\mathrm{cosmic}|z_{\mathrm{s},i},\boldsymbol{\Gamma}) \\
    & \times (1+z_{\mathrm{s},i}) \times p\left( \mathrm{DM}_\mathrm{host} | z_{\mathrm{s},i}, \boldsymbol{\theta}_\mathrm{host}\right) \mathrm{d} \mathrm{DM}_\mathrm{cosmic}.
\end{aligned}
\end{equation}
where  $\mathrm{DM}_\mathrm{host} = (1+z_{\mathrm{s},i}) \times (\mathrm{DM}_{\mathrm{exgal},i} - \mathrm{DM}_\mathrm{cosmic})$. The total log-likelihood of a sample of size $n_\mathrm{FRB}$ is then calculated as,
\begin{equation}
\label{eqn:FRB_likelihood}
    \ln \mathcal{L}_\mathrm{FRB} (\boldsymbol{\Gamma}, \boldsymbol{\theta}_\mathrm{host}) = \sum_{i=1}^{n_\mathrm{FRB}} \ln p(\mathrm{DM}_{\mathrm{exgal},i} | z_{\mathrm{s},i}, \boldsymbol{\Gamma}, \boldsymbol{\theta}_\mathrm{host}).
\end{equation}
Equivalently, the deviance extremized by the sampler for the FRB data can be written as 
\begin{equation}
\label{eqn:D_FRB}
D_\mathrm{FRB}(\boldsymbol{\Gamma}, \boldsymbol{\theta}_\mathrm{host}) = -2 \ln \mathcal{L}_\mathrm{FRB} (\boldsymbol{\Gamma}, \boldsymbol{\theta}_\mathrm{host}).
\end{equation}

\subsection{The kSZ Observable}
\label{app:kSZ_observable}

The kSZ effect arises from the Doppler shift of CMB photons scattered by free electrons with a bulk line-of-sight velocity, producing a temperature anisotropy proportional to the electron optical depth $\tau$ and the line-of-sight peculiar velocity, 
\begin{equation}
\label{eqn:kSZ_deltaT}
    \frac{\delta T_\mathrm{kSZ}}{T_\mathrm{CMB}} = -\frac{\tau\, v^\mathrm{LOS}_\mathrm{e}}{c}.
\end{equation}
Stacking the CMB temperature field on galaxy positions, weighted by their reconstructed line-of-sight velocities, produces a momentum-weighted template whose cross-correlation with the CMB isolates the feedback-dependent galaxy\rule[0.5ex]{0.6em}{0.7pt}electron cross-power spectrum, $C^{\tau g}(\ell, \boldsymbol{\Gamma})$. The measured signal is proportional to this cross-power spectrum, with a normalization set by the correlation coefficient $r$ between the reconstructed and true halo velocities and the characteristic velocity dispersion $v_\mathrm{rms}=300$~km\,s$^{-1}$. We adopt this value from the linear-theory 1D velocity dispersion of the matter field~\citep{2024PhRvD.109j3533R}; it reproduces the true halo velocity dispersion in $N$-body simulations to $3.5\%$ at $z=0.5$, corresponding to a sub-percent effect on the inferred matter distribution. Here, $\ell$ denotes the multipole, and the measured optical-depth profile is obtained from the kSZ temperature profile as
\begin{equation}
    \tau^{\mathrm{CAP}}
    =
    \frac{T_{\mathrm{kSZ}}^{\mathrm{CAP}}}{T_{\mathrm{CMB}}}
    \frac{c}{v_{\mathrm{rms}}},
\end{equation}
where we adopt $T_{\mathrm{CMB}}=2.73~\mathrm{K}$. In the Limber approximation, 
\begin{equation}
\label{eqn:C_ell_taug}
    C^{\tau g}(\ell, \boldsymbol{\Gamma}) = \int \mathrm{d}\chi\, \frac{W_\tau(\chi)\, W_g(\chi)}{\chi^2}\, P_{\mathrm{e}g}\!\left(k_\ell(\chi), z(\chi)|\boldsymbol{\Gamma}\right) ,
\end{equation}
with $k_\ell(\chi) = (\ell+1/2)/\chi$, optical-depth kernel $W_\tau(\chi) = \sigma_\mathrm{T} (1+z(\chi))^{2}\, \bar{n}_\mathrm{e}(\chi)$, galaxy distribution function $W_g(\chi) = \mathrm{d}n/\mathrm{d}\chi$, normalized to unit integral, and the feedback-dependent electron-galaxy cross-power spectrum $P_{\mathrm{e}g}\!\left(k_\ell(\chi), z(\chi)|\boldsymbol{\Gamma}\right)$. Here $\bar n_\mathrm{e}(\chi)$ is the physical mean electron density $\chi_\mathrm{e}\bar\rho_\mathrm{b}/m_\mathrm{p}$, $W_g$ is built from the redshift distribution of each galaxy sample provided by \citet{2026arXiv260419745H}, and we integrate upto $\ell_\mathrm{max} = 2\times10^{4}$. $P_{\mathrm{e}g}$ is evaluated with the halo model of Appendix~\ref{app:halo_model}, using halo masses between $10^{11.47}$ and $10^{14.67}\,M_\odot$ (the halo-mass window for galaxies in the HOD). Since the ACT temperature map is smoothed by an effectively Gaussian instrument beam with full width at half maximum $\theta_\mathrm{FWHM}=1.6'$, we multiply each multipole by the beam window,
\begin{equation}
\label{eqn:gaussian_beam_window}
    B(\ell) = \exp\left[-\dfrac{1}{2}\ell(\ell+1)\sigma_\mathrm{beam}^2\right] ,
\end{equation}
with $\sigma_\mathrm{beam} = \theta_\mathrm{FWHM}/\sqrt{8\ln 2}$. Since the measurements were conducted by stacking on a pixelized CMB map with pixel scale $0.25^\prime/$pixel (pixel area $A_\mathrm{pix}$), we apply the CAP filter exactly as stacking on a common stamp geometry: the disk of aperture radius $\theta_\mathrm{d}$ ($r_i < \theta_\mathrm{d}$) contains $N_\mathrm{disk}$ pixels and the concentric annular ring of equal area ($\theta_\mathrm{d} \leq r_i < \sqrt{2}\,\theta_\mathrm{d}$) contains $N_\mathrm{ring}$ pixels, with pixel weights $w_i(\theta_\mathrm{d})=\mathbf{1}_\mathrm{disk}-\mathbf{1}_\mathrm{ring}\,N_\mathrm{disk}/N_\mathrm{ring}$. The corresponding harmonic-space window is
\begin{equation}
\label{eqn:CAP_window}
W^\mathrm{disc}(\theta_\mathrm{d}, \ell)=A_\mathrm{pix}\sum_i w_i(\theta_\mathrm{d})\,J_0(\ell\, r_i),
\end{equation}
where $J_0$ is the $0$th-order Bessel function of the first kind. Thus, the observed beam-convolved CAP-filtered statistic is
\begin{equation}
\label{eqn:tau_CAP}
\tau^\mathrm{CAP}(\theta_\mathrm{d},\boldsymbol{\Gamma})= \sum_{\ell=1}^{\ell_\mathrm{max}} W^\mathrm{disc}(\theta_\mathrm{d}, \ell)\,\frac{2\ell+1}{4\pi}\,B(\ell)\,C^{\tau g}(\ell,\boldsymbol{\Gamma}).
\end{equation}
This filter isolates the small-scale power while suppressing the large-scale primary CMB signal.

To conduct Bayesian inference of feedback using beam-smoothed, CAP-filtered, kSZ optical depth profiles of each galaxy sample $s$, we assume a Gaussian likelihood for the measured profile, $\hat{\tau}^\mathrm{CAP}_s(\theta_\mathrm{d})$, given the model prediction $\tau^\mathrm{CAP}_s(\theta_\mathrm{d},\boldsymbol{\Gamma})$ from Equation~\ref{eqn:tau_CAP},
\begin{equation}
\label{eqn:kSZ_likelihood}
\ln\,\mathcal{L}_s(\boldsymbol{\Gamma}) = -\frac{1}{2} \chi^2_{\mathrm{kSZ},s}(\boldsymbol{\Gamma}),
\end{equation}
\begin{equation}
\label{eqn:kSZ_chisq}
\chi^2_{\mathrm{kSZ},s}(\boldsymbol{\Gamma}) = \left[\tau^\mathrm{CAP}_s(\boldsymbol{\Gamma}) - \hat{\tau}^\mathrm{CAP}_s\right]^{T} \mathbf{C}_s^{-1} \left[\tau^\mathrm{CAP}_s(\boldsymbol{\Gamma}) - \hat{\tau}^\mathrm{CAP}_s\right],
\end{equation}
where $\mathbf{C}_s$ is that sample's total covariance, given by
\begin{equation}
\label{eqn:total_covariance}
\mathbf{C}_s = \mathbf{C}_s^\mathrm{obs} + \mathbf{C}_s^{r} + \mathbf{C}_s^\mathrm{HOD},
\end{equation}
the sum of the measurement covariance $\mathbf{C}_s^\mathrm{obs}$ and two additional contributions sourced by the uncertainty in the velocity-reconstruction $r$-correlation coefficient ($\mathbf{C}_s^{r}$), and, when available, the halo occupation distribution (HOD) parameters of each galaxy sample ($\mathbf{C}_s^\mathrm{HOD}$, Equation~\ref{eqn:HOD_covariance}). The correlation coefficient $r$ is calibrated externally for each galaxy sample from mock light-cone simulations, by comparing reconstructed to true halo line-of-sight velocities, yielding $r_\mathrm{BGS} = 0.64$, $r_\mathrm{LRG} = 0.65$, and $r_\mathrm{ELG} = 0.55$~\citep{2024PhRvD.109j3534H}. Since the measured $\tau^\mathrm{CAP}_s$ profile scales linearly with $r_s$, a fractional uncertainty of 10\% on $r_s$ propagates as an additional contribution to the data covariance~\citep{2002MNRAS.335.1193B},
\begin{equation}
\label{eqn:r_covariance}
\mathbf{C}_s^{r} = (0.1)^2\, \tau^\mathrm{CAP}_s \otimes \tau^\mathrm{CAP}_s ,
\end{equation}
where $\tau^\mathrm{CAP}_s$ is the model-predicted profile at fixed fiducial feedback parameters and $\otimes$ denotes the outer product.  The $r$-parameter is likely not constant across the broad redshift range spanned by the samples considered here. However, propagating its evolution is beyond the scope of this work and is left to future investigation (Kuchmina et al., in prep). The HOD covariance, $\mathbf{C}_s^\mathrm{HOD}$, available for BGS and LRG, is described in Appendix~\ref{app:HOD}. The total kSZ log-likelihood is the sum of Equation~\ref{eqn:kSZ_likelihood} over galaxy samples included in a given conditioning set.

\subsection{The Halo Model Approach}
\label{app:halo_model}

\setlength{\tabcolsep}{9pt}
\begin{deluxetable*}{llcccccccc}
\label{table:HOD_parameters}
\tabletypesize{\footnotesize}
\tablewidth{0pt}
\tablecaption{HOD parameters of the LRG and BGS samples (Equations~\ref{eqn:HOD_cen_LRGBGS} and~\ref{eqn:HOD_sat_LRGBGS}) taken from the different references; the ELG HOD is given in the table notes. The HOD parameters were converted from $M_\mathrm{vir}$ and $M_\odot\,h^{-1}$ units in the respective papers to $M_\mathrm{200c}$ and $M_\odot$ units. $f_\mathrm{cen}$ is the central occupation fraction, $M_\mathrm{cut}$ and $M_1$ are in units of $M_\odot$, $\sigma$ is the transition width, $\alpha$ the satellite power-law slope, and $\kappa$ the satellite mass threshold. The last two columns give the mean halo mass and mean satellite fraction implied by each HOD.}
\tablehead{
\colhead{Sample} & \colhead{Reference} & \colhead{$f_\mathrm{cen}$} & \colhead{$\log M_\mathrm{cut}$} & \colhead{$\log M_1$} & \colhead{$\sigma$} & \colhead{$\alpha$} & \colhead{$\kappa$} & \colhead{$\langle\log M_\mathrm{200c}\rangle$} & \colhead{$\langle f_\mathrm{sat} \rangle$}
}
\startdata
LRG & \citet{2024MNRAS.530..947Y} & 0.89 & 12.909 & 14.065 & 0.229 & 1.07 & 0.552 & 13.38 & 0.10 \\
LRG & \citet{2026arXiv260419744Q} & 0.22 & 12.812 & 13.964 & 0.0035 & 0.917 & 1.095 & 13.39 & 0.13 \\
LRG & \citet{2025PhRvD.112l3507H} & 1.00 & 12.813 & 14.187 & 0.132 & 0.848 & 1.244 & 13.33 & 0.08 \\
BGS & \citet{2026arXiv260419745H} & 1.00 & 12.007 & 13.308 & 0.541 & 1.379 & 1.185 & 13.29 & 0.16 \\
\enddata
\tablecomments{The ELG sample uses the HMQ HOD of Equation~\ref{eqn:HOD_cen_ELG}, with the best-fit parameters of \citet{2025JCAP...01..132G} at $z=1.17$, as quoted in \citet{2026arXiv260419745H}: $\log M_\mathrm{cut}=11.412$, $\sigma_M=0.219$, $\gamma=6.81$, $p_\mathrm{max}=0.02$, $Q=100$, $\log(\kappa M_\mathrm{cut})=11.943$, $\log M_1=15.645$, $A_\mathrm{s} = 4.08$, and $\alpha=0.42$ (so $A=p_\mathrm{max}-1/Q=0.01$ and $\kappa\approx3.4$), with resulting mean halo mass $\langle\log M_\mathrm{200c}\rangle = 12.46$ and mean satellite fraction $\langle f_\mathrm{sat} \rangle = 0.26$.}
\vspace{-0.8cm}
\end{deluxetable*}

\vspace{-1cm}

We compute the cross-power spectrum of fields $A$ and $B$ under a halo model framework as the sum of one-halo (1h, clustering within the same halo) and two-halo (2h, large-scale clustering of distinct halos) terms,
\begin{equation}
P_{AB}(k,z) = P_{AB}^\mathrm{1h}(k,z) + P_{AB}^\mathrm{2h}(k,z),
\label{eqn:halo_model_power_spectrum}
\end{equation}
\begin{equation}
P_{AB}^\mathrm{1h}(k,z) = \int_0^\infty \tilde{u}_A(M,k)\, \tilde{u}_B(M,k)\, n(M,z)\, \mathrm{d}M,
\label{eqn:1halo_term}
\end{equation}
\begin{equation}
\begin{aligned}
P&_{AB}^\mathrm{2h}(k,z) = \left[\int_0^\infty b(M,z)\, \tilde{u}_A(M,k)\, n(M,z)\, \mathrm{d}M\right] \\
& \left[\int_0^\infty b(M,z)\, \tilde{u}_B(M,k)\, n(M,z)\, \mathrm{d}M\right] P_{AB}^\mathrm{lin}(k,z),
\end{aligned}
\label{eqn:2halo_term}
\end{equation}
where $n(M,z)$ is the halo mass function~\citep{2008ApJ...688..709T}, $b(M,z)$ is the linear halo bias~\citep{2010ApJ...724..878T}, $P_\mathrm{L}(k,z)$ is the linear matter power spectrum, $\tilde{u}_{A/B}(M, k)$ is the Fourier-transformed density profile of field $A$/$B$. We use the \citet{2015ApJ...799..108D} concentration--mass relation and analytical prescriptions described below to calculate the Fourier-transformed galaxy density profile $\tilde{u}_g(M, k)$ and electron density profile $\tilde{u}_e(M, k)$. The power spectra are then computed using \textsc{pyccl}\footnote{https://github.com/LSSTDESC/CCL}~\citep{2019ApJS..242....2C}.

\subsubsection{Halo Occupation Distribution Model}
\label{app:HOD}

The HOD of a galaxy population specifies the mean number of central and satellite galaxies as a function of halo mass. The BGS and LRG galaxy samples (denoted as $s$ below) share a common functional form, with a standard smooth-step central occupation with a power-law satellite term~\citep{2024MNRAS.530..947Y}:
\begin{align}
    \langle N_\mathrm{cen}(M_\mathrm{200c})\rangle^{s} &= \frac{f_\mathrm{cen}}{2}\mathrm{erfc}\left[\frac{\log (M_\mathrm{cut}/M_\mathrm{200c})}{\sqrt{2}\sigma}\right] , \label{eqn:HOD_cen_LRGBGS}\\
    \langle N_\mathrm{sat} (M_\mathrm{200c})\rangle^{s} &= \left(\frac{M_\mathrm{200c} - \kappa M_\mathrm{cut}}{M_1}\right)^{\alpha} \langle N_\mathrm{cen}(M_\mathrm{200c})\rangle^{s}, \label{eqn:HOD_sat_LRGBGS}
\end{align}
where $M_\mathrm{cut}$ is the characteristic minimum halo mass for hosting a central galaxy, $\sigma$ sets the transition width, $f_\mathrm{cen}$ allows for incomplete central occupation (fixed to unity for BGS), $M_1$ is the satellite mass scale, $\alpha$ the power-law slope, and $\kappa$ the mass threshold below which halos host no satellites. ELGs, by contrast, are predominantly young, star-forming galaxies whose central occupation is non-monotonic in halo mass: efficient star formation (and hence strong emission-line selection) is quenched in the most massive, gas-poor halos, so a monotonic step function cannot describe their HOD. We instead adopt the HMQ model~\citep{2025JCAP...01..132G},
\begin{equation}
\label{eqn:HOD_cen_ELG}
\begin{aligned}
\langle N_\mathrm{cen}\rangle & = 2A\, \phi(x)\, \Phi\!\left[\frac{\gamma\,(x-\log M_\mathrm{cut})}{\sigma_M}\right] , \quad x\equiv\log M_\mathrm{200c}, \\
\phi(x) &= \mathcal{N}(x;\,\log M_\mathrm{cut}, \sigma_M) , \\
\Phi(y) &= \frac{1}{2}\left[1+\mathrm{erf}\left(\frac{y}{\sqrt{2}}\right)\right] , \\
A &= p_\mathrm{max} - 1/Q ,
\end{aligned}
\end{equation}
where $M_\mathrm{cut}$ and $\sigma_M$ set the location and width of the Gaussian in central occupation, $\gamma$ controls its asymmetry, $Q$ is the high-mass quenching efficiency, and $p_\mathrm{max}$ sets the peak central occupation fraction. ELG satellites follow the same power-law form as Equation~\ref{eqn:HOD_sat_LRGBGS} with no dependence on the central occupation and a constant pre-factor $A_\mathrm{s}$. The satellites in halos of all galaxy samples are distributed following the Navarro-Frenk-White (NFW) profile truncated at the virial radius.

In our feedback inference, we fix the HOD of each sample as follows. For LRGs, we adopt the median posterior HOD from the DESI One-Percent Survey spectroscopic clustering fits of \citet{2024MNRAS.530..947Y}, consistent with the more recent DESI DR2 clustering-based HOD constraints~\citep{2026arXiv260419744Q}. For BGS, we adopt the HOD posterior obtained by fitting the ACT DR6 CMB lensing convergence profile around the same galaxies~\citep{2026arXiv260419745H}. For ELG, whose one-halo term lies at angular scales beyond what the ACT DR6 lensing maps can presently constrain, we instead fix the HMQ parameters to the best-fit values of \citet{2025JCAP...01..132G}. The HOD parameters adopted from the different references, and their respective mean halo masses and satellite fractions, are listed in Table~\ref{table:HOD_parameters}. The uncertainty in HOD parameters of galaxy sample $s$ is propagated into the kSZ model by drawing HOD parameters from the posterior of CMB lensing-based fits of \citet{2026arXiv260419745H} and \citet{2025PhRvD.112l3507H} for BGS and LRG samples, respectively, computing the $\tau_s^\mathrm{CAP}(\theta_\mathrm{d})$ at each draw, and recording the resulting scatter as an HOD covariance,
\begin{equation}
\label{eqn:HOD_covariance}
\begin{aligned}
\mathbf{C}_s^\mathrm{HOD} = \frac{1}{N-1}\sum_{n=1}^{N} & \left[\tau^\mathrm{CAP}_s(\mathbf{\theta}_\mathrm{HOD}^{(n)}) - \bar{\tau}^\mathrm{CAP}_s\right] \otimes \\
& \left[\tau^\mathrm{CAP}_s(\mathbf{\theta}_\mathrm{HOD}^{(n)}) - \bar{\tau}^\mathrm{CAP}_s\right],
\end{aligned}
\end{equation}
where $\mathbf{\theta}_\mathrm{HOD}^{(n)}$ are HOD parameter draws from the posterior and $\bar{\tau}^\mathrm{CAP}_s$ is their mean profile. These posteriors are available for BGS and LRG, and therefore, their resulting HOD covariances are folded into our analysis.

\setlength{\tabcolsep}{2.5pt}
\begin{deluxetable*}{lcllc}
\label{table:baryonification_parameters}
\tabletypesize{\footnotesize}
\tablewidth{0pt}
\tablecaption{Parameters describing the analytical gas density profiles in \citet[][S19]{2019JCAP...03..020S} and \citet[][S25]{2025JCAP...12..043S} models.}
\tablehead{
\colhead{Parameter} &
\colhead{Equation} &
\colhead{Description} &
\colhead{Prior range} &
\colhead{Posterior}
}
\startdata
\multicolumn{5}{c}{S19 (7 parameters)} \\
\tableline
$\log M_\mathrm{c}$ & \ref{eqn:S19_gas_profile_slope} & Characteristic halo mass setting the gas profile's inner-slope transition & $(11, 15)$ & $13.23^{+1.07}_{-1.13}$ \\
$\theta_\mathrm{ej}$ & \ref{eqn:S19_gas_profile} & Gas ejection radius, in units of $R_\mathrm{200c}$ & $(2, 8)$ & $4.38^{+1.96}_{-1.49}$ \\
$\mu_\beta$ & \ref{eqn:S19_gas_profile_slope} & Mass-scaling of the inner-slope transition & $(0, 2)$ & $0.42^{+0.78}_{-0.28}$ \\
$\delta$ & \ref{eqn:S19_gas_profile} & Outer slope of the gas density profile & $(3, 11)$ & $7.81^{+2.11}_{-2.14}$ \\
$\gamma$ & \ref{eqn:S19_gas_profile} & Transition sharpness beyond the ejection radius & $(1, 4)$ & $2.42^{+1.04}_{-0.97}$ \\
$\eta$ & \ref{eqn:S19_f_star} & High-mass slope of the stellar mass fraction & $(0.05, 0.4)$ & $0.25^{+0.06}_{-0.05}$ \\
$\eta_\delta$ & \ref{eqn:S19_f_cga} & Offset of the central-galaxy high-mass slope from $\eta$ & $(0.05, 0.4)$ & $0.19^{+0.13}_{-0.10}$ \\
$\nu_{M_\mathrm{c}}$ &  & Redshift-evolution exponent of $\log M_\mathrm{c}(z)$ & $(-5, 5)$ & \nodata \\
$\nu_{\theta_\mathrm{ej}}$ &  & Redshift-evolution exponent of $\theta_\mathrm{ej}(z)$ & $(-2, 2)$ & \nodata \\
$\mu_\mathrm{host}$ & & Mean of $\ln\mathrm{DM}_\mathrm{host}$ (rest frame, $\mathrm{DM}_\mathrm{host}$ in pc\,cm$^{-3}$) & (2, 6) & $4.45^{+0.15}_{-0.17}$ \\
$\sigma_\mathrm{host}$ &  & Standard deviation of $\ln\mathrm{DM}_\mathrm{host}$ & (0.2, 3) & $1.17^{+0.14}_{-0.12}$ \\
\tableline
\multicolumn{5}{c}{S25 (9 parameters)} \\
\tableline
$\log M_\mathrm{c}$ & \ref{eqn:S19_gas_profile_slope} & Characteristic halo mass setting the hot-gas profile's inner-slope transition & $(11, 15)$ & $13.42^{+1.22}_{-1.58}$ \\
$\theta_\mathrm{c}$ & \ref{eqn:S19_gas_profile} & Hot-gas core radius, in units of $R_\mathrm{200c}$ & $(0.01, 1)$ & $0.64^{+0.25}_{-0.36}$ \\
$\mu_\beta$ & \ref{eqn:S19_gas_profile_slope} & Mass-scaling of the inner-slope transition & $(0, 2)$ & $0.61^{+0.90}_{-0.48}$ \\
$\delta$ & \ref{eqn:S19_gas_profile} & Outer slope of the hot-gas density profile & $(3, 11)$ & $5.64^{+2.61}_{-1.79}$ \\
$c_\mathrm{iga}$ & \ref{eqn:S25_f_iga} & Cold (inner) gas normalization relative to the central galaxy & $(0.0, 1.0)$ & $0.48^{+0.29}_{-0.28}$ \\
$\eta$ & \ref{eqn:S19_f_star} & High-mass slope of the stellar mass fraction & $(0.1, 0.4)$ & $0.20^{+0.09}_{-0.07}$ \\
$\eta_\delta$ & \ref{eqn:S19_f_cga} & Offset of the central-galaxy high-mass slope from $\eta$ & $(0.1, 0.4)$ & $0.24^{+0.11}_{-0.10}$ \\
$A$ & \ref{eqn:S19_f_star} & Stellar mass fraction normalization & $(0.005, 0.1)$ & $0.04^{+0.02}_{-0.01}$ \\
$Q_2$ & \ref{eqn:S25_backreaction} & Dark-matter back-reaction amplitude from ejected hot gas & $(0.1, 1.0)$ & $0.52^{+0.33}_{-0.29}$ \\
$\nu_{M_\mathrm{c}}$ &  & Exponential redshift-evolution rate of $M_\mathrm{c}(z)$ & $(-4, 4)$ & \nodata \\
$\nu_{\theta_\mathrm{c}}$ &  & Redshift-evolution exponent of $\theta_\mathrm{c}(z)$ & $(-2, 2)$ & \nodata \\
$\nu_{c_\mathrm{iga}}$ &  & Redshift-evolution exponent of $c_\mathrm{iga}(z)$ & $(-4, 4)$ & \nodata \\
$\mu_\mathrm{host}$ & & Mean of $\ln\mathrm{DM}_\mathrm{host}$ (rest frame, $\mathrm{DM}_\mathrm{host}$ in pc\,cm$^{-3}$) & (2, 6) & $4.43^{+0.16}_{-0.18}$ \\
$\sigma_\mathrm{host}$ &  & Standard deviation of $\ln\mathrm{DM}_\mathrm{host}$ & (0.2, 3) & $1.15^{+0.14}_{-0.12}$ \\
\enddata
\tablecomments{Priors are uniform over the listed range; S19 additionally fixes $\tau=-1.5$, $\theta_c=0.1$, and $A=0.055/2$, and S25 additionally fixes $\gamma=3/2$, $Q_0=0.075$, $Q_1=0.18$, and $\tau=-1.376$. Posteriors are from each model's baseline (no $z$-evolution) fit to DMz+BGS+ELG; the $z$-evolution exponents, $\nu_X$, are only varied in the variants of Appendix~\ref{app:redshift_evolution_model_variants} and have no posterior in this baseline fit. $\mu_\mathrm{host}$ and $\sigma_\mathrm{host}$ are host-DM parameters, not baryonification feedback parameters.}
\vspace{-0.8cm}
\end{deluxetable*}

\vspace{-0.8cm}
\subsubsection{Analytical Gas Density Profile Models}
\label{app:analytical_gas_density_profile_models}

We adopt the analytical gas density profiles extensively developed in the baryonification literature~\citep{2019JCAP...03..020S, 2025JCAP...12..043S}, and implemented in \textsc{BaryonForge}\footnote{https://github.com/DhayaaAnbajagane/BaryonForge}~\citep{2024OJAp....7E.108A}.

\paragraph{\citet[][S19]{2019JCAP...03..020S} Model} The gas density profile of a halo of mass $M_\mathrm{200c}$ is modeled as
\begin{equation}
\begin{aligned}
\rho_\mathrm{gas} & (r|M_\mathrm{200c}) = \\
& \dfrac{\rho_\mathrm{gas, 0}}{\left[ 1+\left( \dfrac{r}{\theta_\mathrm{c} R_\mathrm{200c}} \right)^\beta \right] \left[ 1+\left( \dfrac{r}{\theta_\mathrm{ej} R_\mathrm{200c}} \right)^\gamma \right]^{\frac{\delta-\beta}{\gamma}}},
\end{aligned}
\label{eqn:S19_gas_profile}
\end{equation}
a cored profile (core radius fixed to $\theta_\mathrm{c}=0.1$) truncated at the ejection radius $\theta_\mathrm{ej}\, R_\mathrm{200c}$, with mass-dependent inner slope
\begin{equation}
    \beta = \dfrac{3(M_\mathrm{200c}/M_c)^{\mu_\beta}}{1+(M_\mathrm{200c}/M_c)^{\mu_\beta}},
    \label{eqn:S19_gas_profile_slope}
\end{equation}
where $M_\mathrm{c}$ is the characteristic halo mass below which the profile becomes shallower than NFW, and $\mu_\beta$ sets the mass-scaling of this transition; $\delta$ and $\gamma$ set the outer slope and transition sharpness beyond the ejection radius. The total gas fraction follows from the total stellar fraction,
\begin{equation}
    f_\mathrm{gas}(M_\mathrm{200c}) = \frac{\Omega_\mathrm{b}}{\Omega_\mathrm{m}} - f_\star(M_\mathrm{200c}),
    \label{eqn:S19_f_gas}
\end{equation}
a double power law with low- and high-mass slopes $\tau$ and $\eta$, normalization $A$, and pivot mass $M_1$: 
\begin{equation}
    f_\star(M_\mathrm{200c}) = \dfrac{2A}{\left(\dfrac{M_\mathrm{200c}}{M_1}\right)^\tau + \left(\dfrac{M_\mathrm{200c}}{M_1}\right)^\eta}.
    \label{eqn:S19_f_star}
\end{equation}
We fix $\tau=-1.5$~\citep{2018AstL...44....8K}, $A=0.055/2$ (for a Chabrier Initial Mass Function), and $M_1=2.5\times10^{11}\,M_\odot\,h^{-1}$~\citep{2013MNRAS.428.3121M}. The stellar mass locked in the central galaxy is
\begin{equation}
    f_\mathrm{cga}(M_\mathrm{200c}) = \dfrac{2A}{\left(\dfrac{M_\mathrm{200c}}{M_1}\right)^{\tau+\tau_\delta} + \left(\dfrac{M_\mathrm{200c}}{M_1}\right)^{\eta+\eta_\delta}},
    \label{eqn:S19_f_cga}
\end{equation} 
with $\tau_\delta$ fixed to zero. We note that the validity of this model for gas mass fraction has been tested down to $10^{12}~M_\odot$, which is marginally beyond the halo masses probed by the ELG sample. Our baseline S19 configuration has 7 free parameters, $\boldsymbol{\Gamma}_\mathrm{S19} = \{\log M_\mathrm{c}, \theta_\mathrm{ej}, \mu_\beta, \delta, \gamma, \eta, \eta_\delta\}$. The S19 variant including redshift-evolution that additionally frees the power-law exponents $\nu_{M_\mathrm{c}}$ and $\nu_{\theta_\mathrm{ej}}$ (fixed to zero in the baseline):
\begin{equation}
\label{eqn:S19_z_evolution}
    \begin{aligned}
        M_\mathrm{c}(z) & = M_\mathrm{c}(1+z)^{\nu_{M_\mathrm{c}}},~\mathrm{and} \\
        \theta_\mathrm{ej}(z) & = \theta_\mathrm{ej}(1+z)^{\nu_{\theta_\mathrm{ej}}},
    \end{aligned}
\end{equation}
is considered separately in Appendix~\ref{app:redshift_evolution_model_variants}.

\paragraph{\citet[][S25]{2025JCAP...12..043S} Model} The recent baryonification model decomposes the gas profile into hot and cold gas components. The hot gas profile, $\rho_\mathrm{hga}(r|M_\mathrm{200c})$, which carries the free electrons, is analogous to Equation~\ref{eqn:S19_gas_profile}, with free core radius $\theta_c$ and fixed power-law exponent $\gamma=3/2$. In place of S19's constant $\theta_\mathrm{ej}$, the truncation radius is $\epsilon(\nu)\,r_\mathrm{200}$, with $\epsilon(\nu) = 4+0.5\nu$ set by the halo peak height, $\nu(M,z)=\delta_\mathrm{c}(z)/\sigma(M,z)$. Because $\nu$ grows with $z$ at fixed halo mass, this truncation radius, and hence the hot gas profile shape itself, is not static at fixed mass even in the S25 baseline configuration, unlike S19's $\theta_\mathrm{ej}$; see Appendix~\ref{app:redshift_evolution_model_variants} for the implications of this distinction for redshift-evolution comparisons between the two models. An additional inner cold gas component, describing the gas involved in star-formation, 
\begin{equation}
\label{eqn:S25_iga}
\rho_\mathrm{iga}(r) = \rho_\mathrm{iga,0} r^{-3} \exp(-r/R_\mathrm{200c}),
\end{equation}
is normalized relative to the central galaxy,
\begin{equation}
\label{eqn:S25_f_iga}
f_\mathrm{iga}(M_\mathrm{200c}) = c_\mathrm{iga}\, f_\mathrm{cga}(M_\mathrm{200c}).
\end{equation}
The stellar and central-galaxy fractions follow the same double-power-law form as Equations~\ref{eqn:S19_f_star} and \ref{eqn:S19_f_cga}, with free normalization $A$. The hot gas fraction is fixed by
\begin{equation}
\label{eqn:S25_f_gas}
f_\mathrm{hga}(M_\mathrm{200c}) = \dfrac{\Omega_\mathrm{b}}{\Omega_\mathrm{m}} - f_\star(M_\mathrm{200c}) - f_\mathrm{iga}(M_\mathrm{200c}).
\end{equation}

Unlike S19, the S25 profiles explicitly model the dark-matter back-reaction caused by the gravitational influence of the displaced gas and stars, which contracts the inner dark-matter profile and expands it beyond the virial radius. This is parameterized empirically as
\begin{equation}
\label{eqn:S25_backreaction}
\begin{aligned}
\xi - 1 & = \frac{Q_0}{1+(r_i/r_\mathrm{step})^{3/2}} + Q_1 f_\mathrm{cga} \left[\frac{M_\mathrm{cga}(r_i)}{M_\mathrm{nfw}(r_i)}-1\right] + \\
& Q_1 f_\mathrm{iga} \left[\frac{M_\mathrm{iga}(r_i)}{M_\mathrm{nfw}(r_i)}-1\right] + Q_2 f_\mathrm{hga} \left[\frac{M_\mathrm{hga}(r_i)}{M_\mathrm{nfw}(r_i)}-1\right] ,
\end{aligned}
\end{equation}
where $\xi= r_\mathrm{i}/r_\mathrm{f}$ relates the initial (gravity-only) and final (baryon-corrected) radii of a dark-matter mass shell. $Q_0$, $Q_1$, and $Q_2$ govern pre-feedback contraction due to gas inflow and cooling, the contraction caused by the stars and cold gas in central galaxy, and the expansion caused by ejected hot gas, respectively. We fix $Q_0=0.075$ and $Q_1=0.18$, following~\citet{2025JCAP...12..043S}, but free $Q_2$ as it varies with the resolution and feedback prescription of the hydrodynamical simulation used for calibration. Our baseline S25 configuration therefore has 9 free parameters, $\boldsymbol{\Gamma}_\mathrm{S25} = \{\log M_\mathrm{c}, \theta_\mathrm{c}, \mu_\beta, \delta, c_\mathrm{iga}, \eta, \eta_\delta, A, Q_2\}$. As in S19, we additionally consider redshift evolution in Appendix~\ref{app:redshift_evolution_model_variants} with power-law exponents $\nu_{\theta_\mathrm{c}}$ and $\nu_{c_\mathrm{iga}}$, and exponential decay at rate $-\nu_{M_\mathrm{c}}$ (fixed to zero in the baseline):
\begin{equation}
\label{eqn:S25_z_evolution}
    \begin{aligned}
        M_\mathrm{c}(z) & = M_\mathrm{c}~\mathrm{exp}({-\nu_{M_\mathrm{c}}z}), \\
        \theta_\mathrm{c}(z) & = \theta_\mathrm{c}(1+z)^{\nu_{\theta_\mathrm{c}}},~\mathrm{and} \\
        c_\mathrm{iga}(z) &= c_\mathrm{iga}(1+z)^{\nu_{c_\mathrm{iga}}}.
    \end{aligned}
\end{equation}

\vspace{-0.05cm}
In both models, the stellar-to-halo mass (SHM) relation enters through its effect on $f_\mathrm{d}(z)$ and the gas mass fraction, so we impose an informed prior on it, following the \citet{2026NatAs.tmp..196S} approach, where alongside our data, we jointly fit for the SHM measurements of galaxy clusters from SDSS optical and Chandra X-ray data~\citep{2018AstL...44....8K}. Concretely, we add a Gaussian likelihood on the model stellar mass fraction, $f_\star=(M_\mathrm{cga}+M_\mathrm{sat})(<R_\mathrm{500c})/M_\mathrm{500c}$ (central galaxy plus satellites), at two cluster masses: $f_\star=0.0255\pm0.0081$ at $M_\mathrm{500c}=7.3\times10^{13}\,M_\odot$ and $f_\star=0.0152\pm0.0071$ at $M_\mathrm{500c}=5.3\times10^{14}\,M_\odot$. This prior constrains $\eta$ in S19 and the combination of $\eta$ and $A$ in S25.

The free parameters in both the models and their respective priors are summarized in Table~\ref{table:baryonification_parameters}. Since evaluating the halo-model prediction for $\langle \mathrm{DM}_\mathrm{cosmic} (z_\mathrm{s}) \rangle$, $\sigma[\mathrm{DM}_\mathrm{cosmic}(z_\mathrm{s})]$, and $\tau^\mathrm{CAP}_s(\theta_\mathrm{d})$ (for each galaxy sample $s$) at a single point in feedback parameter space $\boldsymbol{\Gamma}$ is too slow to embed directly in a Markov chain Monte Carlo (MCMC) inference, we instead train a neural-network emulator for each of these target signals. Each emulator is trained on $10^{6}$ parameter draws sampled uniformly from the prior volume, with $1\%$ of the draws held out for validation. The targets are $\langle\mathrm{DM}_\mathrm{cosmic}\rangle(z)$ and $\sigma[\mathrm{DM}_\mathrm{cosmic}](z)$ on $10^2$ redshifts between $10^{-4}$ and $2.5$, $S(k)$ on $10^3$ wavenumbers between $10^{-4}$ and $10^{2}\,\mathrm{Mpc}^{-1}$, and $\tau^\mathrm{CAP}_s$ at each sample's measured apertures. The $S(k)$ emulator predicts a smoothed signal reduced to 8 principal components~\citep{2026ApJ...999..202S}. The kSZ emulators predict $\tau^\mathrm{CAP}$ whitened with the fractional measurement-only covariance, without dimensionality reduction. All emulators are fully connected networks with two hidden layers of 400 ReLU units, trained with the Adam optimizer (learning rate $10^{-3}$, mean-squared-error loss) and early stopping (patience of 100 epochs). The kSZ emulators are required to reproduce the held-out profiles with a measurement-covariance $\chi^2$ error below $0.3$ for 95\% of validation samples. The emulators deliver $< 5\%$ accuracy across all observables.

\subsection{The X-ray Gas Mass Fraction Observables}
\label{app:xray_observable}

In addition to the DMz and kSZ observables, both baryonification models predict the halo gas mass fraction, $f_\mathrm{gas,500c}(M_\mathrm{500c},z|\boldsymbol{\Gamma})=M_\mathrm{gas}(<R_\mathrm{500c})/M_\mathrm{500c}$, which we compare to X-ray measurements. Measurements are rescaled to our cosmology. We use five X-ray datasets, each with its own likelihood:
\begin{itemize}[leftmargin=*, itemsep=0pt, parsep=0pt, topsep=0pt]

\item \textit{eROSITA}: four $(z, M_\mathrm{500c}, f_\mathrm{gas})$ points at $z=0.075$ and $0.125$, with $\log_{10}(M_\mathrm{500c}/M_\odot)=13.7$--$14.2$, $f_\mathrm{gas}=0.040$--$0.066$, and $10\%$ uncertainties~\citep{2026ApJ..1003..151S}. The halo masses were galaxy-galaxy lensing calibrated. We do not include a separate mass-uncertainty in the Gaussian likelihood,  $-2\ln\mathcal{L}=\sum_i[(f^\mathrm{model}_i-f_i)/\sigma_i]^2$ over independent points.

\item \textit{eFEDS and CHEX-MATE}: the binned gas fractions of \citet{2026arXiv260909144B}, with 8 eFEDS bins ($z=0.14$--$0.70$, $\log_{10}M_\mathrm{500c}=13.5$--$14.5$) and 4 CHEX-MATE bins ($z=0.075$--$0.43$, $\log_{10}M_\mathrm{500c}=14.5$--$15.1$). The eFEDS masses are weak-lensing calibrated; the CHEX-MATE masses are Planck $Y_{\rm SZ}$-based masses and are not corrected for SZ mass bias. Published calibrations imply $1+b_{\rm SZ}=0.72$--$0.83$ from weak lensing (a $17$--$28\%$ underestimate) and $1+b_{\rm SZ}=0.62\pm0.04$ from dynamical masses (a $38\%$ underestimate). The likelihood is Gaussian, with the mass uncertainty propagated into the gas-fraction error as $\sigma_{\mathrm{eff},i}^2=\sigma_{f,i}^2+(\partial f^\mathrm{model}_i/\partial\ln M\,\sigma_{\ln M,i})^2$, where the slope is a central finite difference of the model with $\Delta\ln M=\pm0.05$.

\item \textit{HSC-XXL temperature-binned stacks}: six temperature bins of XXL clusters with HSC weak-lensing masses, measuring the mean $\ln M_\mathrm{gas}$ within a fixed 500~kpc physical aperture~\citep{2022PASJ...74..175A}. The likelihood marginalizes over a shared weak-lensing calibration offset ($5\%$) and a per-bin stacked-mass uncertainty with nested 9-point Gauss--Hermite quadrature, and accounts for the within-bin mass scatter and the member redshifts:
\begin{equation}
\begin{aligned}
\label{eqn:HSCXXL_likelihood}
\mathcal{L}_\mathrm{HSC}(\boldsymbol{\Gamma}) = \int & \mathrm{d}\delta\,\mathcal{N}(\delta;0,\sigma_\delta^2)\prod_{b=1}^{6}\int\mathrm{d}\epsilon_b\,\mathcal{N}(\epsilon_b;0,1)\\
& \mathcal{N}\!\left[\hat{y}_b;\,\mu_b\!\left(\ln\hat{M}_b+\delta+\sigma_{M,b}\,\epsilon_b\,\middle|\,\boldsymbol{\Gamma}\right),\,e_b^2\right],
\end{aligned}
\end{equation}
\begin{equation}
\begin{aligned}
\mu_b(m|\boldsymbol{\Gamma}) = \frac{1}{N_b}\sum_{i\in b}\int & \mathrm{d}m'\,\mathcal{N}(m';m,s_b^2)~~~~~~~~~~~~~~~~~~~~ \\ 
& \ln M_\mathrm{gas}\!\left(<R_\mathrm{ap}\,\middle|\,m',z_i,\boldsymbol{\Gamma}\right),
\end{aligned}
\end{equation}
where $b$ labels the temperature bin, $\hat{y}_b$ and $e_b$ are the measured mean $\ln(M_\mathrm{gas}/M_\odot)$ within the aperture and its bootstrap error, $\ln\hat{M}_b$ and $\sigma_{M,b}$ are the stacked weak-lensing $\ln M_\mathrm{500c}$ and its uncertainty, $s_b$ is the within-bin $\ln$-mass width, $N_b$ and $z_i$ are the number and redshifts of the member clusters, $\delta$ is the shared weak-lensing calibration offset in $\ln M$, and $\ln M_\mathrm{gas}(<R_\mathrm{ap}|m',z,\boldsymbol{\Gamma})$ is the model gas mass within the fixed $R_\mathrm{ap}=500$~kpc physical aperture for a halo of $\ln M_\mathrm{500c}=m'$. The $\delta$, $\epsilon_b$, and $m'$ integrals use 9-point Gauss--Hermite quadrature, and the model $\ln M_\mathrm{gas}$ is tabulated on a grid of 60 values of $\ln M_\mathrm{500c}$ between $3\times10^{12}$ and $3\times10^{15}\,M_\odot$ and 12 redshifts between 0.02 and 1.1, and bi-linearly interpolated. The fixed nuisance parameter values are $\sigma_\delta=0.05$, $N_b=(17,17,17,18,17,9)$, $\sigma_{M,b}=(0.267,0.229,0.214,0.266,0.207,0.205)$, and $s_b=(0.279,0.185,0.185,0.200,0.221,0.206)$.

\item \textit{2MRS+eROSITA groups}: 25 low-redshift ($z\approx0.01$--$0.025$) 2MRS+eRASS1 groups~\citet{2026A&A...714A.194K}, modeled with a population prior on the latent $\ln M_\mathrm{500c}$, a velocity-dispersion mass proxy with intrinsic and measurement scatter, a joint $(\ln M_\mathrm{gas},\ln L_\mathrm{X})$ likelihood with a shared gas-mass intrinsic scatter ($0.23$) and an $L_\mathrm{X}$--$M_\mathrm{gas}$ relation, and a correction for the selection window $3\times10^{42}<L_\mathrm{X}/(\mathrm{erg\,s^{-1}})<3\times10^{43}$. The likelihood for the $i$th group is
\begin{equation}
\label{eqn:Khalil_likelihood}
\mathcal{L}_i(\boldsymbol{\Gamma})=\frac{
\begin{aligned}
\int & \mathrm{d}m ~ \mathcal{N}\!\left[\left(\ln\hat{M}_{\mathrm{gas},i},\ln\hat{L}_{\mathrm{X},i}\right);\,\boldsymbol{\mu}_i(m|\boldsymbol{\Gamma}),\,\boldsymbol{\Sigma}_i\right] \\
& \mathcal{N}(m;\mu_M,s_M^2) ~ \mathcal{N}\!\left[\ln\sigma_{v,i};\,\mu_\sigma(m,z_i),\,s_\sigma^2\right] 
\end{aligned}
}
{\int\mathrm{d}m\;\mathcal{N}(m;\mu_M,s_M^2)\;p_\mathrm{sel}(m|\boldsymbol{\Gamma})},
\end{equation}
with $\ln\mathcal{L}_\mathrm{K}=\sum_{i=1}^{25}\ln\mathcal{L}_i$, where $m\equiv\ln M_\mathrm{500c}$ is the latent true mass, evaluated on a grid of 70 values between $3\times10^{12}$ and $3\times10^{14}\,M_\odot$, and $\mu_M$ and $s_M$ are the mean ($30.95$) and standard deviation ($0.568$) of the measured $\ln M_\mathrm{500c}$ of the sample. The velocity-dispersion mass proxy has
\begin{equation}
\mu_\sigma(m,z)=\ln A_\sigma+\alpha_\sigma\left[\ln h(z)+m-\ln\left(10^{15}\,M_\odot\right)\right],
\end{equation}
with $h(z)=H(z)/(100\,\mathrm{km\,s^{-1}\,Mpc^{-1}})$. The gas mass and X-ray luminosity are jointly Gaussian with mean $\boldsymbol{\mu}_i=\left(g_i,\;a_L+b_L\,g_i\right)$, where $g_i=\ln M_\mathrm{gas}(<R_{\mathrm{ap},i}|m,z_i,\boldsymbol{\Gamma})$ is the model gas mass within the group's aperture, and covariance
\begin{equation}
\boldsymbol{\Sigma}_i=\begin{pmatrix}\sigma_g^2+e_{g,i}^2 & b_L\sigma_g^2\\ b_L\sigma_g^2 & b_L^2\sigma_g^2+s_L^2+e_{L,i}^2\end{pmatrix},
\end{equation}
where $e_{g,i}$ and $e_{L,i}$ are the measurement errors on $\ln M_\mathrm{gas}$ and $\ln L_\mathrm{X}$. The selection probability for the luminosity window is
\begin{equation}
p_\mathrm{sel}(m|\boldsymbol{\Gamma})=\Phi\!\left(\frac{\ln L_\mathrm{hi}-\mu^\mathrm{sel}_L}{s_\mathrm{sel}}\right)-\Phi\!\left(\frac{\ln L_\mathrm{lo}-\mu^\mathrm{sel}_L}{s_\mathrm{sel}}\right),
\end{equation}
with $\mu^\mathrm{sel}_L=a_L+b_L\,\ln M_\mathrm{gas}(<R_\mathrm{500c}(m)|m,\boldsymbol{\Gamma})+\ln k_\mathrm{cat}$, $s_\mathrm{sel}^2=b_L^2\sigma_g^2+s_L^2+s_\mathrm{cat}^2$, and $\Phi$ the standard normal cumulative distribution. The fixed nuisance values are $A_\sigma=1290\,\mathrm{km\,s^{-1}}$, $\alpha_\sigma=0.341$, and $s_\sigma=\ln 10\sqrt{0.058^2+0.106^2}=0.278$ (intrinsic $0.058$ dex and measurement $0.106$ dex scatter in $\log_{10}\sigma_v$); $\sigma_g=0.23$; the $L_\mathrm{X}$--$M_\mathrm{gas}$ relation $a_L=\ln(1.32\times10^{42})+0.03-1.04\ln(8.96\times10^{11})=68.39$, $b_L=1.04$, $s_L=0.16$; and the selection parameters $L_\mathrm{lo}=3\times10^{42}$ and $L_\mathrm{hi}=3\times10^{43}\,\mathrm{erg\,s^{-1}}$, $k_\mathrm{cat}=2.21$, and $s_\mathrm{cat}=0.64$.
\end{itemize}
These datasets are not included in the fits in this work; we use them only as held-out tests of models conditioned on the DMz and kSZ samples.

\section{Sensitivity Calculation}
\label{app:sensitivity_calculation}

\begin{figure*}[ht!]
\centering
\includegraphics[width=\textwidth]{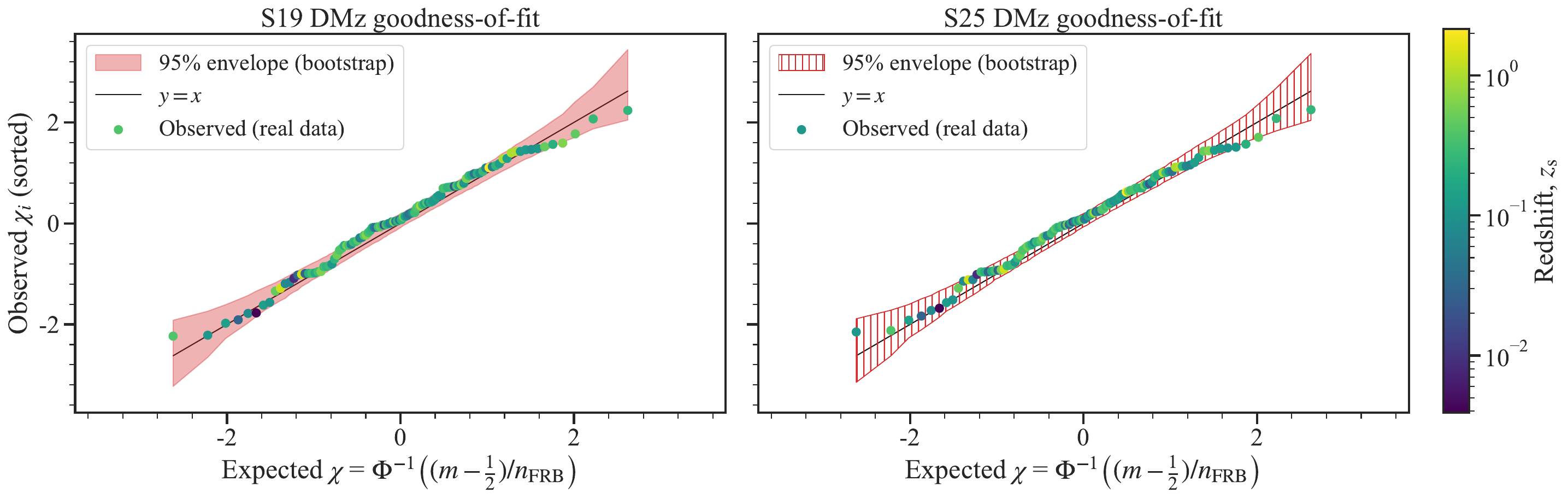}
\caption{Goodness of fit of the FRB DM\rule[0.5ex]{0.6em}{0.7pt}redshift sample, tested with quantile\rule[0.5ex]{0.6em}{0.7pt}quantile plots (see Appendix~\ref{app:dmz_gof}). We show the results for S19 (left) and S25 (right) models using our sample of size $n_\mathrm{FRB}=114$. The vertical axis shows the sorted observed normal scores $\chi_i = \Phi^{-1}(u_i)$ (Equation~\ref{eqn:T_PIT}), where $u_i$ is the probability integral transform (PIT) of the DM$_\mathrm{exgal}$ of FRB$_i$ under its predicted distribution, and $\Phi^{-1}$ is the inverse standard normal cumulative distribution. The horizontal axis shows the values expected for a perfectly calibrated model, $\chi_i = \Phi^{-1}\left((m-\frac{1}{2})/n_\mathrm{FRB}\right)$, where $m$ is the rank. The points are colored by the FRB source redshift. The band is the 95\% envelope from a parametric bootstrap of DMz-only analyses, using 1,000 mock realizations of DM$_{\mathrm{exgal},i}$ for each FRB$_i$, generated from the best-fit parameters of the DMz-only inference conducted using respective models. The calibrated two-sided $p$-values are $0.75$ (S19) and $0.93$ (S25), so the DM\rule[0.5ex]{0.6em}{0.7pt}redshift data are consistent with both models.}
\label{fig:S19_S25_goodness_of_fit}
\end{figure*}

We characterize the $\log M_\mathrm{200c}$, $z$, and $k$ sensitivity of each observable to baryonic feedback using a Fisher-like formalism~\citep{2026NatAs.tmp..196S}. For the kSZ samples,
\begin{equation}
\label{eqn:sensitivity_ksz}
\mathcal{S}_{XX'}^{\tau_s^\mathrm{CAP}} = \left[\frac{\partial \tau_s^\mathrm{CAP}}{\partial X}\right]^{T}\mathbf{C}^{-1}\left[\frac{\partial \tau_s^\mathrm{CAP}}{\partial X'}\right],
\end{equation}
where $X,X'\in\{\log M_\mathrm{200c},z,k\}$, $\tau^\mathrm{CAP}_s$ is the CAP-filtered optical depth profile (Equation~\ref{eqn:tau_CAP}), and $\mathbf{C}_s$ is the sample's total covariance (Equation~\ref{eqn:total_covariance}). We compute all derivatives entering Equation~\ref{eqn:sensitivity_ksz} using only the one-halo term, $P^\mathrm{1h}_{eg}$ (Equation~\ref{eqn:1halo_term}), which isolates the sensitivity to baryonic feedback. Each derivative vector $\mathbf{d}_X\equiv\partial\tau^\mathrm{CAP}_s/\partial X$ is computed directly in real space from the corresponding multipole derivative $\partial C_\ell^{\tau g}/\partial X$, using the same pixel-exact discrete CAP filter and beam convolution as the measurement itself (Equations~\ref{eqn:CAP_window}--\ref{eqn:tau_CAP}, Appendix~\ref{app:kSZ_observable}), so that $\mathbf{d}_X(\theta_\mathrm{d}) = \sum_\ell (\partial C_\ell^{\tau g}/\partial X)\, W^\mathrm{disc}(\theta_\mathrm{d},\ell)\,\frac{2\ell+1}{4\pi}\,B(\ell)$. The $\log M_\mathrm{200c}$-derivative of $C_\ell^{\tau g}$ is obtained by finite-differencing the halo-mass-function integral over an upper mass cutoff; the $z$-derivative is the Limber integrand itself parameterized by $\chi$; and the $k$-derivative is calculated by relabeling the $\chi$-dependence of the Limber integrand of Equation~\ref{eqn:C_ell_taug} in terms of $k=(\ell+1/2)/\chi$ at fixed $\ell$.

For the DM\rule[0.5ex]{0.6em}{0.7pt}$z$ sample, the sensitivity follows instead from a per-FRB Fisher information, since each FRB's likelihood (Appendix~\ref{app:FRB_observable}) is already Gaussian in $\hat{X} \equiv \ln\mathrm{DM}_\mathrm{cosmic}(z_\mathrm{s})$ with mean $\mu_l(z_\mathrm{s},\boldsymbol{\Gamma})$ and variance $\sigma_l^2(z_\mathrm{s},\boldsymbol{\Gamma})$ (Equations~\ref{eqn:FRB_mu_l}~and~\ref{eqn:FRB_sigma_l}), with the (fixed) rest-frame host-DM variance added in quadrature to $\sigma^2[\mathrm{DM}_\mathrm{cosmic}]$. For a Gaussian likelihood with both $X$-dependent mean and variance, the per-FRB Fisher information has two terms,
\begin{equation}
\label{eqn:sensitivity_DMz}
\mathcal{S}^\mathrm{DMz}_{XX'} = \sum_{i=1}^{n_\mathrm{FRB}} \left[\frac{1}{\sigma_{l,i}^2}\frac{\partial\mu_{l,i}}{\partial X}\frac{\partial\mu_{l,i}}{\partial X'} + \frac{1}{2\sigma_{l,i}^4}\frac{\partial\sigma_{l,i}^2}{\partial X}\frac{\partial\sigma_{l,i}^2}{\partial X'}\right] ,
\end{equation}
summed over FRBs $i$ in the sample, with $\mu_{l,i}\equiv\mu_l(z_{\mathrm{s},i},\boldsymbol{\Gamma})$ and $\sigma_{l,i}^2\equiv\sigma_l^2(z_{\mathrm{s},i},\boldsymbol{\Gamma})$. The derivatives are computed using only the one-halo term, $P^\mathrm{1h}_{ee}$ (Equation~\ref{eqn:1halo_term}), which encodes the feedback-dependence of the halo gas profile.

For the gas mass fraction, $f_\mathrm{gas, 500c} = M_\mathrm{gas, 500c}/M_\mathrm{500c}$, we derive sensitivity directly from the halo gas profile by writing the gas mass enclosed within $R_\mathrm{500c}$ as an all-space integral against a spherical top-hat window, $W(r) = \Theta(R_\mathrm{500c}-r)$,
\begin{equation}
\label{eqn:mass_enclosed}
M_\mathrm{gas, 500c}(M_\mathrm{200c}) = \int \mathrm{d}^3r\,\rho_\mathrm{gas}(r|M_\mathrm{200c})\,W(r).
\end{equation}
Using Parseval's theorem, we re-write this as an integral over the Fourier-space product of $\tilde\rho_\mathrm{gas}(k|M_\mathrm{200c})$ and $\tilde W(k) = (4\pi/k^3)\left[\sin(kR_{500c}) - kR_{500c}\cos(kR_{500c})\right]$, so that the sensitivity of a halo of mass $M_\mathrm{200c}$ is 
\begin{equation}
\label{eqn:fgas_sensitivity}
\mathcal{S}^{f_\mathrm{gas,500c}}_{\log M_\mathrm{200c},k} = \frac{k^2}{2\pi^2}\,\tilde\rho_\mathrm{gas}(k|M_\mathrm{200c})\,\tilde W(k),
\end{equation}
where both $\tilde\rho_\mathrm{gas}(k|M_\mathrm{200c})$ and $R_{500c}$ depend on $M_\mathrm{200c}$.

The one-dimensional sensitivity to $X \in \{ \log M_\mathrm{200c}, k\}$ (Figure~\ref{fig:SPk_fgas_S19_S25}) is defined as 
\begin{equation}
\label{eqn:kSZ_DMz_1D_sensitivity}
\mathcal{S}_X^{\tau^\mathrm{CAP}/\mathrm{DMz}} = \sqrt{\mathcal{S}_{XX}^{\tau^\mathrm{CAP}/\mathrm{DMz}}}
\end{equation}
for kSZ effect and FRB DM observations, and as an average over a range of halo mass, weighted by the halo mass function,
\begin{equation}
\label{eqn:fgas_1D_sensitivity}
\bar{\mathcal{S}}_k^{f_\mathrm{gas,500c}} = \frac{\int \mathrm{d}M_\mathrm{200c}\,n(M_\mathrm{200c})\,\mathcal{S}^{f_\mathrm{gas,500c}}_{\log M_\mathrm{200c},k}}{\int \mathrm{d}M_\mathrm{200c}\,n(M_\mathrm{200c})}.
\end{equation}

\section{DM\rule[0.5ex]{0.6em}{0.7pt}$z$ Goodness-of-Fit Investigation}
\label{app:dmz_gof}

\begin{figure*}[ht!]
\centering
\includegraphics[width=\textwidth]{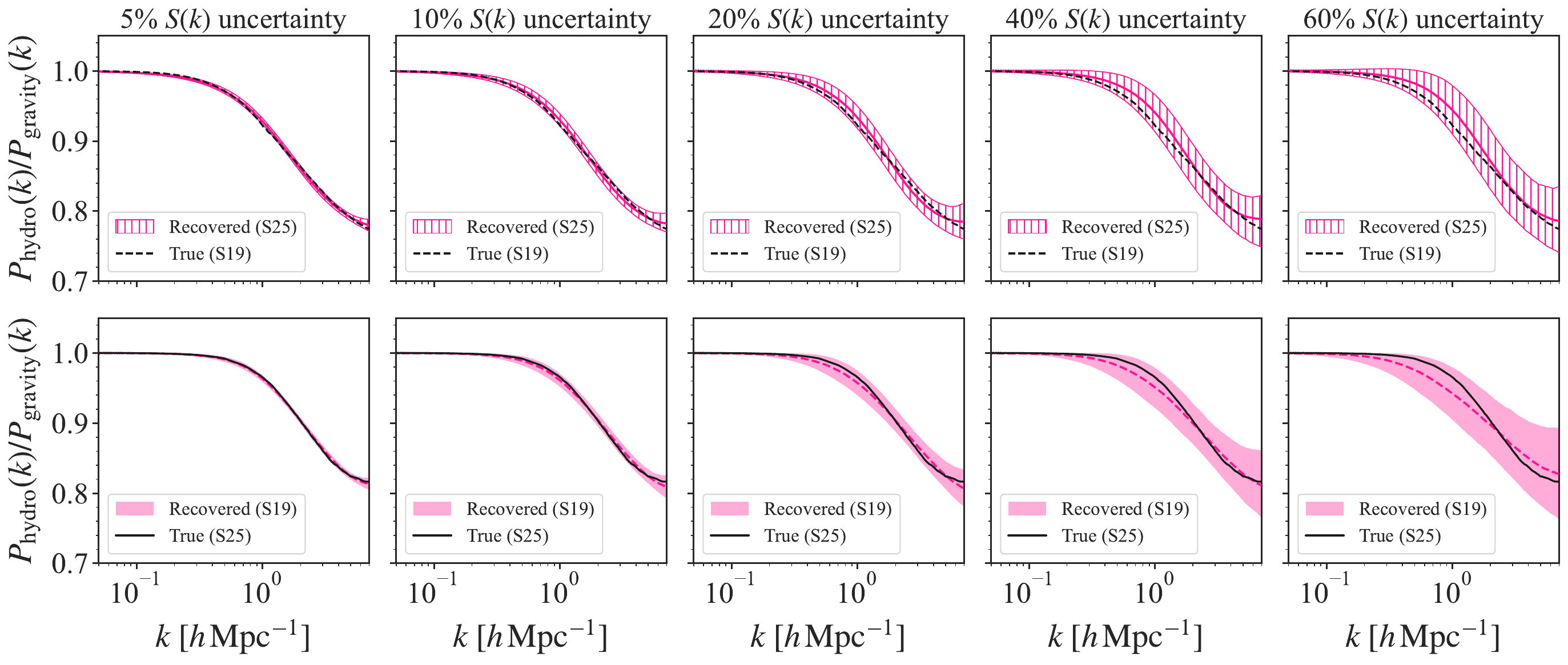}
\caption{Injection-recovery test of the S19/S25 model-dependent shape differences seen in Figure~\ref{fig:single_sample_fits} (Appendix~\ref{app:emulator_only_test}). \textit{Top row}: A noiseless $S(k)$ curve is injected as the data and fit with the S25 model, at progressively larger assumed fractional uncertainty on $S(k)$. \textit{Bottom row}: The same test with the roles reversed, S25 injected and recovered with S19. Lines are posterior medians and bands are 68\% credible regions. At low fractional uncertainty, the recovered curve is nearly indistinguishable from the injected one in both directions. As the fractional uncertainty increases, the recovered credible region widens and its median departs from the injected shape in the same qualitative way as the real single-probe differences in Figure~\ref{fig:single_sample_fits}, but the injected curve remains within the recovered credible region. This demonstrates that the shape differences between S19 and S25 for individual probes reflect the low S/N of current single-sample measurements, not a genuine disagreement between the two models.}
\label{fig:SPk_injection_recovery}
\end{figure*}

Since the FRB DM\rule[0.5ex]{0.6em}{0.7pt}$z$ likelihood (Equation~\ref{eqn:D_FRB}) is not Gaussian, the single-sample $T_\mathrm{PIT,min}$ and $\chi^2$-based $p$-value of Section~\ref{subsec:single_sample_gof} rely on the PIT having its assumed $\chi^2_{n_\mathrm{FRB}}$ sampling distribution. As an independent check, we calibrate the significance of the observed quantile\rule[0.5ex]{0.6em}{0.7pt}quantile deviation directly: for each model, we draw 1,000 mock realizations of $\mathrm{DM}_{\mathrm{exgal},i}$ for every FRB $i$ in the sample, using the best-fit parameters of a DMz-only fit with that model, and recompute the same quantile\rule[0.5ex]{0.6em}{0.7pt}quantile statistic for each mock realization. The resulting empirical distribution gives a calibrated two-sided $p$-value without relying on the asymptotic $\chi^2$ approximation. Figure~\ref{fig:S19_S25_goodness_of_fit} shows the result: the real data fall within the 95\% envelope of this bootstrap for both models, with calibrated $p$-values of $0.75$ (S19) and $0.93$ (S25), confirming the DMz goodness-of-fit conclusion of Section~\ref{subsec:single_sample_gof}.

\section{Injection-Recovery Test} \label{app:injection_recovery}

For individual probes, the inferred $S(k)$ marginally differs in shape between the S19 and S25 models (Figure~\ref{fig:single_sample_fits}). To determine whether these differences reflect a genuine disagreement between the two parameterizations or instead arise from the limited S/N of current measurements, we perform three complementary injection-recovery tests. We first test whether each model's $S(k)$ emulator can reproduce the other model's predictions (Appendix~\ref{app:emulator_only_test}), then validate the full joint DMz+kSZ inference pipeline through self-recovery (Appendix~\ref{app:self_recovery_test}) and cross-recovery (Appendix~\ref{app:cross_recovery_test}) tests using noiseless mock data. Together, these tests assess the flexibility of the two parameterizations and the ability of the inference pipeline to recover an injected $S(k)$.

\subsection{Emulator-only test}
\label{app:emulator_only_test}

We first isolate the behavior of the $S(k)$ emulators by injecting a noiseless $S(k)$ curve at $z=0$ from one model and fitting it with the other, considering both directions: S19 truth recovered with S25, and S25 truth recovered with S19. The baseline feedback parameters of the fitted model are free, with uniform priors given in Table~\ref{table:baryonification_parameters}; all other parameters are fixed to the values listed there. We adopt a Gaussian likelihood with diagonal covariance and a constant fractional uncertainty $f$ across scales,
\begin{equation}
    \ln\mathcal{L}(\boldsymbol{\Gamma})
    = -\frac{1}{2}\sum_i
    \left[
    \frac{S_{\mathrm{model}}(k_i|\boldsymbol{\Gamma})-S_{\mathrm{true}}(k_i)}
    {f\,S_{\mathrm{true}}(k_i)}
    \right]^2,
    \label{eqn:SPk_injection_likelihood}
\end{equation}
where $S_{\mathrm{model}}(k_i|\boldsymbol{\Gamma})$ and $S_{\mathrm{true}}(k_i)$ are the fitted and injected curves, respectively, and the sum runs over $0.05<k<5\,h\,\mathrm{Mpc}^{-1}$. We repeat the fit for $f=5,10,20,40,$ and $60\%$.

\begin{figure*}[ht!]
\centering
\includegraphics[width=\columnwidth]{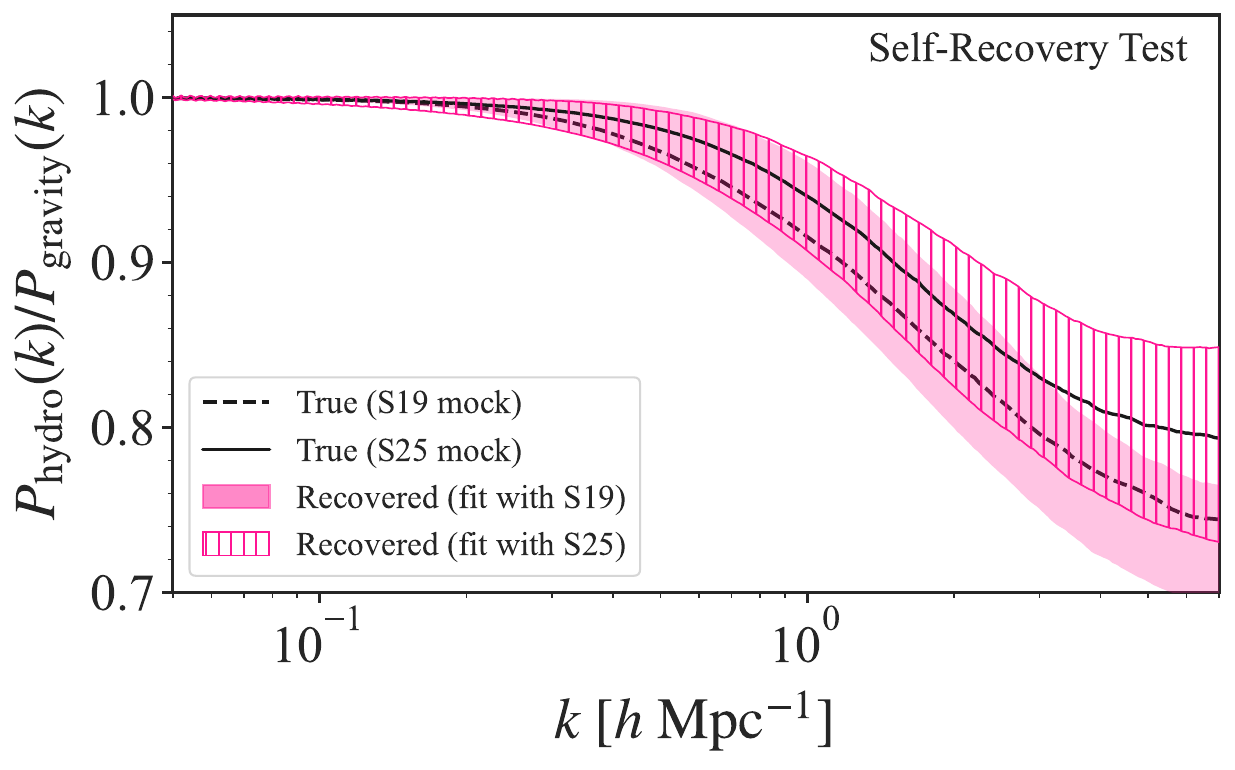}
\includegraphics[width=\columnwidth]{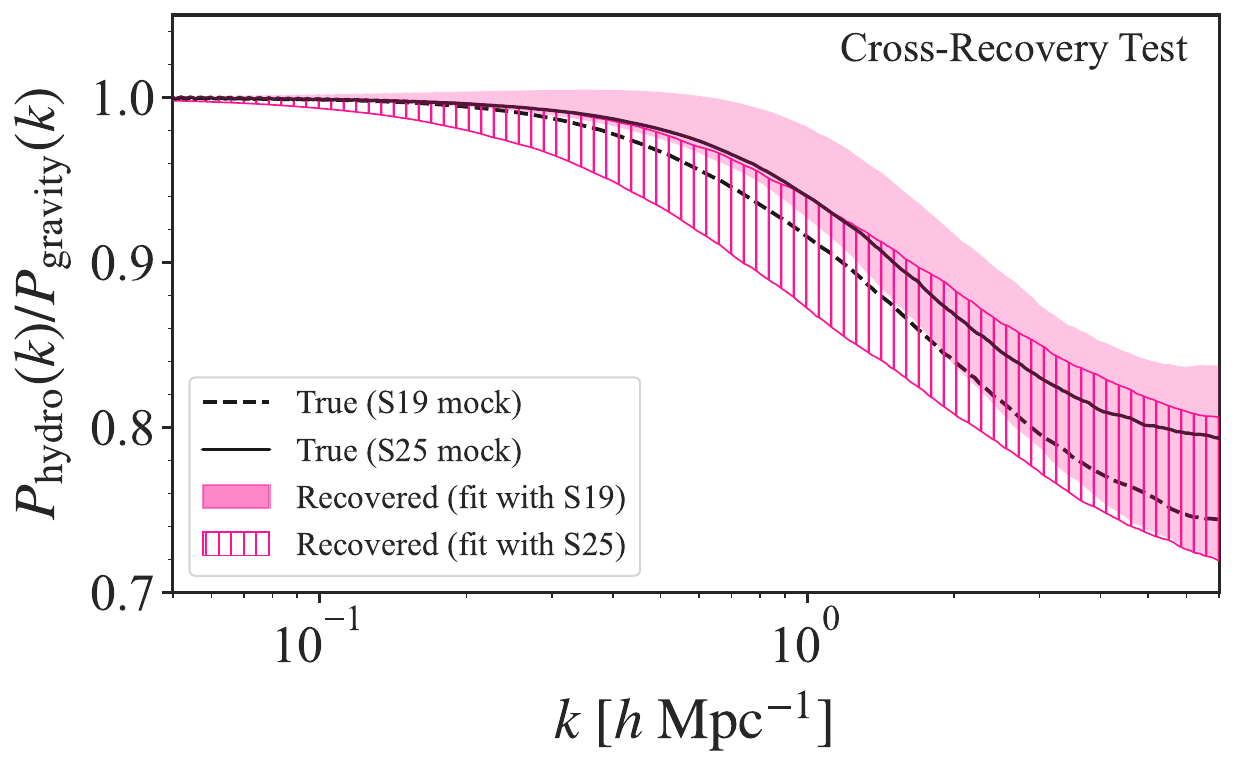}
\caption{Full pipeline self-recovery and cross-recovery tests (Appendices~\ref{app:self_recovery_test} and \ref{app:cross_recovery_test}). \textit{Left panel}: For each model, a noiseless mock DMz+BGS+ELG dataset is generated, and refit from scratch with the full joint likelihood using the same model. \textit{Right panel}: The same two mocks, but refit with the other model instead \rule[0.5ex]{0.6em}{0.7pt} the S19 mock recovered with S25, and vice versa. In both cases, the injected matter power spectrum suppression, $S(k)$, is recovered within its 68\% credible interval. The left panel confirms each model's own inference pipeline correctly recovers its own injected feedback parameters. The right panel shows that this recovery also holds when the fitting model differs from the one that generated the mock.}
\label{fig:SPk_injection_recovery_DMzBGSELG}
\end{figure*}

As shown in Figure~\ref{fig:SPk_injection_recovery}, the injected curve lies within the recovered 68\% credible region at every noise level in both directions. At $f=5$--$10\%$, the recovered and injected curves are nearly indistinguishable; at larger $f$, the posterior broadens and its median departs more visibly from the injected shape, qualitatively resembling the differences between the single-probe fits in Figure~\ref{fig:single_sample_fits}. These results demonstrate that the two emulators can reproduce each other's $S(k)$ predictions within the assumed uncertainties, with the apparent shape differences becoming negligible at sufficiently high S/N.

\subsection{Full-pipeline self-recovery test}
\label{app:self_recovery_test}

The emulator-only test does not establish whether the complete joint inference pipeline, including the DMz and kSZ likelihoods, priors, and sampler (Equation~\ref{eqn:chi2_joint}), can recover a known input. We therefore perform a self-recovery test for each model using mock DMz+BGS+ELG data. We denote these injected parameters by $\boldsymbol{\Gamma}_{\mathrm{true}}$. For the kSZ mocks, we evaluate the model's emulator at $\boldsymbol{\Gamma}_{\mathrm{true}}$. For DMz, we retain the observed FRB redshifts but generate new $\mathrm{DM}_{\mathrm{exgal}}$ values. The cosmic contribution, $\mathrm{DM}_{\mathrm{cosmic}}$, is drawn from the log-normal, moment-matched distribution predicted at $\boldsymbol{\Gamma}_{\mathrm{true}}$ (Appendix~\ref{app:FRB_observable}). Independently, the host-galaxy contribution is drawn from the log-normal population distribution specified by $(\mu_{\mathrm{host,true}},\sigma_{\mathrm{host,true}})$ and converted to the observer frame. We then refit each mock dataset from scratch using the same model, priors, and full joint likelihood as in the real-data analysis.

The left panel of Figure~\ref{fig:SPk_injection_recovery_DMzBGSELG} shows that, for both S19 and S25, the injected $S(k)$ lies within the recovered 68\% credible interval. Thus, each model's full inference pipeline successfully recovers its own injected signal.

\subsection{Full-pipeline cross-recovery test}
\label{app:cross_recovery_test}

Finally, we test whether the full joint inference pipeline can reproduce one model's predictions when fitting mock data generated by the other. We use the same mock datasets as in the self-recovery test, but reverse the fitting model: the S19 mock is fit with S25, and the S25 mock is fit with S19. This tests whether the cross-model consistency found using the $S(k)$ emulators alone persists when DMz and kSZ are jointly constrained.

The right panel of Figure~\ref{fig:SPk_injection_recovery_DMzBGSELG} shows that, in both directions, the injected $S(k)$ lies within the recovered 68\% credible interval. The two parameterizations can therefore reproduce each other's injected signals not only at the emulator level but also within the full joint inference framework. Taken together, the three tests indicate that the shape differences seen in individual-probe fits do not establish an intrinsic incompatibility between S19 and S25; they are consistent with the limited constraining power of current measurements.

\section{Whitened-Residuals Diagnostics} \label{app:whitened_residuals}

\begin{figure*}[ht!]
\centering
\includegraphics[width=\textwidth]{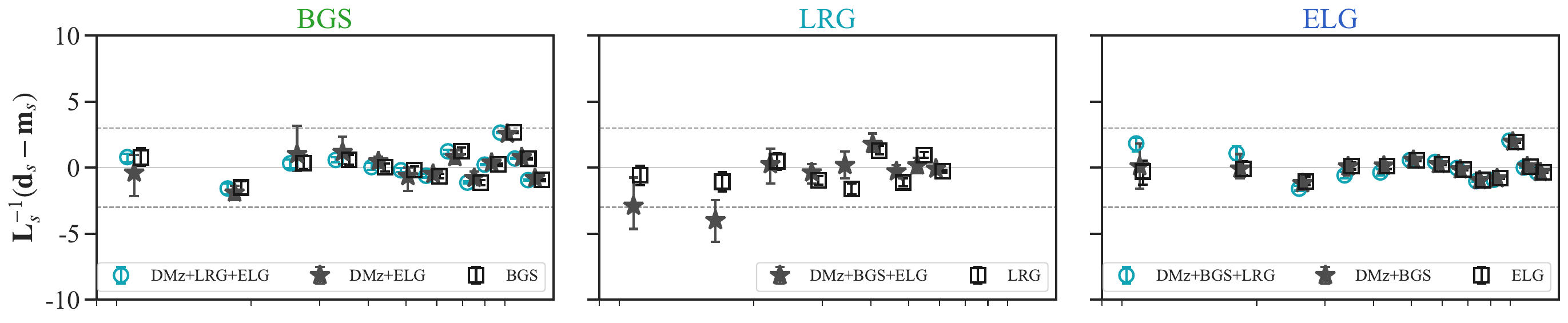}
\includegraphics[width=\textwidth]{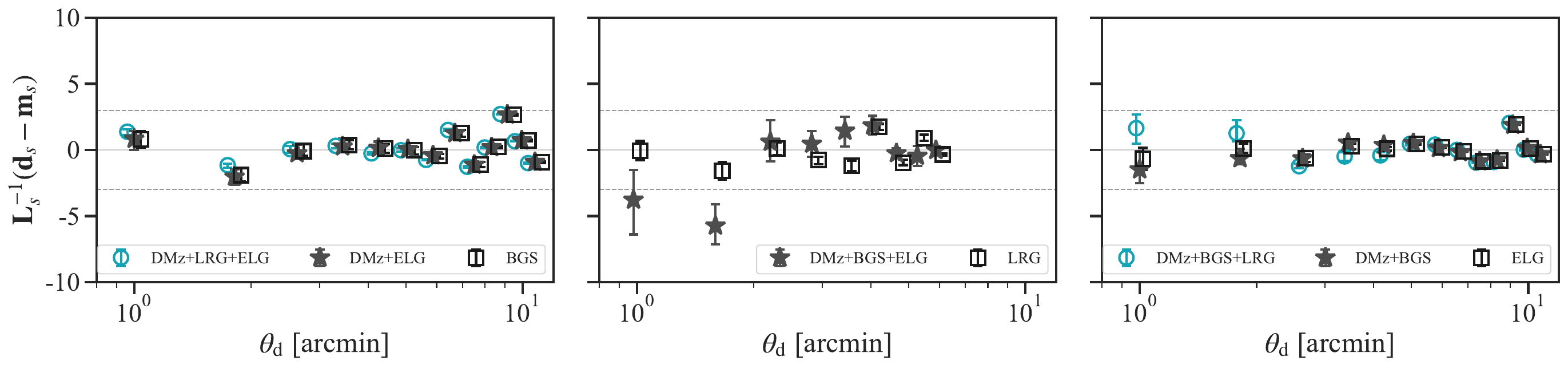}
\caption{Whitened residuals $\mathbf{L}_s^{-1}(\mathbf{d}_s-\mathbf{m}_s)$, where $\mathbf{L}_s$ is the Cholesky decomposition of the total data covariance ($\mathbf{C}_s = \mathbf{L}_s\mathbf{L}_s^T$), for BGS, LRG, and ELG (panels) under S19 (top row) and S25 (bottom row) models. Points show the posterior median with 68\% credible-interval (over posterior draws) error bars: open-teal-circles are conditioned on data that include LRG, filled-gray-stars are conditioned on LRG-free data, and open-black-squares are the sample's own self-fit. Dashed horizontal lines mark $\pm 3$. BGS and ELG residuals are clustered around zero for all conditioning sets and both models. The LRG self-fit residuals are also within $\pm 3$, whereas the LRG prediction conditioned on LRG-free data (filled gray stars) lies above the data at the two smallest apertures ($\sim 3$--$4\sigma$ in S19 and $\sim 4$--$6\sigma$ in S25). The residuals also oscillate in sign from bin to bin, mildly in BGS at $\theta_\mathrm{d}\gtrsim5^\prime$ and more strongly in LRG at $\theta_\mathrm{d}\gtrsim3.5^\prime$; no smooth variation of the model can reproduce this behavior, which we interpret as a measurement artifact (Appendix~\ref{app:whitened_residuals}).}
\label{fig:held_out_prediction_whitened_residuals}
\end{figure*}

We examine where the model predictions depart from the BGS, LRG, and ELG measurements using the whitened residuals, $\mathbf{L}_s^{-1} (\mathbf{d}_s-\mathbf{m}_s)$, which properly account for the strongly off-diagonal structure of the covariance matrices.

With strongly off-diagonal covariance contributions, a raw per-bin residual compared to its own diagonal error bar can be misleading: several correlated apertures drifting together can appear as independent problems, while a genuine outlier along a correlated direction can hide within its own diagonal uncertainty. We therefore examine the whitened residual, $\mathbf{w}_s=\mathbf{L}_s^{-1}(\mathbf{d}_s-\mathbf{m}_s)$, where $\mathbf{L}_s$ is the Cholesky decomposition of the total covariance $\mathbf{C}_s$ (Equation~\ref{eqn:total_covariance}), i.e. the unique lower-triangular matrix satisfying $\mathbf{C}_s=\mathbf{L}_s\mathbf{L}_s^T$. If the model is correct, $\mathbf{d}_s-\mathbf{m}_s$ is drawn from a distribution with covariance $\mathbf{C}_s$, so $\mathrm{Cov}(\mathbf{w}_s) = \mathbf{I}$, the identity matrix: each entry of $\mathbf{w}_s$ should scatter as an independent, unit-variance standard normal. This is why $\mathbf{L}_s^{-1}(\mathbf{d}_s-\mathbf{m}_s)$, rather than the raw residual, is the quantity to examine for outliers when the covariance is strongly off-diagonal, as shown in Figure~\ref{fig:held_out_prediction_whitened_residuals}.

With the angular apertures ordered by increasing $\theta_\mathrm{d}$, the whitened residual of a given bin measures the mismatch at that bin which is not already accounted for by the smaller apertures. We show the whitened residuals for the single-sample fits (open squares) and for the held-out predictions conditioned on other data (circles and stars) along with uncertainties from the inferred model's posterior in Figure~\ref{fig:held_out_prediction_whitened_residuals}. The single-sample residuals of all three samples are within about $\pm 3\sigma$, consistent with the acceptable single-sample fits of Section~\ref{subsec:single_sample_gof}. The BGS and ELG residuals remain small for all conditioning sets, apart from isolated excursions of $\approx 2$--$3 \sigma$ near $\theta_\mathrm{d}\approx1.8^\prime$ and $\approx9^\prime$. The LRG prediction conditioned on DMz+BGS+ELG, in contrast, exceeds the measured profile at the two smallest apertures ($\theta_\mathrm{d}\lesssim1.6^\prime$), with whitened residuals of $\sim 3$--$4 \sigma$ in S19 and $ \sim 4$--$6 \sigma$ in S25, and agrees within $\approx\pm3 \sigma$ at larger apertures. This is the amplitude offset at small angular scales quantified in Appendix~\ref{app:mass_calibration}. These residuals alone cannot distinguish between a measurement systematic, a halo-mass or HOD miscalibration, and a limitation of the shared gas model.

\begin{figure}[h]
\centering
\includegraphics[width=\columnwidth]{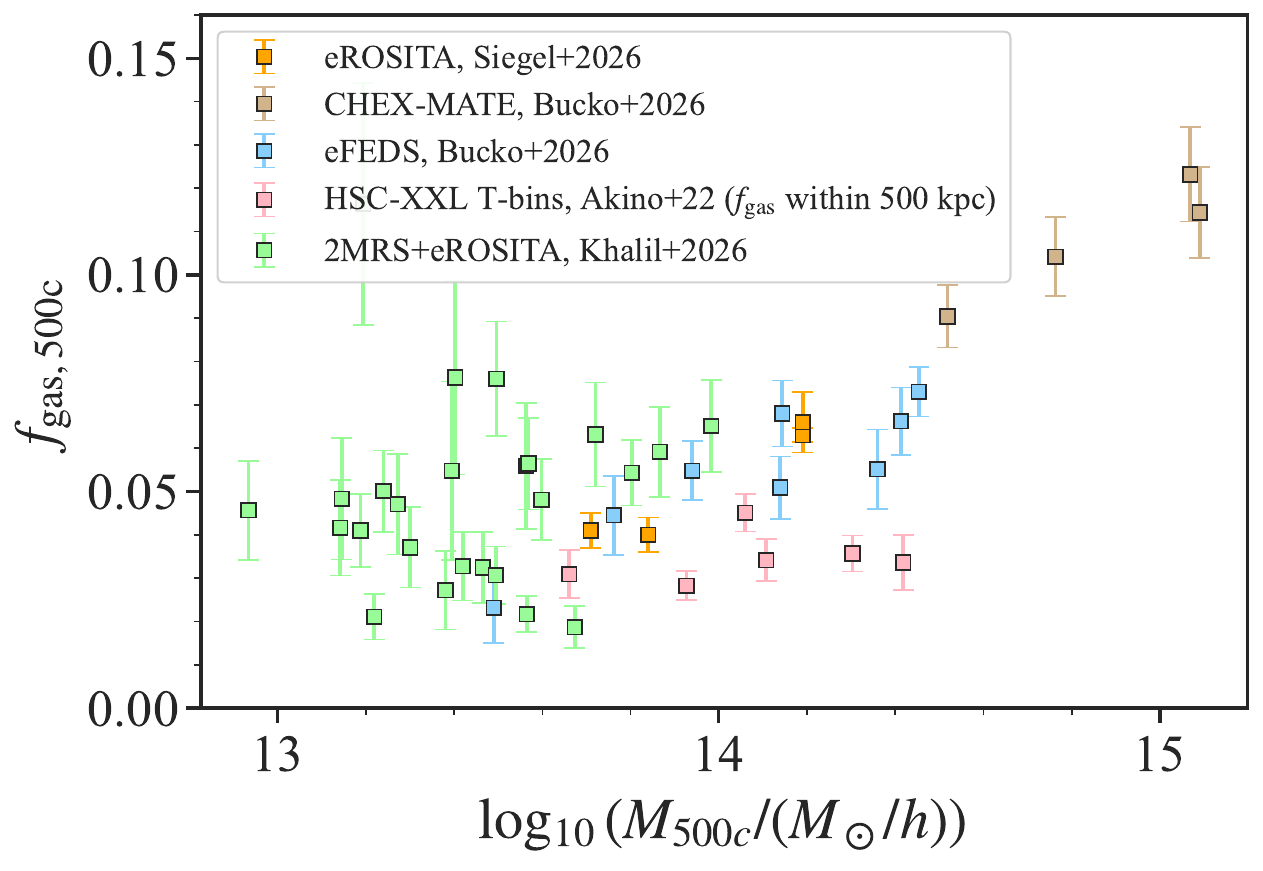}
\caption{The halo gas mass fraction, $f_\mathrm{gas}(M_\mathrm{500c})$, measured by the five X-ray datasets used as held-out predictive checks (Section~\ref{subsec:cross_sample_consistency}): eROSITA, CHEX-MATE, eFEDS, HSC-XXL temperature-binned stacks, and 2MRS+eROSITA groups. The HSC-XXL points lie below the trend of the other surveys at comparable mass because of their fixed $500$~kpc aperture (Appendix~\ref{app:xray_observable}) capturing less gas than a measurement scaled to $R_\mathrm{500c}$.}
\label{fig:xray_data_overview}
\end{figure}

\begin{figure*}[ht!]
\centering
\includegraphics[width=\textwidth]{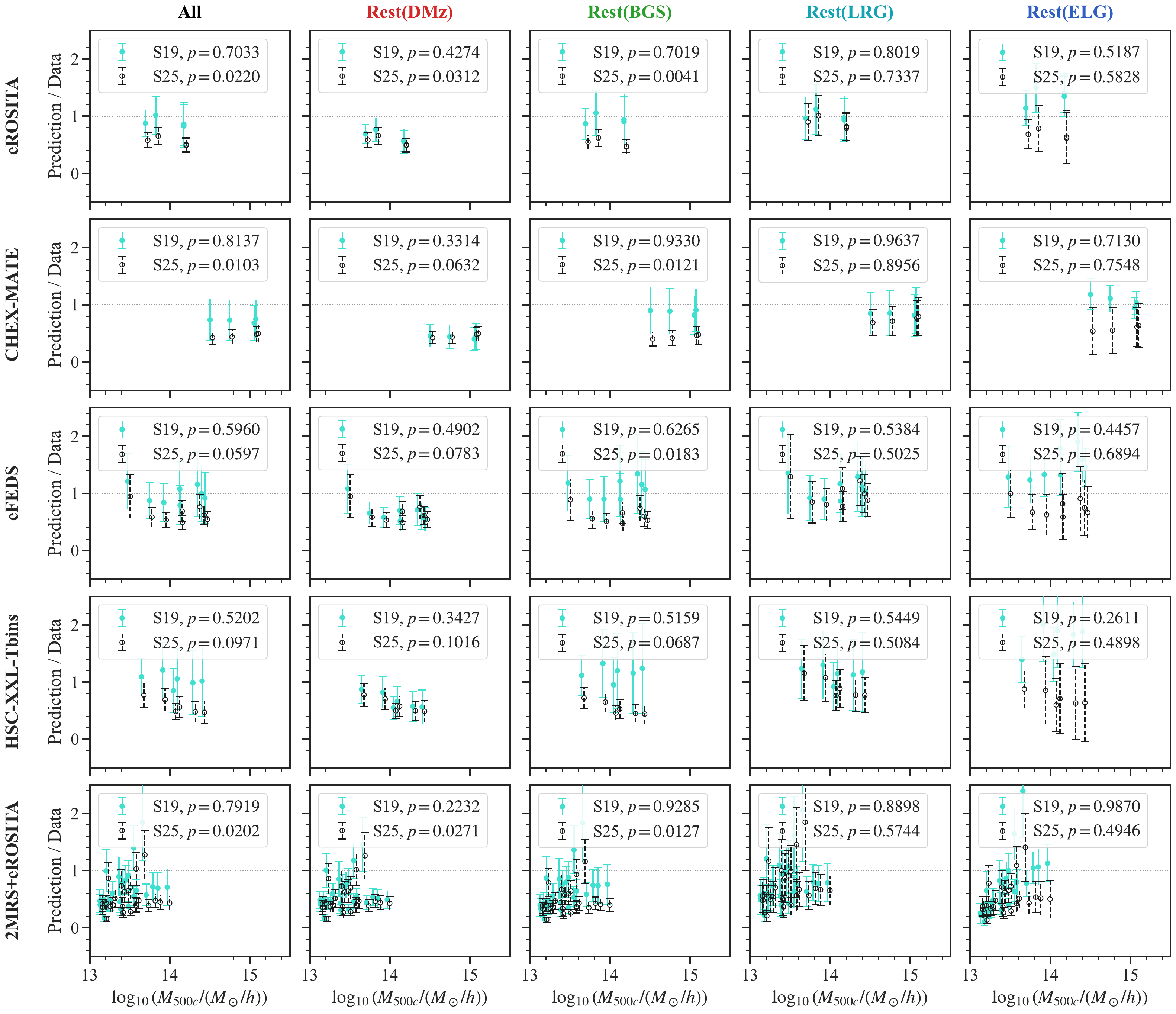}
\caption{Ratio of the predicted to measured $f_\mathrm{gas}$ for each X-ray dataset (rows), under each conditioning set of Table~\ref{table:xray_ppd} (columns), for S19 (filled markers) and S25 (open markers); the dotted line marks a ratio of 1. Error bars propagate both the data's measurement uncertainty and the model's 68\% credible interval. S19 is close to unity throughout, matching its uniformly high $p$-values (Table~\ref{table:xray_ppd}). For S25, the ratio moves closer to unity for most surveys once LRG or ELG is excluded, consistent with Section~\ref{subsec:xray_ppd}.}
\label{fig:xray_fgas_prediction_ratio}
\end{figure*}

Additionally, the whitened residuals oscillate in sign from bin to bin, mildly in BGS at large angular apertures ($\theta_\mathrm{d} \gtrsim 5^\prime$) and more strongly in LRG at $\theta_\mathrm{d} \gtrsim 3^\prime$, and the same pattern appears in the held-out LRG predictions for both models and both conditioning sets (Figure~\ref{fig:held_out_prediction_whitened_residuals}). No smooth variation of the feedback or HOD parameters can reproduce this oscillatory behavior. Both enter only through the model prediction, which is smooth in $\theta_\mathrm{d}$ after beam convolution and CAP filtering, and therefore only shift the residuals along the smooth, high-variance eigenmodes of $\mathbf{C}_s$, whereas alternating whitened residuals require power in its oscillatory, low-variance modes. We therefore interpret the oscillations as an artifact of the measurement (or of its covariance estimate in the low-variance modes) and not as a model deficiency. Determining their origin is beyond the scope of this work.

\vspace{-0.1cm}

\section{X-ray Gas-Fraction Predictive Check} \label{app:xray_predictive_check}

\begin{figure*}[ht!]
\centering
\includegraphics[width=0.875\columnwidth]{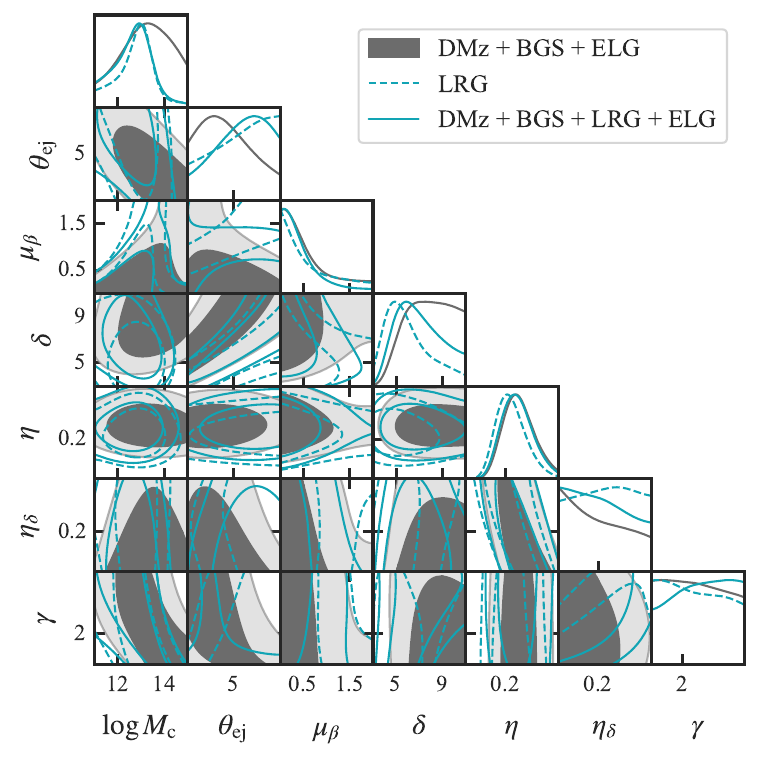}
\includegraphics[width=1.125\columnwidth]{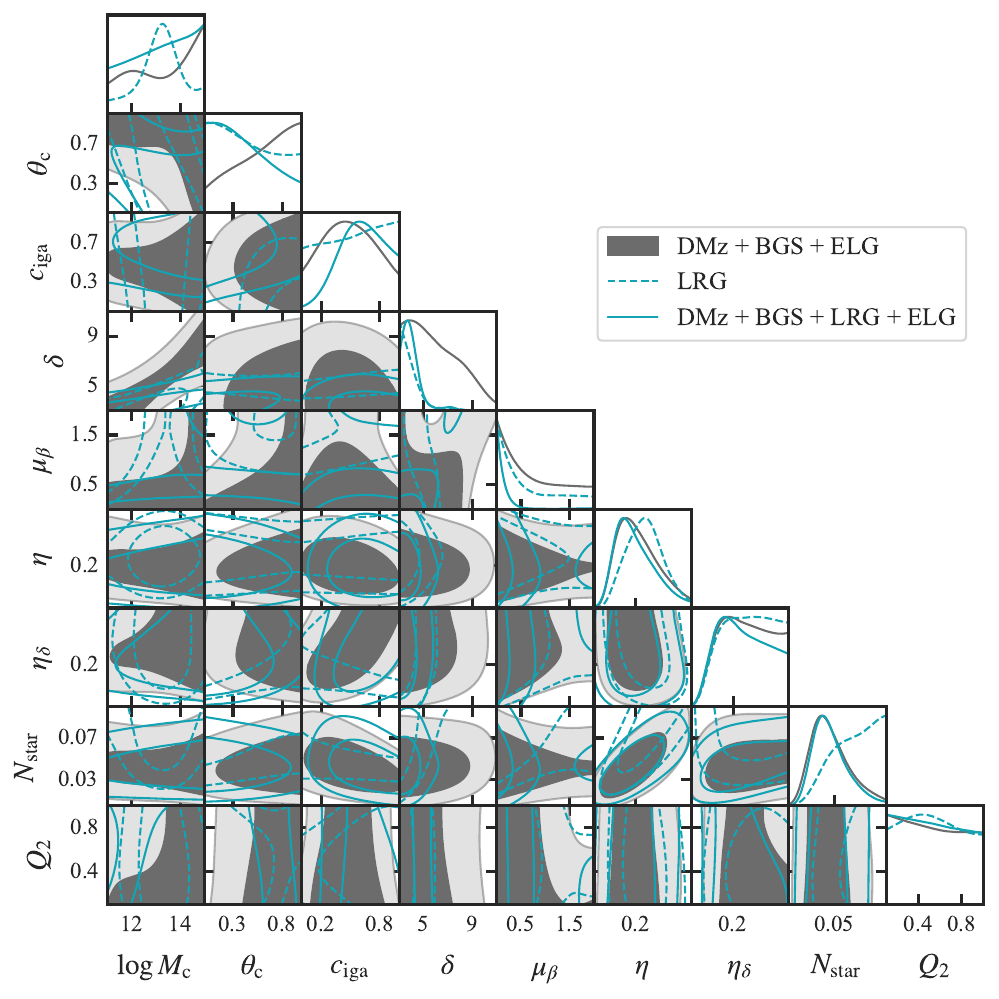}
\caption{Gas feedback parameter posteriors for three conditioning sets: DMz+BGS+ELG, LRG-only, and all four samples combined for S19 (left) and S25 (right). In S25, the all-four-sample posterior on $\log M_\mathrm{c}$, $\theta_\mathrm{c}$, and $\mu_\beta$ shifts toward LRG's preferred values relative to DMz+BGS+ELG, with $\log M_\mathrm{c}$ extending toward the upper edge of its prior. In S19, the all-four-sample posterior on the gas-extent parameter, $\theta_\mathrm{ej}$, also shifts toward LRG's preference rather than remaining close to DMz+BGS+ELG. These shifts show how the inclusion of LRG changes the inferred gas-profile parameters in each model; their implications for the independent X-ray predictions are shown in Figure~\ref{fig:xray_fgas_prediction_ratio}.}
\label{fig:param_posteriors}
\end{figure*}

This appendix provides a visual complement to Table~\ref{table:xray_ppd} (Section~\ref{subsec:xray_ppd} and \ref{subsec:cross_sample_consistency}), presenting the X-ray gas-fraction measurements, their predicted-to-measured ratio, and the feedback parameter posteriors for different conditioning sets. This will provide data- and parameter-level views of the model-dependent X-ray consistency behavior. Figure~\ref{fig:xray_data_overview} shows the $f_\mathrm{gas}(M_\mathrm{500c})$ measurements from all five X-ray datasets: eROSITA~\citep{2026ApJ..1003..151S}, CHEX-MATE and eFEDS~\citep{2026arXiv260909144B}, HSC-XXL temperature-binned stacks~\citep{2022PASJ...74..175A}, and 2MRS+eROSITA groups~\citep{2026A&A...714A.194K}. The HSC-XXL measurements lie systematically below the trend set by the other four datasets at comparable masses because their gas masses are measured within a fixed $500$~kpc physical aperture rather than $R_\mathrm{500c}$ (Appendix~\ref{app:xray_observable}).

Figure~\ref{fig:xray_fgas_prediction_ratio} shows the ratio of predicted to measured $f_\mathrm{gas}$ for each survey, model, and conditioning set considered in Table~\ref{table:xray_ppd}. Predictions are evaluated at the masses of the corresponding measurements, with uncertainties propagated from both the observational errors and the model's 68\% credible interval. S19 consistently predicts the measurements across all conditioning sets, with ratios clustered around unity, in agreement with its uniformly high predictive $p$-values. S25, in contrast, exhibits a more pronounced departure from unity, where the predicted gas fractions fall below the measurements for conditioning sets that include LRG and ELG. The agreement generally improves upon removing either sample, reproducing the pattern in Table~\ref{table:xray_ppd}. Removing LRG brings the predictions closer to the measurements more completely than removing ELG.

To investigate the origin of this model-dependent behavior, Figure~\ref{fig:param_posteriors} compares the feedback parameter posteriors for three conditioning sets -- DMz+BGS+ELG, LRG-only, and all four samples. In S25, the all-four-sample posterior distributions of $\theta_\mathrm{c}$, $\mu_\beta$, and $\log M_\mathrm{c}$ lie closer to the LRG-only constraints than to those from DMz+BGS+ELG, indicating that LRG substantially influences the inferred gas profile. S19 exhibits a similar posterior shift, where its all-four-sample posterior on the gas-extent parameter $\theta_\mathrm{ej}$ also moves toward the LRG-only preference; $\delta$ exhibits a similar, albeit weaker, shift. Thus, S19's good X-ray predictions do not arise because DMz prevents LRG from shifting $\theta_\mathrm{ej}$. Nevertheless, the predicted-to-measured ratios establish that DMz remains important for S19's cluster-scale consistency: removing DMz lowers the predicted gas fractions compared to their measured values. The parameter combinations responsible for this change are not isolated by these comparisons, and differences in the mass and redshift ranges probed by the conditioning samples may also contribute.

\begin{figure*}[ht!]
\vspace{-1cm}
\centering
\includegraphics[width=\textwidth]{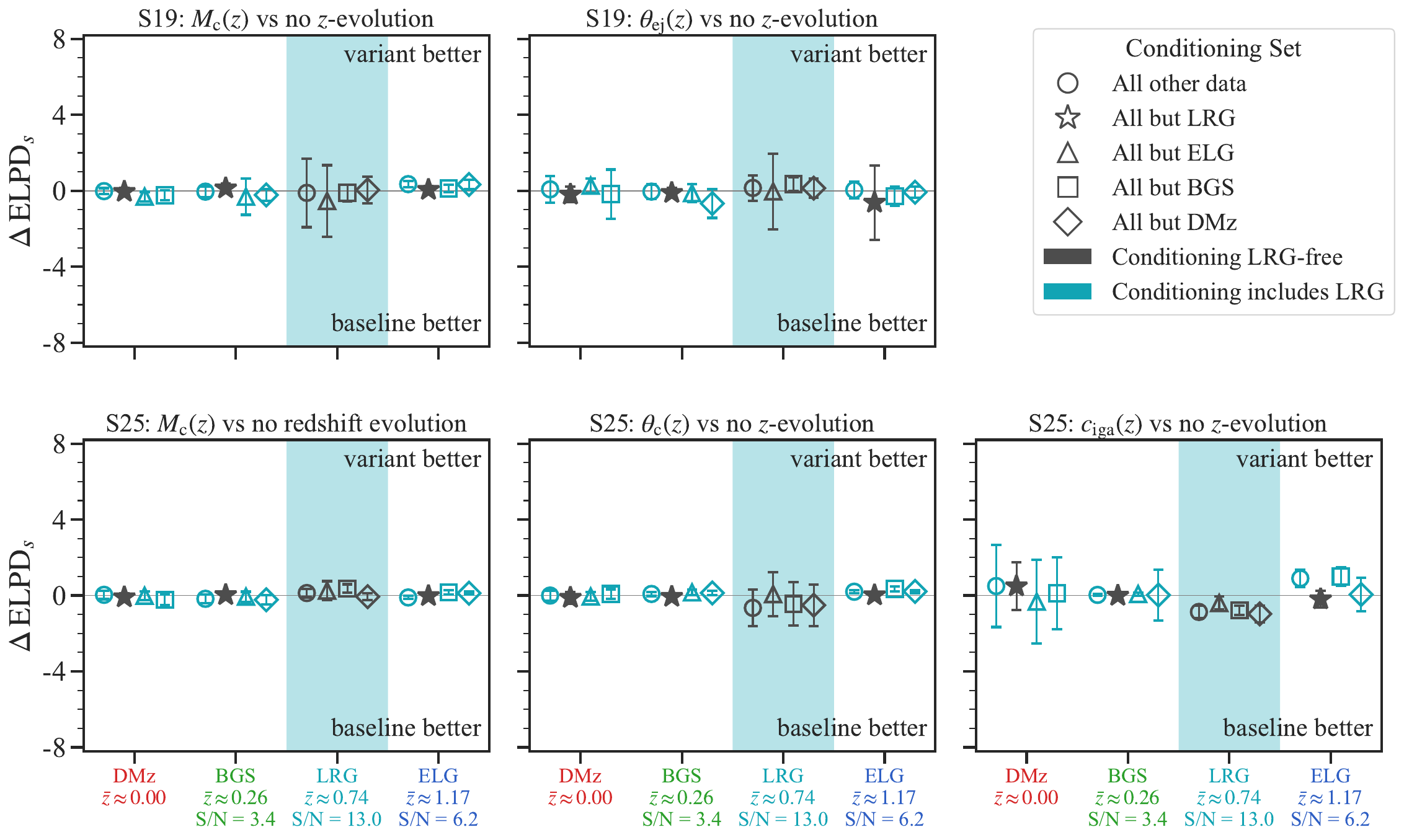}
\caption{The predictive performance of redshift-evolution model variants relative to their baselines (Appendix~\ref{app:redshift_evolution_model_variants}). Each upper (lower) panel shows $\Delta \mathrm{ELPD}_\mathrm{s}$ (Equation~\ref{eqn:ELPD}) for a variant minus its own S19 (S25) baseline, for held-out sample $s$. Positive values mean the variant predicts better. The baselines fix the redshift-evolution exponents to zero, and each variant frees a subset of them. Markers follow Figure~\ref{fig:ELPD_S19_vs_S25} convention, and the LRG held-out sample column is shaded. As in Figure~\ref{fig:ELPD_S19_vs_S25}, only the filled stars, which are neither conditioned nor held-out on LRG, are used to assess the variants. Based on these, none of the variants are consistently preferred over the no $z$-evolution baseline, across both S19 and S25 models ($\Delta \mathrm{ELPD}_s \sim 0$).}
\label{fig:ELPD_S19_S25_zevolution_variants}
\end{figure*}

Finally, we note that the predictive $p$-values should be interpreted as indicative rather than exact. The eROSITA gas fractions are assigned flat $10\%$ uncertainties without a separate contribution from mass uncertainties and the CHEX-MATE bins use Planck SZ-proxy masses that are not corrected for SZ mass bias (Appendix~\ref{app:xray_observable}). Therefore, the mass-calibration uncertainties limit the precision with which the X-ray predictive $p$-values can be interpreted.

\section{Redshift-Evolution Model Comparison} \label{app:redshift_evolution_model_variants}

\setlength{\tabcolsep}{27pt}
\begin{deluxetable*}{lcccc}
\label{table:z_evolution_constraints}
\tabletypesize{\footnotesize}
\tablecaption{Redshift-evolution constraints from the LRG-inclusive fits (DMz+BGS+LRG+ELG) for S19 (top) and S25 (bottom). Each column is one evolution variant, defined by which exponents are freed (all others are fixed to zero). Rows give the posterior medians and 68\% credible intervals of the freed evolution exponents $\nu_X$ and of the inferred matter power spectrum suppression, $S(k=1\,h\,\mathrm{Mpc}^{-1})$, evaluated at the mean redshifts of the DMz ($=0.00$), BGS ($z=0.26$), LRG ($z=0.74$), and ELG ($z=1.17$) samples. The exponents are defined in Equations~\ref{eqn:S19_z_evolution} and \ref{eqn:S25_z_evolution}, and all are consistent with zero.}
\tablehead{\colhead{} & \multicolumn{4}{c}{Evolution variant (freed exponents)}}
\startdata
\multicolumn{5}{l}{\textbf{S19}} \\
\hline
Freed exponents & $\nu_{M_\mathrm{c}}$ & $\nu_{\theta_\mathrm{ej}}$ & $\nu_{M_\mathrm{c}}$, $\nu_{\theta_\mathrm{ej}}$ & \\
\hline
$\nu_{M_\mathrm{c}}$ & $0.79_{-2.74}^{+2.75}$ & \nodata & $0.69_{-3.64}^{+2.91}$ & \\
$\nu_{\theta_\mathrm{ej}}$ & \nodata & $0.06_{-1.11}^{+0.77}$ & $0.22_{-1.57}^{+0.76}$ & \\
$S(k=1,\,z=0.00)$ & $0.88_{-0.04}^{+0.04}$ & $0.89_{-0.04}^{+0.04}$ & $0.89_{-0.03}^{+0.04}$ & \\
$S(k=1,\,z=0.26)$ & $0.87_{-0.03}^{+0.03}$ & $0.87_{-0.02}^{+0.02}$ & $0.87_{-0.02}^{+0.03}$ & \\
$S(k=1,\,z=0.74)$ & $0.87_{-0.01}^{+0.02}$ & $0.86_{-0.01}^{+0.02}$ & $0.86_{-0.01}^{+0.02}$ & \\
$S(k=1,\,z=1.17)$ & $0.89_{-0.02}^{+0.01}$ & $0.87_{-0.02}^{+0.03}$ & $0.88_{-0.03}^{+0.02}$ & \\
\hline
\multicolumn{5}{l}{\textbf{S25}} \\
\hline
Freed exponents & $\nu_{M_\mathrm{c}}$ & $\nu_{\theta_\mathrm{c}}$ & $\nu_{c_\mathrm{iga}}$ & $\nu_{M_\mathrm{c}}$, $\nu_{\theta_\mathrm{c}}$, $\nu_{c_\mathrm{iga}}$ \\
\hline
$\nu_{M_\mathrm{c}}$ & $0.21_{-2.83}^{+2.63}$ & \nodata & \nodata & $-0.13_{-2.61}^{+2.85}$ \\
$\nu_{\theta_\mathrm{c}}$ & \nodata & $-0.73_{-2.03}^{+1.77}$ & \nodata & $-1.02_{-1.93}^{+1.86}$ \\
$\nu_{c_\mathrm{iga}}$ & \nodata & \nodata & $0.01_{-1.36}^{+1.34}$ & $0.14_{-1.43}^{+1.34}$ \\
$S(k=1,\,z=0.00)$ & $0.87_{-0.02}^{+0.02}$ & $0.88_{-0.02}^{+0.04}$ & $0.87_{-0.02}^{+0.03}$ & $0.89_{-0.03}^{+0.04}$ \\
$S(k=1,\,z=0.26)$ & $0.87_{-0.02}^{+0.02}$ & $0.88_{-0.01}^{+0.03}$ & $0.88_{-0.02}^{+0.02}$ & $0.89_{-0.02}^{+0.02}$ \\
$S(k=1,\,z=0.74)$ & $0.89_{-0.01}^{+0.01}$ & $0.90_{-0.01}^{+0.01}$ & $0.90_{-0.01}^{+0.02}$ & $0.90_{-0.01}^{+0.02}$ \\
$S(k=1,\,z=1.17)$ & $0.91_{-0.01}^{+0.01}$ & $0.92_{-0.01}^{+0.01}$ & $0.92_{-0.01}^{+0.01}$ & $0.92_{-0.01}^{+0.01}$ \\
\enddata
\end{deluxetable*}

\vspace{-0.8cm}

Section~\ref{subsec:model_comparison} restricts the baseline S19-versus-S25 ELPD comparison to the three LRG-free combinations. Here, we extend the comparison to redshift-evolution variants of both models (Equations~\ref{eqn:S19_z_evolution} and \ref{eqn:S25_z_evolution}), in which subsets of the redshift-evolution exponents fixed to zero in the baseline are freed. For each variant, we compute $\Delta\mathrm{ELPD}_s$ (Equation~\ref{eqn:ELPD}) relative to its own no-evolution baseline, using the same LRG-free held-out/conditioning combinations as in the main text. Figure~\ref{fig:ELPD_S19_S25_zevolution_variants} shows no consistent improvement over the corresponding baseline for either model. Therefore, the current data do not require redshift evolution of the feedback parameters, and we adopt the no-evolution baselines throughout the main text.

This result does not imply that the gas physics is non-evolving, nor does ``no evolution'' have the same meaning in both models. In S19, all baseline parameters, including the truncation radius $\theta_{\mathrm{ej}}$, are constant, so $f_{\mathrm{gas,500c}}$ at fixed halo mass is nearly independent of redshift, apart from changes in halo structure (e.g., concentration and $R_{\mathrm{500c}}$). In S25, the truncation radius is $\epsilon(\nu)r_{\mathrm{200}}$, with $\epsilon(\nu)=4+0.5\nu$ (Appendix~\ref{app:analytical_gas_density_profile_models}). Because $\nu$ increases with redshift at fixed mass, the baseline S25 profile evolves even when all feedback-evolution exponents $\nu_X$ are zero. Thus, the S25 variants test whether additional evolution beyond that already built into $\epsilon(\nu)$ is preferred. More generally, the baseline fixes the feedback parameters at all halo masses, whereas the evolution variants introduce additional freedom through exponents with broad priors that are not empirically calibrated. The null ELPD result therefore applies to these specific parameterizations, rather than establishing that feedback physics does not evolve.

The choice of reference variable also matters. At fixed peak height $\nu$, halo mass increases toward lower redshift, so $f_{\mathrm{gas,500c}}(\nu)$ shifts toward lower $\nu$ with decreasing redshift. This behavior follows from the parameterization and is not an independent empirical result. Although several halo properties are approximately universal in $\nu$, gas fractions need not be: baryonic processes may depend on factors beyond gravitational assembly history. Whether feedback is best described at fixed mass, fixed $\nu$, or through a quantity related to halo binding energy remains an open physical question beyond the present model comparison.

We next ask whether redshift evolution could reconcile the LRG sample with the other probes. Because LRG shows mild tension with the other samples, we examine the LRG-inclusive chains for the evolution exponents governing the characteristic mass scale and gas-profile parameters (Equations~\ref{eqn:S19_z_evolution} and \ref{eqn:S25_z_evolution}). Table~\ref{table:z_evolution_constraints} reports these constraints alongside the implied suppression $S(k=1\,h\,\mathrm{Mpc}^{-1})$ at the mean redshifts of the DMz, BGS, LRG, and ELG samples. In every variant of both models, the evolution exponents are weakly constrained, with 68\% intervals spanning several units, and are consistent with zero at $1\sigma$. The implied suppression evolves only mildly, and by less than or comparable to its 68\% interval.

The weaker suppression at higher redshift in S25 is the direction expected from hydrodynamical simulations, and may reflect the models' distinct calibration histories: S25 was tested for redshift evolution against hydrodynamical simulations, and \citet{2021JCAP...12..046G} separately calibrated an evolving version of S19 against simulations, finding $\log M_\mathrm{c}$ decreasing with redshift. In the LRG-inclusive S19 chains, the median $\nu_{M_\mathrm{c}}$ is positive (increasing $\log M_\mathrm{c}$ with redshift, e.g.\ $\nu_{M_\mathrm{c}}=0.79^{+2.75}_{-2.74}$), opposite to that simulation-calibrated result, but it is consistent with zero. We therefore do not use this model-dependent behavior to justify setting LRGs aside. That choice rests on the single-sample and cross-sample consistency tests in Sections~\ref{subsec:single_sample_gof} and \ref{subsec:cross_sample_consistency}. The weakly constrained evolution exponents, whose implied trends differ in sign between the models and are not significant in either, provide no evidence that redshift evolution resolves the LRG tension. We therefore find no indication that our decision to treat LRG separately from the fiducial DMz+BGS+ELG combination depends on adopting the no-evolution baseline.

\section{Robustness to HOD Modeling Uncertainties}
\label{app:scale_cut}

\begin{figure}[ht!]
\centering
\includegraphics[width=\columnwidth]{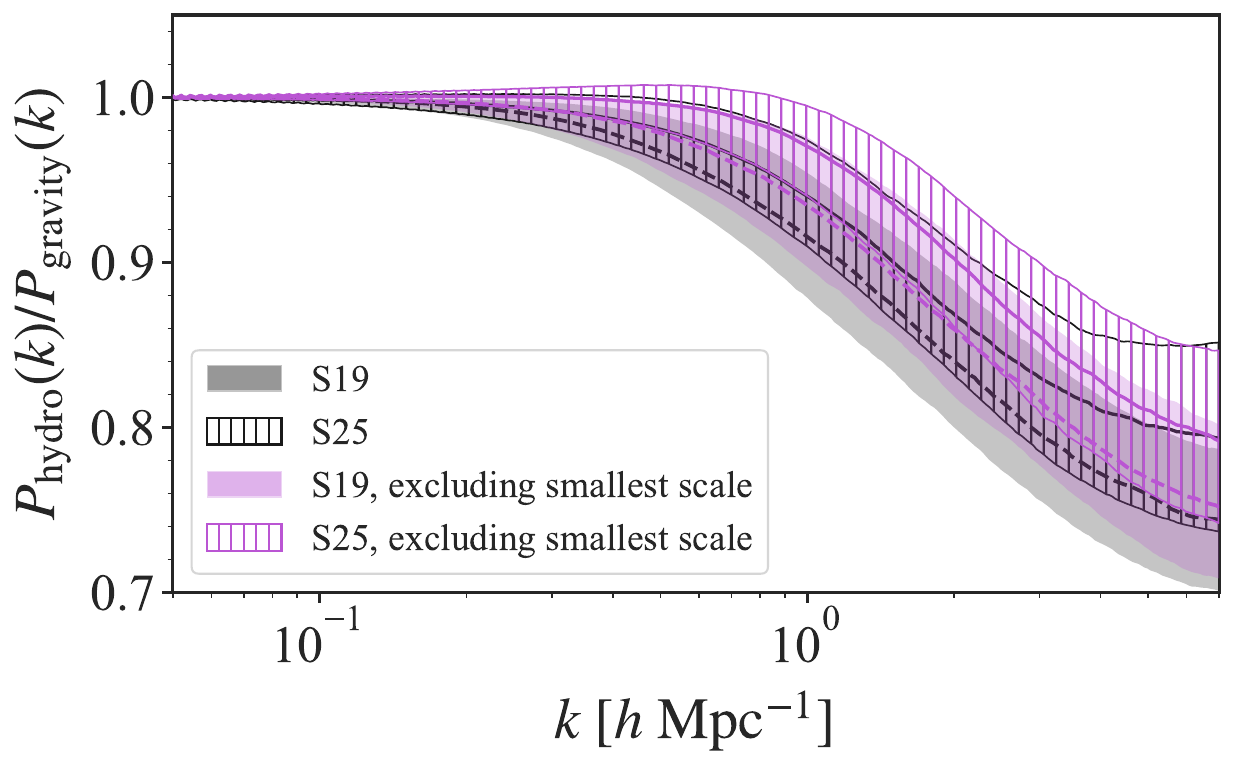}
\caption{The robustness of the inferred matter power spectrum suppression to excluding the smallest angular scale, which is expected to be most sensitive to beam smoothing and uncertainties in the one-halo component of the HOD (see Appendix~\ref{app:HOD}). We show the suppression, $S(k) = P_\mathrm{hydro}(k)/P_\mathrm{gravity}(k)$, at redshift $z=0$, inferred from DMz+BGS+ELG analysis for S19 and S25 models, with (purple) and without (black) excluding the smallest angular scale. The lines are posterior medians and the bands are 68\% credible regions. The two are consistent, so the conclusions of this work are not driven by uncertainties in the modeling of smallest scale.}
\label{fig:SPk_S19_S25_DMz+BGS+ELG_scalecut}
\end{figure}

The HOD modeling uncertainty for ELGs is not currently propagated into a covariance contribution (Appendix~\ref{app:HOD}), unlike BGS and LRG. Some components of this uncertainty, such as the one-halo profile shape, are expected to be concentrated at the smallest angular scales; others, such as the ELG HOD's mean halo mass and satellite fraction, instead set the overall kSZ amplitude and would act comparably across all apertures. To assess whether our DMz+BGS+ELG results (Section~\ref{subsec:constraints_from_DMz_BGS_ELG}) are driven by the former, we repeat the joint inference excluding the smallest angular bin, and compare the resulting matter power spectrum suppression constraint to the baseline. Figure~\ref{fig:SPk_S19_S25_DMz+BGS+ELG_scalecut} shows that the two are consistent for both models, indicating that small-scale HOD uncertainty is not driving our results.

\section{LRG Mass Calibration}
\label{app:mass_calibration}

The LRG halo-mass calibration enters our feedback inference only through the HOD (Appendix~\ref{app:HOD}), and a mis-calibrated halo mass could in principle bias the inferred kSZ amplitude without a corresponding signature in the gas profile fit. We test this possibility using CMB lensing convergence, $\kappa(\theta)$, which traces the total matter distribution around halos. Unlike the kSZ signal, which responds to feedback-driven gas redistribution, the lensing profile provides an independent test of whether the adopted HOD correctly calibrates the halo masses.

\begin{figure}[ht!]
\centering
\includegraphics[width=\columnwidth]{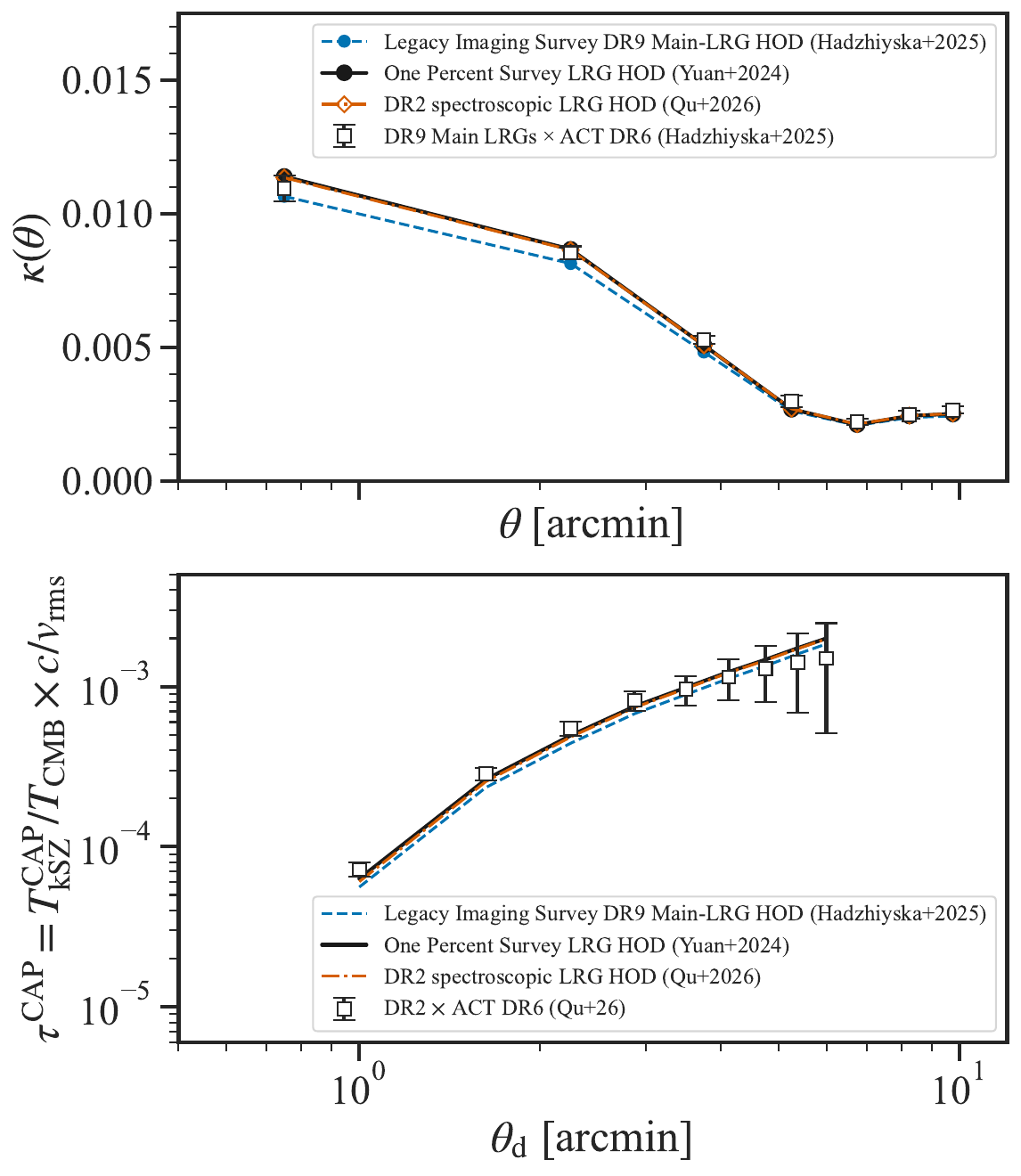}
\caption{An independent test of the LRG halo-mass calibration using CMB lensing profiles. \textit{Upper panel}: The CMB lensing convergence profile, $\kappa(\theta)$, predicted from the halo model using the MAP sample of an LRG-only feedback inference, the DR9 photometric Main-LRG HOD of \citet[a sanity check;][]{2025PhRvD.112l3507H}, DR2 spectroscopic HOD of \citet[mass-calibration validation check;][]{2026arXiv260419744Q}, and the DESI One Percent Survey HOD of \citet[mass-calibration validation check;][]{2024MNRAS.530..947Y}, compared to ACT DR6 Main-LRG CMB lensing profile of \citet{2025PhRvD.112l3507H}. \textit{Bottom}: The kSZ CAP-filtered optical depth profile, $\tau^\mathrm{CAP}(\theta_\mathrm{d})$ of LRGs~\citep{2026arXiv260419744Q}, predicted using the same gas profile parameters and HODs. The model reproduces both the independently measured lensing profile and the kSZ measurement under any HOD choice, indicating that the adopted LRG halo-mass calibration is not the dominant driver of the LRG tension identified in Section~\ref{subsec:cross_sample_consistency}. In contrast, shifting the HOD to remove the kSZ amplitude deficit lowers the predicted lensing profile by about $30\%$ (Appendix~\ref{app:mass_calibration}).}
\label{fig:kappa_CMB_mass_calibration}
\end{figure}

We first compute $\kappa(\theta)$ and the kSZ CAP-filtered profile $\tau^\mathrm{CAP}(\theta_\mathrm{d})$ using the same halo model, the DESI One Percent Survey HOD of \citet{2024MNRAS.530..947Y}, and the LRG-only feedback MAP sample from the single-sample fit in Section~\ref{subsec:single_sample_gof}. We compare $\kappa(\theta)$, averaged over the same seven angular annuli ($\Delta\theta=1.5'$, $0$--$10.5'$, multipoles $\ell\leq3000$) used by \citet{2025PhRvD.112l3507H}, with their independently measured LRG $\times$ ACT DR6 CMB lensing profile. We compare $\tau^\mathrm{CAP}(\theta_\mathrm{d})$ with the kSZ measurement of \citet{2026arXiv260419744Q} used in our main analysis. To assess sensitivity to the HOD choice, we repeat both calculations using the alternative DESI DR2 HOD of \citet{2026arXiv260419744Q} and the DESI Main-LRG HOD of \citet[as a sanity check;][]{2025PhRvD.112l3507H}. For all three HOD choices, the model reproduces the measured lensing profile, while the predicted kSZ profile broadly tracks the observed amplitude (Figure~\ref{fig:kappa_CMB_mass_calibration}).

We next quantify how much the fiducial HOD would need to change to explain the LRG kSZ amplitude tension under S19. For this exercise, we use the five innermost LRG apertures, because the correlation matrix of the LRG covariance is ill-conditioned (condition number $3\times10^{4}$ for all nine apertures) and reaching a condition number of $10^{3}$ requires restricting to the five innermost apertures. We fix the feedback parameters to draws from the DMz+BGS+ELG posterior and fit a single amplitude, $A_\mathrm{LRG}$, to the predicted kSZ profile, using the total covariance (Equation~\ref{eqn:total_covariance}). For the fiducial \citet{2024MNRAS.530..947Y} HOD (Table~\ref{table:HOD_parameters}), we obtain $A_\mathrm{LRG}=0.66_{-0.08}^{+0.14}$, corresponding to a $2.3\sigma$ deficit after accounting for the spread in the prediction.

We then vary one HOD parameter at a time to determine the shift required to bring $A_\mathrm{LRG}$ to unity. Changing the satellite parameters ($\log M_1$, $\alpha$, $\kappa$) is insufficient, because the innermost apertures are dominated by central galaxies. Even raising $\log M_1$ by $1$ dex (far fewer satellites) only increases the best-fit amplitude by $0.06$, and $\alpha$ and $\kappa$ change it by less than $0.02$. Lowering the central mass threshold requires $\Delta\log M_\mathrm{cut}=-0.32_{-0.10}^{+0.15}$, a $4.0\sigma$ shift below the \citet{2024MNRAS.530..947Y} constraint. Broadening the central occupation instead requires $\Delta\sigma=+0.25_{-0.10}^{+0.06}$, a $1.8\sigma$ shift above the \citet{2024MNRAS.530..947Y} constraint. Either change lowers the mean halo mass by factors of $\approx1.8$ ($\log M_\mathrm{cut}$) and $\approx1.6$ ($\sigma$).

These shifts also fail an independent lensing consistency test. The fiducial model reproduces the \citet{2025PhRvD.112l3507H} lensing profile ($\chi^2 \sim 10$ for 7 annuli). In contrast, the HODs shifted by the median single-parameter shifts that remove the kSZ deficit lower the predicted $\kappa(\theta)$ by about $30\%$ ($\chi^2 \sim 300$ for 7 annuli), which is far larger than the $2$--$5\%$ measurement errors. While we acknowledge that the lensing measurement uses the photometric DR9 Main-LRG sample rather than our DR2 spectroscopic sample, their published HODs have similar mean halo masses (Table~\ref{table:HOD_parameters}) and predict $\kappa(\theta)$ profiles that agree to within a few percent (Figure~\ref{fig:kappa_CMB_mass_calibration}), so this comparison is still informative. Therefore, we conclude that single-parameter shifts required to eliminate the LRG amplitude deficit substantially lower the inferred halo mass of the LRG hosts, in conflict with CMB lensing measurements. This disfavors halo-mass mis-calibration as the primary explanation for the mild LRG tension and instead lends support to the first and third explanations discussed in Section~\ref{subsec:lrg_tension}.

\begin{figure}[t!]
\centering
\includegraphics[width=\columnwidth]{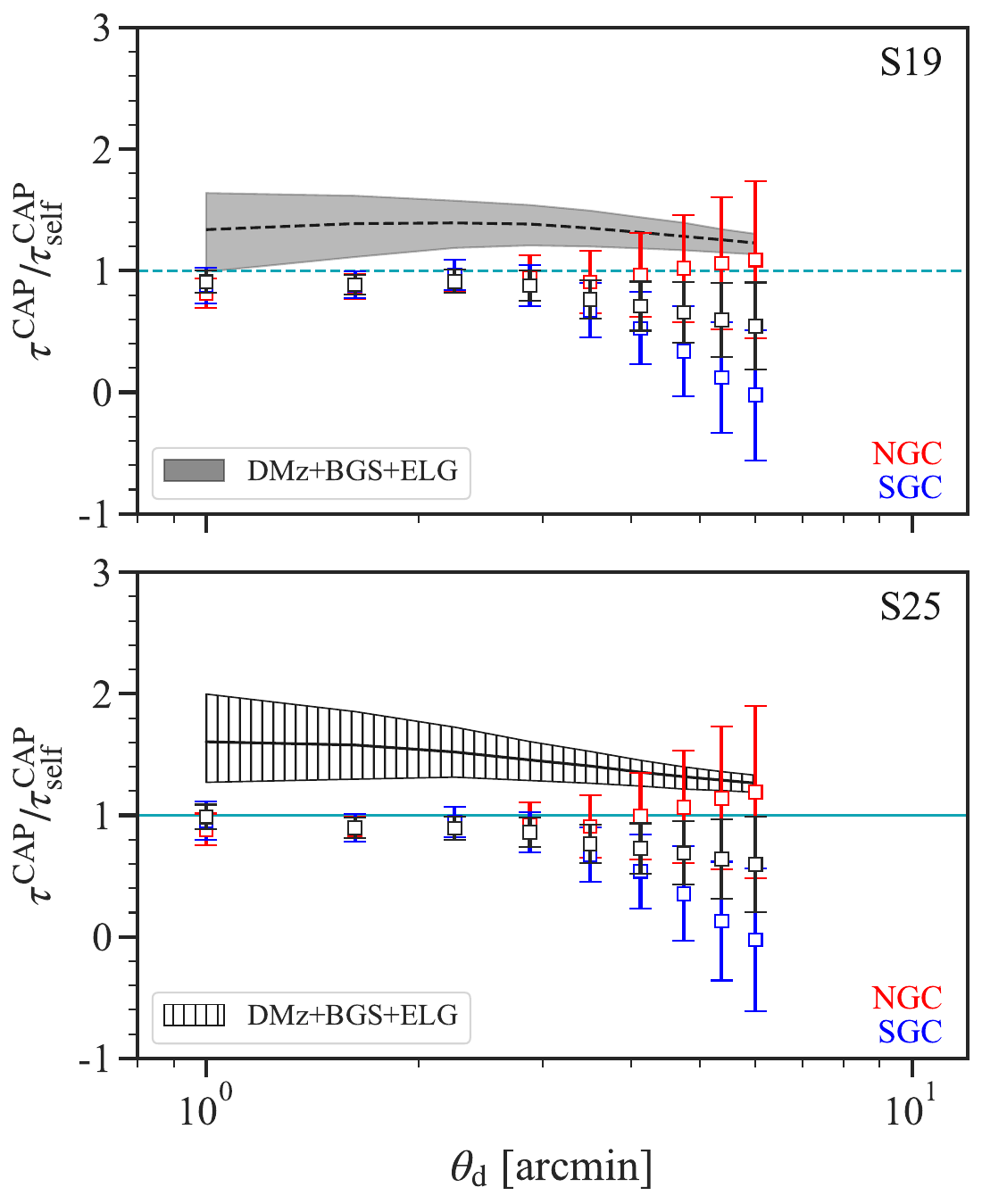}
\caption{Held-out LRG kSZ profile prediction (conditioned on DMz+BGS+ELG, normalized by the LRG self-fit) for S19 (top) and S25 (bottom), with the combined LRG measurement (black) split into its NGC (red) and SGC (blue) halves. The two halves diverge at the largest apertures with NGC moving toward the model prediction and SGC further below it, but neither accounts for the deficit seen in the combined sample, and the spread is consistent with the larger per-half uncertainties from halving the data. A footprint-dependent systematic is therefore an unlikely explanation for the mild LRG tension.}
\label{fig:NGC_SGC}
\end{figure}

\section{LRG NGC/SGC Consistency Check}
\label{app:NGC_SGC}

As a further check on whether the LRG tension could reflect a sky-footprint dependent systematic rather than a genuine feedback effect, we split the LRG kSZ measurement into its NGC and SGC halves and qualitatively compare it to LRG held-out prediction in Figure~\ref{fig:NGC_SGC}. At small apertures, the NGC and SGC profiles track each other and the combined measurement closely, but at the largest apertures they diverge, with NGC shifting toward the model's prediction and SGC shifting further below it. Neither half individually accounts for the deficit seen in the combined sample. We conclude that a footprint-dependent explanation for the LRG tension is, qualitatively, unlikely.

\section{Sources of Literature Values}
\label{app:literature_values}

We list the origin of every literature entry in Figure~\ref{fig:Sk1_whisker}, in the order of the figure rows. Unless stated otherwise, $S\equiv S(k=1\,h\,\mathrm{Mpc}^{-1},z=0)$ and $f_\mathrm{gas}\equiv f_\mathrm{gas,500c}$ at the pivot $M_\mathrm{500c}=10^{13.5}\,M_\odot\,h^{-1}$. Where a figure shows only a band, the central value is its midpoint. For gas mass fractions measured from X-ray data, we convert halo masses as $M\propto h^{-1}$ and gas fractions as $f_\mathrm{gas}\propto h^{-3/2}$ from each paper's $h$ to $h=0.6766$. Model-predicted gas fractions are not rescaled.

\newpage
\textit{X-ray}
\begin{itemize}[leftmargin=*, itemsep=0pt, parsep=0pt, topsep=0pt]
\item \citet[][HSC-XXL]{2022PASJ...74..175A}: digitized from Figure~5 (green $f_\mathrm{g}$ line and band) at $M_\mathrm{500c}E(z)=10^{13.655}\,M_\odot$, our pivot for their $H_0=70\,\mathrm{km\,s^{-1}\,Mpc^{-1}}$ at $z=0$; converted to $h=0.6766$.
\item \citet[][pre-eROSITA]{2023MNRAS.526.6103K}: digitized from Figure~1 (right, lowest-mass X-ray point, the fit of \citet{2015A&A...573A.118L}) at $M_\mathrm{500c,HSE}=4\times10^{13}\,M_\odot$; mass corrected for their hydrostatic bias $b_\mathrm{HSE}=0.743$ and converted from $h=0.681$.
\item \citet{2024MNRAS.528.4379G}: quoted in their abstract (\textsc{bacco} model), $S=1-$ suppression.
\item \citet[][eROSITA]{2024arXiv241116555P}: digitized from Figure~4 (blue eFEDS stack closest to the pivot) at $M_\mathrm{500c}=10^{13.675}\,M_\odot$; $Y_\mathrm{gas}$ multiplied by their $\Omega_\mathrm{b}/\Omega_\mathrm{m}=0.154$.
\item \citet[][eROSITA]{2026ApJ..1003..151S}: digitized from Figure~5 (palest diamond, $0.05<z<0.1$ and $13.3<\log_{10}M_\mathrm{500c}/M_\odot<14.0$), with the galaxy--galaxy lensing mass of their Table~3; converted from $h=0.681$. These points are the same as the four stacked eROSITA measurements used in the X-ray predictive tests (Appendix~\ref{app:xray_observable}).

\item \citet[][HSC-XXL only]{2026MNRAS.549ag993S}: $S$ quoted in their abstract; $f_\mathrm{gas}$ digitized from Figure~4 (top centre, purple band) at $M_\mathrm{500c}=10^{13.5}\,M_\odot\,h^{-1}$.
\item \citet[][eFEDS + CHEX-MATE]{2026arXiv260909144B}: digitized from Figure~13. The redshift is not stated and is taken as $z=0$.
\item \citet[][2MRS+eROSITA groups]{2026A&A...714A.194K}: $S$ and $f_\mathrm{gas}$ digitized from their Figure~11 and 8, respectively.
\end{itemize}
\vspace{0.2 cm}
\textit{SZ and joint gas probes}
\begin{itemize}[leftmargin=*, itemsep=0pt, parsep=0pt, topsep=0pt]
\item \citet[][WL + X-ray + kSZ]{2022MNRAS.514.3802S}: digitized from Figure~7 (top right, dark-cyan line and 68\% band) at $k=1\,h\,\mathrm{Mpc}^{-1}$.
\item \citet[][WL + kSZ]{2024MNRAS.534..655B}: $S$ digitized from Figure~6 (right, purple WL + kSZ mean line and 68\% band) at $k=1\,h\,\mathrm{Mpc}^{-1}$; $f_\mathrm{gas}$ digitized from their Figure~9 (right, purple WL + kSZ posterior-mean line and band) at $M_\mathrm{500c}=10^{13.67}\,M_\odot$.
\item \citet[][tSZ clusters]{2025arXiv250704476D}: $S$ digitized from Figure~6 (line and dark band) at $k=1\,h\,\mathrm{Mpc}^{-1}$; $f_\mathrm{gas}$ digitized from Figure~8 (right, blue MAP line and band) at $M_\mathrm{500c}=10^{13.5}\,M_\odot\,h^{-1}$, with the negative lower edge clipped at zero.
\item \citet[][kSZ + eROSITA]{2025JCAP...11..046K}: $S$ digitized from Figure~5 (three-parameter joint fit, line and band) at $k=1\,h\,\mathrm{Mpc}^{-1}$; $f_\mathrm{gas}$ digitized from Figure~1 (right, blue joint-fit line and band) at $M_\mathrm{500c}=10^{13.67}\,M_\odot$.
\item \citet[][X-ray + tSZ $\times$ WL]{2024arXiv241212081L}: $S$ digitized from Figure~9 (green AGN-marginalised $\gamma y+\gamma X$ band) at $k=0.677\,\mathrm{Mpc}^{-1}$, i.e.\ $k=1\,h\,\mathrm{Mpc}^{-1}$ for their $h=0.6766$; $f_\mathrm{gas}$ computed from their posterior on $M_\mathrm{c}$ and $\boldsymbol{\Gamma}$ with their gas model (their Eqs.~7, 9--11, and 13--15), converting the pivot to $M_\mathrm{200c}$ with an NFW profile and the \citet{2008MNRAS.390L..64D} concentration--mass relation.
\item \citet[][WL $\times$ tSZ]{2025arXiv250607432P}: digitized from Figure~5 (grey shear-2pt + shear $\times$ tSZ band) at $k=1\,h\,\mathrm{Mpc}^{-1}$.
\item \citet[][kSZ only]{2026MNRAS.549ag993S}: digitized from Figure~4 (top right and top centre, gold band) at $k=1\,h\,\mathrm{Mpc}^{-1}$ and $M_\mathrm{500c}=10^{13.5}\,M_\odot\,h^{-1}$.
\item \citet[][kSZ + eROSITA]{2026MNRAS.549ag993S}: $S$ quoted in their abstract; $f_\mathrm{gas}$ digitized from Figure~4 (top centre, blue band) at $M_\mathrm{500c}=10^{13.5}\,M_\odot\,h^{-1}$.
\end{itemize}
\vspace{0.2 cm}
\textit{FRBs}
\begin{itemize}[leftmargin=*, itemsep=0pt, parsep=0pt, topsep=0pt]
\item \citet{2025arXiv250717742R}: upper limit (95\% confidence) quoted in their text.
\item \citet{2026NatAs.tmp..196S}: $S$ digitized from Figure~4 (first panel, black median line and hatched FRB band) at $k=1\,h\,\mathrm{Mpc}^{-1}$; $f_\mathrm{gas}$ digitized from Figure~3a (black line and hatched band) at $M_\mathrm{500c}=10^{13.67}\,M_\odot$.
\item \citet{2026arXiv260811296M}: $S$ digitized from Figure~7 (black line and hatched band) at $k=1\,h\,\mathrm{Mpc}^{-1}$.
\end{itemize}
\vspace{0.2 cm}
\textit{Weak lensing}
\begin{itemize}[leftmargin=*, itemsep=0pt, parsep=0pt, topsep=0pt]
\item \citet[][DES~Y3]{2023MNRAS.525.5554P}: $A_\mathrm{mod}$ quoted in their Equation~3, converted to $S=A_\mathrm{mod}+(1-A_\mathrm{mod})\,P^\mathrm{lin}/P^\mathrm{nlin}$ with $P^\mathrm{lin}/P^\mathrm{nlin}$ from \textsc{HMCode2020} for their cosmology at $k=1\,h\,\mathrm{Mpc}^{-1}$ and $z=0$.
\item \citet[][DECADE]{2025arXiv250903582A}: digitized from Figure~4 (top left, pink BFG-BCEmu line and band) at $k=1\,h\,\mathrm{Mpc}^{-1}$.
\item \citet[][HSC~Y3]{2025PhRvD.111f3509T}: digitized from Figure~11 (left, $z=0$, red 68\% band) at $k=1\,h\,\mathrm{Mpc}^{-1}$.
\item \citet[][KiDS-Legacy]{2025A&A...703A.158W}: lower limit digitized from Figure~15 (lower panel, lower edge of the 68\% band) at $k=1\,h\,\mathrm{Mpc}^{-1}$; the panel is most likely at $z=0.35$ and not converted.
\item \citet[][DES~Y3 + Planck 6$\times$2pt]{2025arXiv251025596X}: $Q_1$ quoted in their abstract, converted to $S=1-1.29\,Q_1$ with the slope calibrated on Figure~15 (purple line) at $k=1\,h\,\mathrm{Mpc}^{-1}$.
\item \citet[][DES~Y3 + Planck 6$\times$2pt + P-ACT]{2025arXiv251025596X}: as above.
\end{itemize}

\section*{Acknowledgments}

This research is enabled in part by development funded by Schmidt Sciences for the Deep Synoptic Array project (DSA). The DSA is part of the Eric and Wendy Schmidt Observatory System in partnership with the California Institute of Technology. This material is based upon work supported in part by the National Science Foundation under CAREER Grant Number 2240032. During the preparation of this work, KS, EK, SF, and DN were supported in part by grant NSF PHY-2309135 to the Kavli Institute for Theoretical Physics (KITP). KS and EK were supported in part by the David \& Lucile Packard Foundation grant 2020-71384. EK, SF, BH, and DN were supported in part by the NSF grant PHY-2210452 to the Aspen Center for Physics.
Work done at Lawrence Berkeley National Laboratory was supported by the Department of Energy under Contract No.\ DE-AC02-05CH11231.
Work done at SLAC National Accelerator Laboratory was supported by the Department of Energy under contract DE-AC02-76SF00515. We acknowledge the Virgo Consortium for making their simulation data available. The FLAMINGO simulations were performed using the Durham Memory Intensive system managed by the Institute for Computational Cosmology on behalf of the STFC DiRAC facility (www.dirac.ac.uk). The IllustrisTNG simulations were undertaken with compute time awarded by the Gauss Centre for Supercomputing (GCS) under GCS Large-Scale Projects GCS-ILLU and GCS-DWAR on the GCS share of the supercomputer Hazel Hen at the High Performance Computing Center Stuttgart (HLRS), as well as on the machines of the Max Planck Computing and Data Facility (MPCDF) in Garching, Germany.

\emph{Facilities:} {Atacama Cosmology Telescope, Dark Energy Spectroscopic Instrument, ASKAP, CHIME, DSA-110, MeerKAT, FAST, Parkes, VLA}

\emph{Software:} {\textsc{BaryonForge}~\citep{2024OJAp....7E.108A}, \textsc{Pyccl}~\citep{2019ApJS..242....2C}}

\emph{LLM usage:} Claude was used to refine the figure styles and digitize some of the literature values for Fig.~\ref{fig:Sk1_whisker} from sources specified by the authors.
\bibliography{manuscript}{}
\bibliographystyle{aasjournal}

\end{document}